\documentclass[a4paper,11pt]{article}
\pdfoutput=1

\usepackage{jheppub}
\usepackage[T1]{fontenc}
\usepackage{microtype}
\usepackage{booktabs}
\usepackage{bm}
\usepackage{xcolor}
\usepackage{tikz}
\usetikzlibrary{arrows.meta,decorations.pathmorphing,decorations.markings}

\graphicspath{{figures/}}

\newcommand{\fitwidth}[1]{%
  \resizebox{\ifdim\width>\textwidth\textwidth\else\width\fi}{!}{#1}}

\newcommand{\mum}{\ensuremath{\mu^{+}\mu^{-}}}
\newcommand{\nnjj}{\ensuremath{\nu\bar{\nu}jj}}
\newcommand{\Op}[1]{\ensuremath{\mathcal{O}_{gT,#1}}}

\newcommand{\GeV}{\ensuremath{\,\mathrm{GeV}}}
\newcommand{\TeV}{\ensuremath{\,\mathrm{TeV}}}
\newcommand{\pb}{\ensuremath{\,\mathrm{pb}}}
\newcommand{\fb}{\ensuremath{\,\mathrm{fb}}}
\newcommand{\ab}{\ensuremath{\,\mathrm{ab}^{-1}}}

\newcommand{\eu}{\mathrm{e}}
\newcommand{\dd}{\mathrm{d}}
\newcommand{\Tr}{\operatorname{Tr}}
\newcommand{\pTmiss}{\ensuremath{p_T^{\mathrm{miss}}}}

\title{\boldmath Machine-learning-assisted multi-operator analysis for gluonic quartic gauge couplings at a muon collider}

\author[a]{Yu-Chen Guo,}
\author[b]{Peng-Cheng Lu,}
\author[a]{and Ji-Chong Yang}

\affiliation[a]{Center for Theoretical and Experimental High Energy Physics, Department of Physics, Liaoning Normal University,\\
Dalian 116029, China}
\affiliation[b]{School of Physics, Shandong University, Jinan, Shandong 250100, China}

\emailAdd{ycguo@lnnu.edu.cn}
\emailAdd{pclu@sdu.edu.cn}
\emailAdd{yangjichong@lnnu.edu.cn}

\abstract{
We investigate all eight CP-even dimension-eight gluonic quartic gauge coupling (gQGC) operators in $\mum\to\nnjj$ at a $\sqrt{s}=10\TeV$ muon collider with $L=10\ab$.
Using exact multi-operator matrix-element reweighting and logit-optimized supervised machine learning, we perform a differential likelihood analysis incorporating muon QED initial-state radiation (ISR), resummed electroweak PDFs, and event-level multi-source systematics.
Multi-TeV Standard Model (SM) theory uncertainties dominate the error budget, while machine-learning uncertainties remain subdominant.
Under QED ISR and full systematics against irreducible $\nnjj$ and $\gamma\gamma\to jj$ backgrounds, expected $2\sigma$ single-operator bounds reach $|f_i|\in[1.22,7.36]\times 10^{-15}\GeV^{-4}$ ($1.71\text{--}2.67\TeV$), tightening to $[1.05,6.71]\times 10^{-15}\GeV^{-4}$ ($1.75\text{--}2.78\TeV$) with an orthogonal SM control region, while reducible diboson and heavy-flavor backgrounds remain at the few-percent level under assumed jet-tagging vetoes.
In the eight-operator fit, elastic $gV\to gV$ positivity bounds eliminate $91.9\%$ of the experimentally allowed parameter space, while VBF dijet-mass truncation yields EFT-consistent limits of $1.49\text{--}2.00\TeV$ for $G^2 W^2$ and leaves pure $s$-channel $G^2 B^2$ operators as contact-interaction benchmarks.
}


\begin{document}
\maketitle
\flushbottom

\section{Introduction}
\label{sec:intro}

Effective field theory (EFT) provides a systematic, model-independent framework for parameterizing heavy physics beyond the Standard Model (SM) when new degrees of freedom lie above the directly accessible collision energy~\cite{Weinberg:1979sa,Grzadkowski:2010es}.
Within the Standard Model effective field theory (SMEFT), genuine quartic gauge couplings among electroweak bosons and gluons first arise at mass dimension eight~\cite{Eboli:2006wa,Eboli:2016kko,Green:2016trm,Henning:2015alf,Li:2020gnx,ATLAS:2026qti}.
Among these operators, the eight charge-parity (CP)-even gluonic quartic gauge couplings (gQGCs) $\Op{0}$--$\Op{7}$ connect two gluon field strengths to two $\mathrm{SU}(2)_L$ or $\mathrm{U}(1)_Y$ field strengths~\cite{Ellis:2018cos}.
In ultraviolet (UV) completions, such interactions are generated at tree level by heavy spin-0 or spin-2 resonances coupling to both quantum chromodynamics (QCD) and electroweak field strengths, and at one loop by heavy particles carrying both color and electroweak charges, as well as in non-Abelian Born--Infeld extensions of the SM~\cite{Ellis:2018cos}.

Because the amplitude induced by a dimension-eight operator grows as $\hat{s}^2/\Lambda^4$, where $\sqrt{\hat{s}}$ is the partonic center-of-mass energy and $\Lambda$ denotes the heavy new-physics mass scale, sensitivity to gQGCs improves rapidly with collider energy.
A multi-TeV muon collider operating at center-of-mass energy $\sqrt{s}=10\TeV$ with an integrated luminosity $L=10\ab$ combines high partonic reach with a clean leptonic initial state~\cite{AlAli:2021let,Accettura:2023ked}.
At this energy, collinear radiation of weak bosons turns the colliding muons into high-luminosity beams of $W^{\pm}$ and $Z$ bosons, making vector-boson fusion (VBF) the dominant production mechanism for multi-TeV final states~\cite{Han:2020uid,Ruiz:2021tdt,Garosi:2023bvq}.
In the $\mum\to\nnjj$ channel, the SM tree-level background proceeds exclusively through quark-antiquark final states $\nu\bar\nu q\bar q$, whereas the gQGC operators produce a hard gluon pair $\nu\bar\nu gg$.
No tree-level interference occurs between the two final states, so the leading-order (LO) new-physics cross section is a pure positive-definite quadratic form in the eight Wilson coefficients $\vec{f}=(f_0,\dots,f_7)^{\mathsf{T}}$.

Previous studies of gQGCs at the Large Hadron Collider (LHC) focused on $gg\to\gamma\gamma$~\cite{Ellis:2018cos} and $gg\to Z\gamma$~\cite{Ellis:2021sjw}, while early muon-collider projections examined either traditional kinematic cuts on individual operators~\cite{Yang:2023gos}, an unsupervised auto-encoder restricted to the four $G^2 W^2$ operators $\Op{0}$--$\Op{3}$~\cite{Zhang:2023khv}, or the complementary $\mum\to jj\gamma$ channel~\cite{Guo:2025pht}.
Four open theoretical and phenomenological issues remain in the $\nnjj$ channel.
First, single-parameter scans ignore strong interference among the eight operators, both within each quartet ($G^2 W^2$ and $G^2 B^2$) and between the two quartets via the neutral-current $ggZZ$ and $ggZ\gamma$ vertices.
Second, the tree-level collider rate is strictly invariant under $\vec{f}\to-\vec{f}$, leaving sign degeneracies that can only be lifted by external theoretical input such as $S$-matrix positivity bounds~\cite{Adams:2006sv,Bi:2019phv,Remmen:2019cyz,Zhang:2020jyn,Yamashita:2020gtt,Li:2022ktn}.
Third, previous $\nnjj$ projections assumed monochromatic, structureless muon beams and neglected both collinear quantum electrodynamics (QED) initial-state radiation (ISR)~\cite{Kuraev:1985hb,Skrzypek:1990qs,Frixione:2019lga} and electroweak DGLAP~\cite{Gribov:1972ri,Dokshitzer:1977sg,Altarelli:1977zs} and Sudakov resummation encoded in electroweak parton distribution functions (EW PDFs)~\cite{Han:2020uid,Ruiz:2021tdt,Garosi:2023bvq}, as well as photon-induced $\gamma\gamma\to jj$ backgrounds.
Fourth, machine-learning (ML) classifiers trained on TeV-scale signals against steeply falling SM backgrounds saturate near unity in softmax probability space, so coarse linear probability scans miss the true high-purity optimum, while interpreting inclusive contact-interaction limits as heavy mass scales $M_i$ requires carefully separating $t$-channel VBF truncation from pure $s$-channel vertex kinematics.

In this paper, we carry out a unified theoretical and phenomenological study of all eight dimension-eight gQGC operators $\Op{0}$--$\Op{7}$ in $\mum\to\nnjj$ at $\sqrt{s}=10\TeV$ and $L=10\ab$.
To resolve interference across the full eight-dimensional parameter space, we formulate exact multi-operator matrix-element reweighting of a single new-physics sample and construct a differential multi-operator profile-likelihood fit over dijet mass and angular observables.
On the theoretical side, we derive two-layer $S$-matrix positivity bounds from forward elastic dispersion relations and generalized gauge-boson superpositions, and quantify their geometric synergy with the full eight-dimensional experimentally allowed parameter space as well as two-dimensional confidence regions.
To capture collinear beam radiation without double counting, we compare idealized fixed-order beams, collinear muon QED ISR, and resummed EW PDFs alongside a detector-level treatment of photon-induced $\gamma\gamma\to jj$ backgrounds.

For event selection, we develop two supervised ML classifiers, a multilayer perceptron and gradient-boosted decision trees, trained with physical cross-section weights and optimized directly in logit space.
These two supervised selections are benchmarked alongside two published baselines in the same channel, namely the unsupervised auto-encoder of Ref.~\cite{Zhang:2023khv} and the traditional kinematic cut-based analysis of Ref.~\cite{Yang:2023gos}, forming a four-method comparison paired with an EFT validity assessment that distinguishes $t$-channel VBF dijet-mass truncation from $s$-channel contact-interaction regimes.
Finally, we construct a unified event-level multi-nuisance exclusion-Asimov likelihood propagated through reconstructed kinematics and the trained classifier, calibrate its statistical coverage near the SM boundary using toy Monte Carlo pseudo-experiments, and separate theoretical, detector, Monte Carlo, and ML-modeling uncertainties while testing control-region constraints and beam-induced background jet-resolution degradation.

The remainder of this paper is organized as follows.
Section~\ref{sec:theory} defines the dimension-eight operator basis, establishes the multi-operator quadratic morphing formalism, and derives the two-layer positivity bounds.
Section~\ref{sec:simulation} describes the event-generation and reweighting setup, detector reconstruction, QED ISR and EW-PDF frameworks, and $\gamma\gamma\to jj$ background simulation.
Section~\ref{sec:ml} presents the four-method selection benchmark, logit-space threshold optimization, and differential binning strategy.
Section~\ref{sec:systematics} develops the nine-source multi-nuisance systematic uncertainty model, post-fit nuisance-parameter checks, control-region combination, and the impact of beam-induced-background jet-resolution degradation.
Section~\ref{sec:results} reports the single-operator bounds, multi-operator profile-likelihood fit under full systematics, eight-dimensional and two-dimensional positivity synergy, and EFT validity analysis.
Section~\ref{sec:summary} summarizes our conclusions and outlook.
Appendices~\ref{app:positivity}--\ref{app:diboson} document the analytic derivation of the forward helicity amplitudes and two-layer positivity bounds, the independent cross-validation of the matrix-element reweighting, the event-level jet energy scale, jet energy resolution, and parametric beam-induced background modeling procedure, and a quantitative assessment of reducible boosted diboson, top-pair, and heavy-flavor backgrounds.

\section{Theoretical framework}
\label{sec:theory}

\subsection{Dimension-eight gQGC operator basis}
\label{sec:ops}

We consider the CP-even dimension-eight gluonic quartic gauge coupling Lagrangian~\cite{Ellis:2018cos,Zhang:2023khv},
\begin{equation}
  \mathcal{L}_{\mathrm{gQGC}} = \sum_{i=0}^{7} f_i\,\Op{i}\,,
  \label{eq:lagrangian}
\end{equation}
where each Wilson coefficient $f_i$ has mass dimension $[f_i]=-4$ (expressed in $\GeV^{-4}$).
The four $\mathrm{SU}(2)_L$ ($G^2 W^2$) operators are
\begin{equation}
\begin{aligned}
  \Op{0} &= \frac{1}{16}\sum_{a,I}\bigl(G^{a}_{\mu\nu}G^{a,\mu\nu}\bigr)\bigl(W^{I}_{\alpha\beta}W^{I,\alpha\beta}\bigr)\,, &
  \Op{1} &= \frac{1}{16}\sum_{a,I}\bigl(G^{a}_{\mu\nu}W^{I,\mu\nu}\bigr)\bigl(G^{a}_{\alpha\beta}W^{I,\alpha\beta}\bigr)\,, \\
  \Op{2} &= \frac{1}{16}\sum_{a,I}\bigl(G^{a}_{\mu\nu}G^{a,\nu\rho}\bigr)\bigl(W^{I}_{\rho\sigma}W^{I,\sigma\mu}\bigr)\,, &
  \Op{3} &= \frac{1}{16}\sum_{a,I}\bigl(G^{a}_{\mu\nu}W^{I,\nu\rho}\bigr)\bigl(G^{a}_{\rho\sigma}W^{I,\sigma\mu}\bigr)\,,
\end{aligned}
\label{eq:ops_ww}
\end{equation}
where $a=1,\dots,8$ and $I=1,2,3$ are the $\mathrm{SU}(3)_C$ and $\mathrm{SU}(2)_L$ adjoint indices, and $\sum_I W^I_{\alpha\beta}W^{I,\alpha\beta}=2\Tr[\widehat{W}_{\alpha\beta}\widehat{W}^{\alpha\beta}]$ with $\widehat{W}_{\alpha\beta}=(\sigma^I/2)W^I_{\alpha\beta}$.
The four $\mathrm{U}(1)_Y$ ($G^2 B^2$) operators $\Op{4}$--$\Op{7}$ take the identical Lorentz structures with $W^I_{\mu\nu}$ replaced by the hypercharge field strength $B_{\mu\nu}$,
\begin{equation}
\begin{aligned}
  \Op{4} &= \frac{1}{16}\sum_{a}\bigl(G^{a}_{\mu\nu}G^{a,\mu\nu}\bigr)\bigl(B_{\alpha\beta}B^{\alpha\beta}\bigr)\,, &
  \Op{5} &= \frac{1}{16}\sum_{a}\bigl(G^{a}_{\mu\nu}B^{\mu\nu}\bigr)\bigl(G^{a}_{\alpha\beta}B^{\alpha\beta}\bigr)\,, \\
  \Op{6} &= \frac{1}{16}\sum_{a}\bigl(G^{a}_{\mu\nu}G^{a,\nu\rho}\bigr)\bigl(B_{\rho\sigma}B^{\sigma\mu}\bigr)\,, &
  \Op{7} &= \frac{1}{16}\sum_{a}\bigl(G^{a}_{\mu\nu}B^{\nu\rho}\bigr)\bigl(G^{a}_{\rho\sigma}B^{\sigma\mu}\bigr)\,.
\end{aligned}
\label{eq:ops_bb}
\end{equation}
In four-dimensional Minkowski spacetime with metric $\eta_{\mu\nu}=\operatorname{diag}(+1,-1,-1,-1)$, contractions involving the dual field strength $\widetilde{X}^{\mu\nu}=(1/2)\epsilon^{\mu\nu\rho\sigma}X_{\rho\sigma}$ are exact linear combinations of Eqs.~\eqref{eq:ops_ww} and~\eqref{eq:ops_bb},
\begin{equation}
\begin{aligned}
  \frac{1}{16}\bigl(G^{a}_{\mu\nu}\widetilde{G}^{a,\mu\nu}\bigr)\bigl(W^{I}_{\alpha\beta}\widetilde{W}^{I,\alpha\beta}\bigr) &= 4\Op{3} - 2\Op{1}\,, \\
  \frac{1}{16}\bigl(G^{a}_{\mu\nu}\widetilde{W}^{I,\mu\nu}\bigr)\bigl(G^{a}_{\alpha\beta}\widetilde{W}^{I,\alpha\beta}\bigr) &= 4\Op{2} - \Op{0} - \Op{1}\,, \\
  \frac{1}{16}\,T_{G}^{a,\mu\nu}T_{W,\mu\nu}^{I} &= \Op{2} - \frac{1}{4}\Op{0}\,,
\end{aligned}
\label{eq:dual_identities}
\end{equation}
where $T_X^{\mu\nu}=-X^{\mu\alpha}X^{\nu}{}_{\alpha}+(1/4)\eta^{\mu\nu}X_{\alpha\beta}X^{\alpha\beta}$ is the gauge-field stress-energy tensor, and identical identities hold for $\Op{4}$--$\Op{7}$ upon $W^I\to B$.

In the electroweak mass basis, $W^3_\mu=c_W Z_\mu+s_W A_\mu$ and $B_\mu=-s_W Z_\mu+c_W A_\mu$, so the four quartic vertices enter with effective coupling combinations $f_k$ for $ggW^+W^-$, $c_W^2 f_k+s_W^2 f_{k+4}$ for $ggZZ$, $s_W^2 f_k+c_W^2 f_{k+4}$ for $gg\gamma\gamma$, and $c_W s_W(f_k-f_{k+4})$ for $ggZ\gamma$ ($k=0,1,2,3$).
Crucially, the minus sign in the $ggZ\gamma$ coupling induces cross-quartet destructive interference ($Q_{k,k+4}<0$) between the $G^2 W^2$ and $G^2 B^2$ sectors whenever $f_k f_{k+4}>0$.

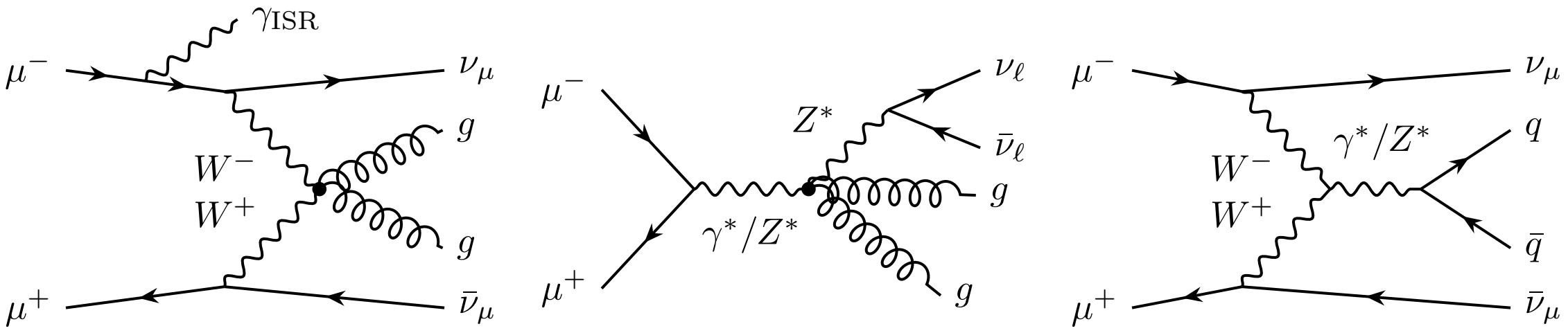
\begin{figure}[t]
\centering
\tikzset{
  feynferm/.style={line width=0.75pt, postaction={decorate, decoration={markings,
      mark=at position 0.54 with {\arrow{Stealth[length=1.85mm, width=1.45mm]}}}}},
  feynanti/.style={line width=0.75pt, postaction={decorate, decoration={markings,
      mark=at position 0.46 with {\arrowreversed{Stealth[length=1.85mm, width=1.45mm]}}}}},
  feynbos/.style={line width=0.75pt, decorate, decoration={snake, amplitude=0.60mm,
      segment length=2.45mm}},
  feynglu/.style={line width=0.75pt, decorate, decoration={coil, amplitude=1.22mm,
      segment length=1.95mm, aspect=0.74}},
  every node/.style={font=\small},
}
\begin{tikzpicture}[scale=0.84, baseline=0]
  % Panel (a): NP G^2 W^2 VBF + collinear QED ISR (O_gT,0--O_gT,3)
  \coordinate (L1) at (0.0,2.70);
  \coordinate (I2) at (0.90,2.58);
  \coordinate (A2) at (1.80,2.46);
  \coordinate (R1) at (4.30,2.70);
  \coordinate (P2) at (1.95,3.28);
  \coordinate (L2) at (0.0,0.0);
  \coordinate (B2) at (1.80,0.24);
  \coordinate (R2) at (4.30,0.0);
  \coordinate (V2) at (2.88,1.35);
  \coordinate (G1) at (4.28,2.02);
  \coordinate (G2) at (4.28,0.68);
  % Fermion lines
  \draw[feynferm] (L1) -- (I2);
  \draw[feynferm] (I2) -- (A2);
  \draw[feynferm] (A2) -- (R1);
  \draw[feynanti] (L2) -- (B2);
  \draw[feynanti] (B2) -- (R2);
  % Collinear ISR photon and VBF W bosons
  \draw[feynbos] (I2) -- (P2);
  \draw[feynbos] (A2) -- (V2);
  \draw[feynbos] (B2) -- (V2);
  % Final-state gluons
  \draw[feynglu] (V2) -- (G1);
  \draw[feynglu] (V2) -- (G2);
  % Solid black EFT vertex dot
  \fill (V2) circle (2.3pt);
  % Labels
  \node[left] at (L1) {$\mu^-$};
  \node[right] at (P2) {$\gamma_{\mathrm{ISR}}$};
  \node[right] at (R1) {$\nu_\mu$};
  \node[left] at (L2) {$\mu^+$};
  \node[right] at (R2) {$\bar\nu_\mu$};
  \node[below left] at (2.34,1.94) {$W^-$};
  \node[above left] at (2.34,0.76) {$W^+$};
  \node[right] at (G1) {$g$};
  \node[right] at (G2) {$g$};
  \node at (2.15,-0.68) {(a)~$\Op{0}$--$\Op{3}$};
\end{tikzpicture}
\hfill
\begin{tikzpicture}[scale=0.84, baseline=0]
  % Panel (b): Neutral-current s-channel gamma*/Z* -> Z* gg -> nu nubar gg (O_gT,0--O_gT,7)
  \coordinate (L1) at (0.0,2.48);
  \coordinate (L2) at (0.0,0.22);
  \coordinate (S3) at (1.05,1.35);
  \coordinate (V3) at (2.35,1.35);
  \coordinate (Z3) at (3.25,2.25);
  \coordinate (N1) at (4.30,2.70);
  \coordinate (N2) at (4.30,1.82);
  \coordinate (G1) at (4.25,1.28);
  \coordinate (G2) at (3.85,0.14);
  % Incoming muons
  \draw[feynferm] (L1) -- (S3);
  \draw[feynanti] (L2) -- (S3);
  % s-channel and outgoing Z* bosons
  \draw[feynbos] (S3) -- (V3);
  \draw[feynbos] (V3) -- (Z3);
  % Outgoing neutrinos
  \draw[feynferm] (Z3) -- (N1);
  \draw[feynanti] (Z3) -- (N2);
  % Outgoing gluons
  \draw[feynglu] (V3) -- (G1);
  \draw[feynglu] (V3) -- (G2);
  % Solid black EFT vertex dot
  \fill (V3) circle (2.3pt);
  % Labels
  \node[left] at (L1) {$\mu^-$};
  \node[left] at (L2) {$\mu^+$};
  \node[below] at (1.70,1.20) {$\gamma^*/Z^*$};
  \node[above left] at (2.82,1.84) {$Z^*$};
  \node[right] at (N1) {$\nu_\ell$};
  \node[right] at (N2) {$\bar\nu_\ell$};
  \node[right] at (G1) {$g$};
  \node[right] at (G2) {$g$};
  \node at (2.15,-0.68) {(b)~$\Op{0}$--$\Op{7}$};
\end{tikzpicture}
\hfill
\begin{tikzpicture}[scale=0.84, baseline=0]
  % Panel (c): SM W+W- VBF -> q qbar
  \coordinate (L1) at (0.0,2.70);
  \coordinate (R1) at (4.30,2.70);
  \coordinate (A1) at (1.25,2.46);
  \coordinate (L2) at (0.0,0.0);
  \coordinate (R2) at (4.30,0.0);
  \coordinate (B1) at (1.25,0.24);
  \coordinate (F1) at (2.25,1.35);
  \coordinate (G1) at (3.28,1.35);
  \coordinate (Q1) at (4.30,2.02);
  \coordinate (Q2) at (4.30,0.68);
  % Fermion lines
  \draw[feynferm] (L1) -- (A1);
  \draw[feynferm] (A1) -- (R1);
  \draw[feynanti] (L2) -- (B1);
  \draw[feynanti] (B1) -- (R2);
  % Boson propagators
  \draw[feynbos] (A1) -- (F1);
  \draw[feynbos] (B1) -- (F1);
  \draw[feynbos] (F1) -- (G1);
  % Final-state quarks
  \draw[feynferm] (G1) -- (Q1);
  \draw[feynanti] (G1) -- (Q2);
  % Labels
  \node[left] at (L1) {$\mu^-$};
  \node[right] at (R1) {$\nu_\mu$};
  \node[left] at (L2) {$\mu^+$};
  \node[right] at (R2) {$\bar\nu_\mu$};
  \node[below left] at (1.78,1.94) {$W^-$};
  \node[above left] at (1.78,0.76) {$W^+$};
  \node[above] at (2.85,1.52) {$\gamma^*/Z^*$};
  \node[right] at (Q1) {$q$};
  \node[right] at (Q2) {$\bar q$};
  \node at (2.15,-0.68) {(c)~SM};
\end{tikzpicture}
\caption{Representative tree-level Feynman topologies for $\mum\to\nnjj$. Panel~(a) shows the charged-current $ggW^+W^-$ VBF signal topology probed by $\Op{0}$--$\Op{3}$ together with collinear QED ISR from an incoming muon. Panel~(b) depicts the neutral-current $ggZZ/ggZ\gamma$ signal topology through which $\Op{4}$--$\Op{7}$ enter all three neutrino flavors ($\nu_e,\nu_\mu,\nu_\tau$) and interfere with $\Op{0}$--$\Op{3}$. Panel~(c) illustrates the dominant SM $W^+W^-$ VBF background producing a quark-antiquark pair.}
\label{fig:feynman}
\end{figure}

Figure~\ref{fig:feynman} displays the representative tree-level topologies of $\mum\to\nnjj$.
Evaluating the polarized partonic $W^+_{h_1}W^-_{h_2}\to gg$ cross sections at $\hat{s}\gg M_W^2$ clarifies two striking features of the sensitivity hierarchy and angular kinematics.
First, for $\Op{0}$, the amplitude vanishes identically for opposite-helicity $(h_1,h_2)=(+,-)$ and $(-,+)$ vector bosons and is purely isotropic ($J=0$, $s$-wave, proportional to $\hat{s}^2$) for same-helicity pairs $(+,+)$ and $(-,-)$, yielding $\hat{\sigma}(W^+_{\pm}W^-_{\pm}\to gg) = f_0^2 \hat{s}^3/(32\pi)$.
By contrast, $\Op{1}$ receives a substantial $J=2$ ($d$-wave) contribution in both same- and opposite-helicity channels, with unpolarized squared amplitude proportional to $1 + (10/3)\cos^2\theta^\ast + \cos^4\theta^\ast$, while $\Op{2}$ and $\Op{3}$ contain distinct mixtures of $J=0$ and $J=2$ partial waves.
Because left-handed $\mu^-$ and right-handed $\mu^+$ preferentially radiate opposite-helicity $(W^+_+, W^-_-)$ pairs with leading $1/x$ splitting kernels, the chiral muon beams strongly enhance the $J=2$ $W^+W^-$ VBF contribution of $\Op{1}$ relative to the isotropic $J=0$ operator $\Op{0}$ (lifting the pure VBF cross-section ratio $\sigma_{\mathrm{VBF}}(\Op{1})/\sigma_{\mathrm{VBF}}(\Op{0})$ from the unpolarized value $0.108$ to $0.375$), while the larger neutral-current $s$-channel share of $\Op{1}$ ($37.9\%$ vs.\ $28.7\%$ for $\Op{0}$ at the detector level) raises the inclusive $\mum\to\nnjj$ ratio further to $0.431$.
Second, $\Op{4}$--$\Op{7}$ enter $\nnjj$ only through the neutral-current topology of Fig.~\ref{fig:feynman}(b) across all three neutrino flavors, producing smaller inclusive rates and broader azimuthal distributions in $\Delta\phi_{jj}$ than charged-current VBF because the recoiling $s$-channel $Z^\ast\to\nu\bar\nu$ pair imparts larger transverse momentum to the gluon pair.
Following Refs.~\cite{Ellis:2018cos,Zhang:2023khv}, we translate a contact-interaction coefficient $|f_i|$ into an effective new-physics scale $M_i$ via
\begin{equation}
  |f_i| = \frac{1}{16\,M_i^4}\,, \qquad M_i = \bigl(16\,|f_i|\bigr)^{-1/4}\,,
  \label{eq:scale_def}
\end{equation}
where $10^{-15}\GeV^{-4}=10^{-3}\TeV^{-4}$ corresponds to $M_i=2.81\TeV$.
We quote all Wilson coefficients in units of $10^{-15}\GeV^{-4}$ throughout, and distinguish contact-interaction bounds on $f_i$ from EFT-consistent scale interpretations $M_i$ in Section~\ref{sec:eft}.

\subsection{Multi-operator quadratic morphing}
\label{sec:morphing}

Because the LO SM $\nu\bar\nu q\bar q$ amplitude and the single-insertion dimension-eight $\nu\bar\nu gg$ amplitude do not interfere, the differential cross section in any detector-level phase-space bin $k$ is an exact positive-semidefinite quadratic form in $\vec{f}=(f_0,\dots,f_7)^{\mathsf{T}}$,
\begin{equation}
  \sigma_k(\vec{f}) = \sigma_{0,k} + \vec{f}^{\,\mathsf{T}}\mathbf{Q}_k\vec{f}
  = \sigma_{0,k} + \sum_{i=0}^{7} Q_{k,ii} f_i^2 + 2\sum_{0\le i < j \le 7} Q_{k,ij} f_i f_j\,.
  \label{eq:quad_form}
\end{equation}
The symmetric $8\times 8$ response matrix $\mathbf{Q}_k$ has $8+\binom{8}{2}=36$ independent entries, capturing all intra-quartet and cross-quartet interferences.
No linear term $\sigma_{\mathrm{int}} f_i$ exists at tree level ($\sigma_{\mathrm{int}}^{\mathrm{LO}}\equiv 0$).

To extract $\mathbf{Q}_k$ across all phase-space selections and differential bins simultaneously without generating dozens of independent Monte Carlo samples, we generate a single high-statistics pure-NP sample of $N_{\mathrm{gen}}$ events at a balanced eight-operator benchmark $\vec{f}_{\mathrm{bench}}=(s_0,s_1,\dots,s_7)^{\mathsf{T}}$ chosen so that all eight operators contribute comparably to the benchmark cross section $\sigma_{\mathrm{bench}}$.
Using matrix-element reweighting based on the tree-level amplitudes from \texttt{MadGraph5\_aMC@NLO}~\cite{Alwall:2014hca}, we evaluate the color- and helicity-summed squared matrix element $|\mathcal{M}_e(\vec{f}^{(b)})|^2$ on every parton-level event $e$ across 36 linearly independent basis vectors $\vec{f}^{(b)}$ labeled by $b\in\{i,(ij)\}$, namely the 8 single-operator points $\vec{f}^{(i)}=s_i\hat{e}_i$ ($i=0,\dots,7$) and the 28 pair-operator points $\vec{f}^{(ij)}=s_i\hat{e}_i+s_j\hat{e}_j$ ($0\le i<j\le 7$).
Defining the relative event weights $r_{e,b}=|\mathcal{M}_e(\vec{f}^{(b)})|^2/|\mathcal{M}_e(\vec{f}_{\mathrm{bench}})|^2$, the quadratic identity
\begin{equation}
  \sum_{0\le i<j\le 7} r_{e,(ij)} - 6\sum_{i=0}^{7} r_{e,i} = 1
  \label{eq:quad_id}
\end{equation}
holds on every individual event and provides an event-by-event numerical consistency check (validated further against independent event generations in Appendix~\ref{app:reweight}).
After a single parton-shower and detector simulation of the benchmark sample, the response matrix in any detector-level bin $k$ is obtained directly by summing over the surviving events $e\in k$,
\begin{equation}
  Q_{k,ii} = \frac{\sigma_{\mathrm{bench}}}{N_{\mathrm{gen}}\,s_i^2}\sum_{e\in k} r_{e,i}\,,
  \qquad
  Q_{k,ij} = \frac{\sigma_{\mathrm{bench}}}{2 N_{\mathrm{gen}}\,s_i s_j}\sum_{e\in k}\bigl(r_{e,(ij)} - r_{e,i} - r_{e,j}\bigr)\,.
  \label{eq:Q_recon}
\end{equation}
Because all 36 weights share the same phase-space points, parton showers, and detector fluctuations, cross-point Monte Carlo subtraction noise vanishes completely.

\subsection{Two-layer positivity bounds}
\label{sec:positivity}

Axiomatic principles of UV-complete quantum field theory (unitarity, Lorentz invariance, locality, crossing symmetry, and analyticity of the $2\to 2$ $S$-matrix) impose strict positivity constraints on the second $s$-derivative of forward elastic scattering amplitudes~\cite{Adams:2006sv,Bi:2019phv,Remmen:2019cyz,Zhang:2020jyn,Yamashita:2020gtt,Li:2022ktn}.
Because tree-level collider observables in Eq.~\eqref{eq:quad_form} are invariant under $\vec{f}\to-\vec{f}$, positivity bounds provide crucial complementary theoretical information by carving out a convex cone $\mathcal{C}_{\mathrm{pos}}$ in coefficient space.
We structure the gQGC positivity bounds into two clearly separated layers.

\begin{table}[t]
\centering
\caption{Summary of the eight dimension-eight gQGC operators, showing the gauge sector, explicit Lorentz contraction (with a common $1/16$ normalization), and participation in the Layer-1 elastic positivity inequalities from forward $gV\to gV$ scattering.}
\label{tab:operators}
\footnotesize
\fitwidth{\begin{tabular}{llll}
\toprule
Operator & Gauge sector & Explicit dimension-eight structure ($\times 1/16$) & Positivity role ($gV\to gV$) \\
\midrule
$\mathcal{O}_{gT,0}$ & $G^2 W^2$ & $(G^a_{\mu\nu}G^{a,\mu\nu})(W^I_{\alpha\beta}W^{I,\alpha\beta})$ & Elastic flat ($0$); Layer-2 CS \\
$\mathcal{O}_{gT,1}$ & $G^2 W^2$ & $(G^a_{\mu\nu}W^{I,\mu\nu})(G^a_{\alpha\beta}W^{I,\alpha\beta})$ & $4f_1 + f_2 + 2f_3 \ge 0$ \\
$\mathcal{O}_{gT,2}$ & $G^2 W^2$ & $(G^a_{\mu\nu}G^{a,\nu\rho})(W^I_{\rho\sigma}W^{I,\sigma\mu})$ & $f_2 \ge 0$, $4f_1 + f_2 + 2f_3 \ge 0$ \\
$\mathcal{O}_{gT,3}$ & $G^2 W^2$ & $(G^a_{\mu\nu}W^{I,\nu\rho})(G^a_{\rho\sigma}W^{I,\sigma\mu})$ & $4f_1 + f_2 + 2f_3 \ge 0$ \\
\midrule
$\mathcal{O}_{gT,4}$ & $G^2 B^2$ & $(G^a_{\mu\nu}G^{a,\mu\nu})(B_{\alpha\beta}B^{\alpha\beta})$ & Elastic flat ($0$); Layer-2 CS \\
$\mathcal{O}_{gT,5}$ & $G^2 B^2$ & $(G^a_{\mu\nu}B^{\mu\nu})(G^a_{\alpha\beta}B^{\alpha\beta})$ & $4f_5 + f_6 + 2f_7 \ge 0$ \\
$\mathcal{O}_{gT,6}$ & $G^2 B^2$ & $(G^a_{\mu\nu}G^{a,\nu\rho})(B_{\rho\sigma}B^{\sigma\mu})$ & $f_6 \ge 0$, $4f_5 + f_6 + 2f_7 \ge 0$ \\
$\mathcal{O}_{gT,7}$ & $G^2 B^2$ & $(G^a_{\mu\nu}B^{\nu\rho})(G^a_{\rho\sigma}B^{\sigma\mu})$ & $4f_5 + f_6 + 2f_7 \ge 0$ \\
\bottomrule
\end{tabular}
}
\end{table}

\paragraph{Layer 1 (model-independent elastic $gV\to gV$ bounds).}
Consider forward elastic scattering $g^a(p_1,\epsilon_g)+V(p_2,\epsilon_V)\to g^a(p_1,\epsilon_g)+V(p_2,\epsilon_V)$ in the high-energy limit $s\gg M_W^2$ at $t=0$, where $V=\sum_I c_I W^I + c_B B$ ($\sum_I|c_I|^2+|c_B|^2=1$) is an arbitrary transverse electroweak gauge boson and $\epsilon_g$, $\epsilon_V$ are arbitrary factorizable unit transverse polarization vectors.
Evaluating the forward tree-level amplitude directly from the Lagrangian of Eqs.~\eqref{eq:ops_ww}--\eqref{eq:ops_bb} yields the exact expression
\begin{equation}
  \left.\frac{1}{2}\frac{\partial^2 \mathcal{M}(g^a V\to g^a V;\,s,t=0)}{\partial s^2}\right|_{s=0}
  = \frac{1}{16}\Bigl[f_2^{\mathrm{eff}} + \bigl(2f_1^{\mathrm{eff}} + f_3^{\mathrm{eff}}\bigr)\bigl(|\epsilon_g\cdot\epsilon_V|^2 + |\epsilon_g\cdot\epsilon_V^\ast|^2\bigr)\Bigr] \ge 0\,,
  \label{eq:forward_gV}
\end{equation}
where $f_k^{\mathrm{eff}}=(\sum_I|c_I|^2)f_k + |c_B|^2 f_{k+4}$ ($k=1,2,3$).
Notably, $\Op{0}$ and $\Op{4}$ vanish identically in forward $gV\to gV$ scattering because $G_1^{\mu\nu}G_{2,\mu\nu}=0$ at $p_2=-p_1$, and no pure-gluon ($G^4$) or pure-electroweak ($W^4$, $B^4$) operators enter this channel.
By Cauchy--Schwarz, the polarization invariant $X\equiv|\epsilon_g\cdot\epsilon_V|^2+|\epsilon_g\cdot\epsilon_V^\ast|^2$ spans the exact closed interval $[0,2]$, with $X=0$ attained by orthogonal linear polarizations $(\hat{x},\hat{y})$, $X=1$ by circular helicity states $(\epsilon_+,\epsilon_\pm)$, and $X=2$ by parallel linear polarizations $(\hat{x},\hat{x})$.
Requiring non-negativity across all factorizable polarizations and all mixtures of $W^I$ and $B$ yields four necessary and sufficient model-independent linear inequalities,
\begin{equation}
  f_2 \ge 0\,, \qquad 4f_1 + f_2 + 2f_3 \ge 0\,, \qquad
  f_6 \ge 0\,, \qquad 4f_5 + f_6 + 2f_7 \ge 0\,.
  \label{eq:pos_layer1}
\end{equation}
Table~\ref{tab:operators} summarizes the eight operators and their role in Eq.~\eqref{eq:pos_layer1}.
We emphasize that restricting to factorizable polarizations $|\epsilon_g\rangle\otimes|\epsilon_V\rangle$ is essential~\cite{Bi:2019phv,Zhang:2020jyn}.
As verified explicitly in Appendix~\ref{app:positivity}, an entangled $J_z=0$ helicity superposition does not preserve positivity under $s\leftrightarrow u$ crossing, and indeed a unitary tree-level $(\mathbf{8},\mathbf{3})_0$ heavy scalar $\Phi^{aI}$ coupled via $\Phi^{aI}G^a_{\mu\nu}W^{I,\mu\nu}$ generates $f_1>0$ ($f_0=f_2=f_3=0$), saturating $f_2=0$ and satisfying Eq.~\eqref{eq:pos_layer1} while having a negative naive entangled eigenvalue.
The explicit forward helicity matrix, the derivation of the Layer-2 superposition inequalities below, and the Wilson-coefficient rays of canonical unitary UV completions are summarized in Appendix~\ref{app:positivity}, in agreement with the operator conventions of Ref.~\cite{Guo:2025pht}.

\paragraph{Layer 2 (generalized superposition bounds and UV benchmarks).}
To constrain $\Op{0}$ and $\Op{4}$, one forms a two-particle quantum superposition $|\psi_r\rangle=\cos\theta|g^a,\epsilon_{g,r}\rangle + \eta_r\sin\theta|W^I,\epsilon_{W,r}\rangle$ ($r=1,2$, $\eta_1=\pm\eta_2=\pm 1$).
Forward elastic scattering $|\psi_1\psi_2\rangle\to|\psi_1\psi_2\rangle$ mixes the diagonal pure-gauge amplitudes $A_{gg}=\mathcal{M}(gg\to gg)/s^2\ge 0$ and $A_{WW}=\mathcal{M}(WW\to WW)/s^2\ge 0$ with the inelastic transitions $B_{gg\to WW}=\mathcal{M}(gg\to WW)/s^2$ and $B_{gW\to Wg}=\mathcal{M}(gW\to Wg)/s^2$.
Minimizing over the mixing angle $\theta\in[0,\pi/2]$ and both relative signs $\eta_1\eta_2=\pm 1$ yields the exact Cauchy--Schwarz inequalities
\begin{equation}
\begin{aligned}
  \bigl|8f_0 + f_2\bigr| &\le f_2 + 16\sqrt{A_{gg}^{xx} A_{WW}^{yy}}\,, \\
  \bigl|8f_0 + 4f_1 + 3f_2 + 2f_3\bigr| &\le (4f_1 + f_2 + 2f_3) + 16\sqrt{A_{gg}^{xx} A_{WW}^{xx}}\,, \\
  \bigl|f_2 + 2f_3\bigr| &\le f_2 + 16\sqrt{A_{gg}^{xy} A_{WW}^{xy}}\,, \\
  \bigl|4f_1 + f_2\bigr| &\le (4f_1 + f_2 + 2f_3) + 16\sqrt{A_{gg}^{xy} A_{WW}^{xy}}\,,
\end{aligned}
\label{eq:pos_layer2}
\end{equation}
together with the identical set for $(f_4,f_5,f_6,f_7)$ upon $W\to B$.
Equation~\eqref{eq:pos_layer2} transparently explains why $f_0$ and $f_4$ cannot carry a model-independent sign bound.
Integrating out a heavy singlet scalar $\phi$ with $\mathcal{L}\supset (c_g/4)\phi G^2 + (c_W/4)\phi W^2$ yields $f_0\propto c_g c_W$ (which can have either sign) while simultaneously generating $A_{gg}\propto c_g^2>0$ and $A_{WW}\propto c_W^2>0$ such that Eq.~\eqref{eq:pos_layer2} is saturated.
Conversely, whenever external collider or theoretical bounds limit the pure-gauge sector $\sqrt{A_{gg}A_{VV}}$, Eq.~\eqref{eq:pos_layer2} directly bounds $|f_0|$ and $|f_4|$.
Canonical unitary UV completions populate distinct rays inside $\mathcal{C}_{\mathrm{pos}}$.
A heavy singlet spin-2 resonance ($T_G^{\mu\nu}T_{W,\mu\nu}$) sits along $(f_0,f_1,f_2,f_3)\propto(-1/4,0,1,0)$, a singlet pseudoscalar along $(0,-1,0,2)$ (saturating $4f_1+f_2+2f_3=0$), a colored-weak scalar $\Phi^{aI}$ along $(0,1,0,0)$ (saturating $f_2=0$), a colored-weak pseudoscalar $\widetilde{\Phi}^{aI}$ along $(-1,-1,4,0)$ (saturating $4f_1+f_2+2f_3=0$), and non-Abelian Born--Infeld dynamics $4\Tr(F^4)-(\Tr F^2)^2$ (with $F=G+W$) along $(-1,-2,8,4)$ strictly inside the cone.

\section{Event simulation and beam radiation}
\label{sec:simulation}

\subsection{Parton-level generation and matrix-element reweighting}
\label{sec:mc_slicing}

Parton-level events for $\mum$ collisions at $\sqrt{s}=10\TeV$ are generated at leading order using \texttt{MadGraph5\_aMC@NLO} v3.7.1~\cite{Alwall:2014hca} with a Universal FeynRules Output (UFO)~\cite{Degrande:2011ua} model generated from Eq.~\eqref{eq:lagrangian} via \texttt{FeynRules}~\cite{Alloul:2013bka}, whose four-point vertices ($ggW^+W^-$, $ggZZ$, $ggZ\gamma$, and $gg\gamma\gamma$) are verified symbolically and numerically against Eq.~\eqref{eq:lagrangian} to $3\times 10^{-14}$ relative accuracy.
The SM background $\mum\to\nnjj$ ($\nu\bar\nu q\bar q$ summed over all three neutrino flavors and four light quark flavors) and the pure new-physics signal $\mum\to\nu\bar\nu gg$ are generated with common parton-level fiducial cuts requiring $p_T^j > 20\GeV$, $|\eta_j| < 5.0$, and $\Delta R_{jj} > 0.4$.
Aligned with previous phenomenological studies in this channel~\cite{Yang:2023gos,Zhang:2023khv}, our background model focuses on the irreducible light-flavor $\nnjj$ process together with the representative fake-$\pTmiss$ channel $\gamma\gamma\to jj$ (Section~\ref{sec:isr_ewpdf}).
Additional reducible backgrounds, namely boosted hadronic diboson and top-pair production ($\nu\bar\nu W_{\mathrm{had}}W_{\mathrm{had}}$, $\nu\bar\nu Z_{\mathrm{had}}Z_{\mathrm{had}}$, and $\nu\bar\nu t_{\mathrm{had}}\bar t_{\mathrm{had}}$, where multi-TeV decay products merge into single $R=0.5$ jets) and $\nu\bar\nu b\bar b$, are quantified separately through the same detector and frozen MLP chain in Appendix~\ref{app:diboson}.
As shown there, although the frozen MLP passes only $0.067\%$--$0.069\%$ of preselected $\nu\bar\nu WW/\nu\bar\nu ZZ$ events (compared with $1.75\%$ of preselected SM $\nu\bar\nu q\bar q$ above $1\TeV$), the large raw diboson cross sections leave an untagged SR yield comparable to SM $\nu\bar\nu q\bar q$, and reducing their impact to the few-percent level ($+2.9\%$--$+4.9\%$ in SR and $+5.8\%$--$+6.5\%$ in CR$+$SR across all eight operators at the medium working point, with $M_i^\ast$ shifting by at most $0.04\TeV$) relies on assumed $W/Z$-, top-, and $b$-tagging vetoes.
We also check the forward-muon-loss diboson process $\mum\to\mu^\pm\nu W^\mp_{\mathrm{had}}Z_{\mathrm{had}}$ ($|\eta_\mu|>2.5$) in Appendix~\ref{app:diboson}, while other mismeasured lepton-veto channels such as $\mum\to q\bar q$ with ISR or $\gamma W\to jj\mu$ are left for full-detector studies.

\begin{table}[tbp]
\centering
\caption{Summary of simulated Monte Carlo samples at $\sqrt{s}=10\TeV$, comparing fixed-order (FO) idealized beams and collinear $+$QED ISR. Listed are the generated event counts $N_{\mathrm{gen}}$, parton-level fiducial cross sections $\sigma_{\mathrm{gen}}$, and detector-level efficiencies $\varepsilon_{N_j\ge 2}$ for events with at least two reconstructed Valencia jets ($R=0.5$, $p_T^j\ge 20\GeV$, $|\eta_j|\le 2.5$). The $+$QED ISR slice 1 contains $96{,}671$ unweighted events after generator unweighting.}
\label{tab:simulation}
\footnotesize
\fitwidth{\begin{tabular}{llrrrrrr}
\toprule
 & & \multicolumn{3}{c}{FO idealized} & \multicolumn{3}{c}{$+$QED ISR} \\
\cmidrule(lr){3-5}\cmidrule(lr){6-8}
Sample & Parton $m_{jj}$ & $N_{\mathrm{gen}}$ & $\sigma_{\mathrm{gen}}$ [fb] & $\varepsilon_{N_j\ge 2}$ & $N_{\mathrm{gen}}$ & $\sigma_{\mathrm{gen}}$ [fb] & $\varepsilon_{N_j\ge 2}$ \\
\midrule
SM $\nu\bar\nu jj$ (slice 0) & $[0,0.5]\TeV$ & 100k & 1440.12 & 52.3\% & 100k & 1424.00 & 51.8\% \\
SM $\nu\bar\nu jj$ (slice 1) & $[0.5,1.5]\TeV$ & 100k & 9.038 & 78.2\% & 96.7k & 8.809 & 76.8\% \\
SM $\nu\bar\nu jj$ (slice 2) & $[1.5,3.0]\TeV$ & 200k & 1.556 & 85.0\% & 200k & 1.488 & 81.6\% \\
SM $\nu\bar\nu jj$ (slice 3) & $>3.0\TeV$ & 200k & 0.525 & 88.4\% & 200k & 0.492 & 84.5\% \\
\midrule
SM $\nu\bar\nu jj$ (slice sum) & Inclusive & 600k & 1451.24 & --- & 596.7k & 1434.79 & --- \\
Pure NP ($\vec{f}_{\mathrm{bench}}$, 36-basis) & Inclusive & 400k & 14.003 & 99.5\% & 400k & 12.220 & 99.5\% \\
EVA $\gamma\gamma\to jj$ & $>1.0\TeV$ & 100k & 7.860 & 65.5\% & --- & --- & --- \\
\bottomrule
\end{tabular}
}
\end{table}

Because the inclusive light-flavor SM $\mum\to\nnjj$ cross section ($1.45\pb$) is dominated by resonant $W$ and $Z$ decays near $m_{jj}\approx 85\GeV$, an unbinned inclusive sample would place only $0.036\%$ of its events above $m_{jj}=3\TeV$, where dimension-eight sensitivity peaks.
We therefore partition the SM background generation into four disjoint parton-level dijet-mass slices ($[0,0.5]$, $[0.5,1.5]$, $[1.5,3.0]$, and $>3.0\TeV$), generating 200{,}000 events in each of the two high-mass slices for both fixed-order (FO) idealized beams and collinear $+$QED ISR beams (modeled via the muon structure function without explicit photon cuts, Section~\ref{sec:isr_ewpdf}; Table~\ref{tab:simulation}).
Above $3\TeV$, this corresponds to an effective integrated luminosity of $380\ab$ ($38\times L$), keeping Monte Carlo statistical uncertainties on the Wilson-coefficient bounds $|f_i|\propto B^{1/4}$ below $0.3\%$, negligible compared with the $5\%$ and $10\%$ systematic benchmarks.
Summing the four slices reproduces independent inclusive SM runs within $1\%$ ($1.451\pb$ vs.\ $1.437\pb$ for FO, and $1.435\pb$ vs.\ $1.425\pb$ for $+$QED ISR).

For the pure new-physics signal, we generate a single 400{,}000-event sample for each beam configuration at the balanced eight-operator benchmark point
\begin{equation}
  \vec{f}_{\mathrm{bench}} = \bigl(1.0,\,1.5,\,2.8,\,2.8,\,3.0,\,4.3,\,7.7,\,7.7\bigr)\times 10^{-14}\GeV^{-4}\,,
  \label{eq:fbench}
\end{equation}
chosen so that each operator supplies $5.5\%$--$8.1\%$ of the benchmark cross section ($\sigma_{\mathrm{bench}}=14.003\fb$ for FO and $12.220\fb$ for $+$QED ISR).
For every generated parton-level event, we compute the 36 squared-amplitude weights $r_{e,b}$ across the 8 single-operator and 28 pair-operator basis points defined in Section~\ref{sec:morphing} using the standalone \texttt{MadGraph5\_aMC@NLO} amplitudes.
The event-by-event quadratic identity of Eq.~\eqref{eq:quad_id} is satisfied to a maximum relative error of $9.5\times 10^{-15}$ (FO) and $7.3\times 10^{-15}$ ($+$QED ISR) across all 800{,}000 pure-NP events, and independent parton-level cross-validation against six single- and mixed-operator runs confirms agreement within $-0.30\%$ to $+0.67\%$ (Appendix~\ref{app:reweight}).

\subsection{Parton showering and detector reconstruction}
\label{sec:detector}

Parton-level events are passed to \texttt{Pythia~8.3}~\cite{Bierlich:2022pfr,Sjostrand:2014zea} for parton showering and hadronization, with multiple parton interactions and duplicate lepton-beam QED showering disabled so that initial-state radiation is controlled exclusively at the matrix-element level.
Detector response is modeled with \texttt{Delphes~3}~\cite{deFavereau:2013fsa} using the standard Muon Collider Card~\cite{Accettura:2023ked}.
Tracking, electromagnetic calorimetry, and hadronic calorimetry cover the fiducial pseudorapidity range $|\eta|\le 2.5$ in a $3.57\,\mathrm{T}$ solenoidal magnetic field.
Jets are reconstructed by clustering particle-flow candidates with the inclusive Valencia (VLC) algorithm~\cite{Boronat:2016tgd} ($R=0.5$, $\beta=1$, $\gamma=1$) down to $p_T^j\ge 20\GeV$, with jet energy resolution smearing of $2\%$ in the barrel ($|\eta|<0.76$) and $5\%$ in the endcaps ($0.76\le|\eta|\le 2.5$).
Missing transverse momentum $\vec{p}_T^{\mathrm{miss}}$ is reconstructed from all particle-flow objects within detector acceptance.
Alternative jet-radius clustering modules and flavor-tagging collections not used in this analysis are omitted from the execution path without altering any module feeding the reconstructed $R=0.5$ Valencia jets or $\vec{p}_T^{\mathrm{miss}}$, verified to reproduce the full card on identical HepMC inputs to within statistical jet-smearing fluctuations ($-0.14\%$ in mean $m_{jj}$).
Events are required to contain at least two reconstructed Valencia jets with $p_T^j\ge 20\GeV$ and $|\eta_j|\le 2.5$, ordered by decreasing transverse momentum.

\subsection{Radiative beam effects and photon-induced backgrounds}
\label{sec:isr_ewpdf}

At $\sqrt{s}=10\TeV$, collinear radiation from the incoming muons modifies high-mass cross sections through two distinct mechanisms that must be treated without double counting.
First, collinear photon emission reduces the effective $\mum$ center-of-mass energy $\sqrt{\hat{s}}=\sqrt{x_1 x_2 s}$.
We incorporate this effect directly in the full $2\to 4$ matrix-element generation $\mum\to\nnjj$ by implementing the exact analytic leading-log Kuraev--Fadin / Skrzypek--Jadach~\cite{Kuraev:1985hb,Skrzypek:1990qs,Frixione:2019lga} muon structure function $D_\mu(x,Q^2)$ with physical muon mass $m_\mu=0.105658\GeV$ and radiation parameter $\beta_\mu(Q^2)=(\alpha_{\mathrm{EM}}/\pi)[\ln(Q^2/m_\mu^2)-1]$, satisfying $\int_0^1 D_\mu(x,Q^2)\,\dd x=0.99998$ across $Q\in[0.5,10]\TeV$.
Because the full $2\to 4$ kinematics are retained, this $+$QED ISR calculation preserves the exact final-state neutrino momenta and $\pTmiss$ distribution while softening the high-$m_{jj}$ tail.

\begin{figure}[tbp]
\centering
\includegraphics[width=0.98\textwidth]{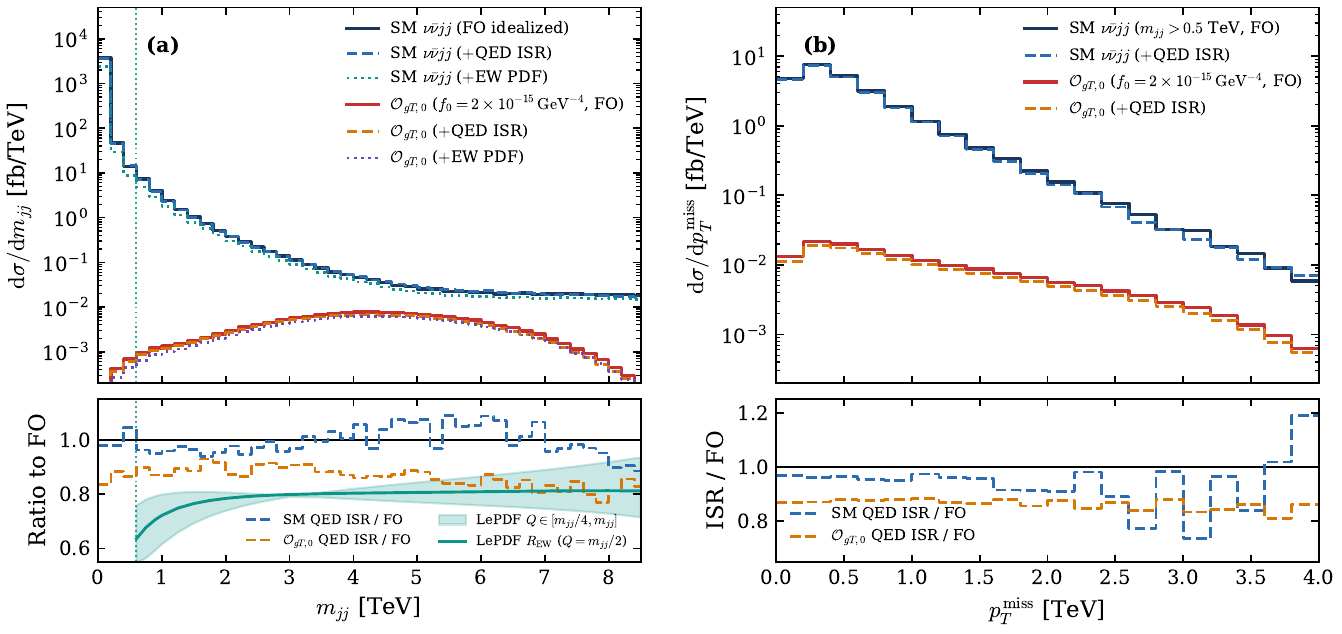}
\caption{Detector-level differential cross sections for SM $\nnjj$ and pure-NP $\Op{0}$ ($f_0=2\times 10^{-15}\GeV^{-4}$) comparing FO idealized beams, full $2\to 4$ $+$QED ISR, and resummed \texttt{LePDF} 6FS $+$EW PDFs. Panel~(a) shows the dijet invariant mass $m_{jj}$ across all $N_j\ge 2$ events together with the ratio to FO and the \texttt{LePDF} factorization-scale band $Q\in[m_{jj}/4,m_{jj}]$ above the vertical dotted line at $m_{jj}=0.6\TeV$ ($Q_{\min}=150\GeV>M_W$). Panel~(b) shows the missing transverse momentum $\pTmiss$ for $m_{jj}>0.5\TeV$ and its ISR-to-FO ratio.}
\label{fig:isr_ewpdf}
\end{figure}

Second, in the $W^+W^-$ VBF regime ($m_{jj}\gg M_W$), large electroweak collinear logarithms $\alpha_{\mathrm{EW}}\ln(Q^2/M_W^2)$ are resummed by electroweak DGLAP evolution~\cite{Han:2020uid,Ruiz:2021tdt,Garosi:2023bvq}.
Because resummed EW PDFs simultaneously include QED DGLAP evolution of the muon beams, applying them on top of $+$QED ISR events would double count collinear photon emission.
We therefore evaluate the resummed EW-PDF effect cleanly by forming the helicity-resolved $W^+W^-$ luminosity ratio $R_{\mathrm{EW}}(m_{jj})$ between the six-flavor \texttt{LePDF} muon grids (\texttt{LePDF\_mu\_6FS} and \texttt{LePDF\_mub\_6FS})~\cite{Garosi:2023bvq} and the unresummed leading-order effective vector boson approximation (LO EVA)~\cite{Ruiz:2021tdt} at factorization scale $Q=m_{jj}/2$ (with a scale-variation envelope $Q\in[m_{jj}/4,m_{jj}]$), restricted to $m_{jj}\ge 0.6\TeV$ where $Q\ge 150\GeV>M_W$.
At the parton level, the LO EVA cross section for $W^+W^-\to gg$ validated in \texttt{MadGraph5\_aMC@NLO} (\texttt{pdlabel=eva}, dynamical scale $H_T/2$) gives $0.670\fb$ at $f_0=10^{-14}\GeV^{-4}$, closely matching the analytic \texttt{LePDF} 6FS integral ($0.646\fb$).
Across $m_{jj}\in[1,7]\TeV$, the resummation factor $R_{\mathrm{EW}}(m_{jj})$ rises smoothly from $0.722$ at $1\TeV$ to $0.799$ at $3\TeV$ and $0.811$ at $7\TeV$, corresponding to an overall $-18\%$ to $-20\%$ suppression of VBF rates relative to FO.
To construct the $+$EW PDF benchmark without double counting or mis-scaling neutral-current processes, we reweight the VBF-dominated FO SM $\nnjj$ background and the FO $G^2 W^2$ block ($\Op{0}$--$\Op{3}$) event by event with $R_{\mathrm{EW}}(m_{jj})$, while retaining the exact $2\to 4$ $+$QED ISR matrix elements for the pure $s$-channel $G^2 B^2$ sector ($\Op{4}$--$\Op{7}$), which has no $W^+W^-$ VBF contribution.
Inspecting the parton-level neutrino-flavor composition of the full $2\to 4$ SM $\nnjj$ sample (defining the neutral-current $s$-channel fraction via lepton-flavor universality from the pure neutral-current $\nu_e$ and $\nu_\tau$ channels as $f_{\mathrm{NC}}=\tfrac{3}{2}(\sigma_{\nu_e}+\sigma_{\nu_\tau})/\sigma_{\mathrm{tot}}$, neglecting the small $\nu_\mu$ interference) reveals a clean kinematic transition across $m_{jj}$.
Below $m_{jj}=4.0\TeV$, $97\%$--$99.6\%$ of SM $\nnjj$ events proceed through $W^+W^-$ VBF (and $92\%$ remain VBF in $m_{jj}\in[4.0,5.5]\TeV$), whereas above $m_{jj}=5.5\TeV$ neutral-current $s$-channel $\mum\to q\bar q Z(\to\nu\bar\nu)$ becomes dominant ($\approx 60\%$ for $m_{jj}>5.5\TeV$ and $77.6\%$ above $6.5\TeV$, predominantly at the on-shell $Z$ pole).
This high-mass crossover explains both the flattening of the SM $m_{jj}$ tail above $5\TeV$ and the slight radiative-return enhancement ($\mathrm{ISR}/\mathrm{FO}>1$) in $m_{jj}\in[4.5,7.0]\TeV$ visible in Fig.~\ref{fig:isr_ewpdf}(a).
Because our primary $+$QED ISR benchmark and nine-source systematic fits use the exact $2\to 4$ matrix elements throughout, both topologies are modeled exactly in our main limits, whereas applying $R_{\mathrm{EW}}(m_{jj})$ uniformly to FO SM and FO $G^2 W^2$ in the comparative $+$EW PDF column is an approximation on their neutral-current $s$-channel fractions.
As a flavor-separated cross-check inside the MLP signal region, restricting $R_{\mathrm{EW}}(m_{jj})$ strictly to the extracted VBF components of both SM and $G^2 W^2$ while retaining collinear QED ISR on their $s$-channel components shifts the $+$EW PDF $S=2$ exclusion limits on $\Op{0}$--$\Op{3}$ to $0.938$, $1.429$, $2.648$, and $2.597\times 10^{-15}\GeV^{-4}$, remaining within $+0.6\%$ to $+1.3\%$ of the $+$QED ISR baseline.

Figure~\ref{fig:isr_ewpdf} compares the resulting detector-level $m_{jj}$ and $\pTmiss$ distributions across the three beam descriptions.
For the hard $\Op{0}$ signal, collinear QED ISR suppresses the differential cross section smoothly by $11\%$--$15\%$ across $m_{jj}\in[1,7]\TeV$ ($-12.7\%$ on the inclusive eight-operator benchmark rate), whereas the SM $\nnjj$ spectrum drops by only $3\%$--$5\%$ near $m_{jj}\sim 1\text{--}3\TeV$ because the softer $m_{jj}$ slope partially compensates the reduced partonic energy.
Under resummed \texttt{LePDF} 6FS evolution applied across the VBF-modeled templates, both the SM background and the $G^2 W^2$ signal experience an $\approx 20\%$ rate reduction across the $3\text{--}7\TeV$ sensitivity window, with factorization-scale variation $Q\in[m_{jj}/4,m_{jj}]$ spanning roughly $\pm 5\%$ in differential rate.

Finally, we check the photon-induced dijet background $\gamma\gamma\to jj$, which has no true neutrinos but can mimic $\nnjj$ if calorimeter energy fluctuations of multi-TeV jets generate fake $\pTmiss$.
Generating 100{,}000 EVA $\gamma\gamma\to jj$ events with $m_{jj}^{\mathrm{parton}}>1\TeV$ yields $\sigma_{\mathrm{gen}}=7.860\fb$, of which $65.5\%$ pass $N_j\ge 2$ (Table~\ref{tab:simulation}).
As quantified in Section~\ref{sec:ml}, requiring $\pTmiss>100\GeV$ already removes $84.8\%$ of those two-jet events, and the optimized classifier suppresses the residual $\gamma\gamma\to jj$ leakage to $5.1\%$ of the SM $\nnjj$ background (or $1.2\%$ upon adding an explicit fake-$\pTmiss$ azimuthal veto $\min\Delta\phi(j,\vec{p}_T^{\mathrm{miss}})>0.4$).

\section{Machine-learning event selection}
\label{sec:ml}

\subsection{Preselection and supervised classifiers}
\label{sec:ml_models}

Before multivariate classification, we apply a minimal detector-level preselection requiring $m_{jj}>500\GeV$ and $\pTmiss>100\GeV$ on top of $N_j\ge 2$.
This preselection removes $99.35\%$ of the inclusive SM $\nnjj$ cross section (eliminating the resonant $W/Z\to jj$ peak) and $84.8\%$ of $\gamma\gamma\to jj$, while retaining $97.80\%$ of the pure-NP benchmark signal.
Because the surviving SM cross section spans only a modest dynamic range above $m_{jj}=500\GeV$, supervised classifiers can be trained directly with exact physical SM cross-section weights without mini-batch variance instability, targeting the true Neyman--Pearson log-likelihood ratio $\ln[p_{\mathrm{NP}}(\mathbf{x})/p_{\mathrm{SM}}(\mathbf{x})]$.

Each preselected event is represented by 14 rotationally invariant detector-level observables constructed strictly from the two leading Valencia jets, the reconstructed $\vec{p}_T^{\mathrm{miss}}$, and the jet multiplicity,
\begin{equation}
\begin{aligned}
  \mathbf{x} = \bigl(&E_1,\,E_2,\,p_{T1},\,p_{T2},\,|\eta_1|,\,|\eta_2|,\,\pTmiss,\,m_{jj}, \\
  &\Delta\phi_{jj},\,|\Delta\eta_{jj}|,\,p_{T,jj},\,\min\Delta\phi(j,\vec{p}_T^{\mathrm{miss}}),\,M_{\mathrm{rec}},\,N_j\bigr)\,,
\end{aligned}
  \label{eq:ml_features}
\end{equation}
where $M_{\mathrm{rec}}=\operatorname{sgn}(M_{\mathrm{rec}}^2)\sqrt{|M_{\mathrm{rec}}^2|}$ is the signed dijet recoil mass computed from $M_{\mathrm{rec}}^2=(\sqrt{s}-E_1-E_2)^2-|\vec{p}_1+\vec{p}_2|^2$.
Supplying these azimuthal invariants explicitly avoids wasting network capacity on reconstructing nonlinear mass and angular combinations from raw Cartesian components and provides direct sensitivity to fake-$\pTmiss$ topologies via $\min\Delta\phi(j,\vec{p}_T^{\mathrm{miss}})$.

To compare modern supervised ML selection against earlier paradigms in the $\nnjj$ channel, we train two supervised classifiers in this work using strictly out-of-fold (2-fold cross-validation) scoring on the FO idealized samples, and apply the two-fold ensemble unchanged to the $+$QED ISR and $\gamma\gamma\to jj$ datasets.
The ML methods are applied with the help of \texttt{MLAnalysis}~\cite{Guo:2023nfu} and \texttt{SMEFT-Pheno-Agent}~\cite{Guo:2026ifi}.
\begin{enumerate}
\item Multilayer perceptron (MLP)~\cite{Baldi:2014kfa,Radovic:2018dip} with three ReLU hidden layers $(128,64,32)$, $L_2$ regularization $\alpha=10^{-4}$, Adam optimization~\cite{Kingma:2014vow}, early stopping, and exact physical SM cross-section sample weights balanced to equal total signal and background weight.
\item Gradient-boosted decision trees (GBDT)~\cite{Friedman:2001wbq} built with the histogram classifier in \texttt{scikit-learn}~\cite{Pedregosa:2011ork} (250 boosting iterations, maximum depth 6, learning rate $0.05$, $L_2$ leaf regularization $1.0$) and trained with the same physical sample weights.
\end{enumerate}
We benchmark these two supervised classifiers directly against two published selections at the same collision energy and luminosity, namely the unsupervised auto-encoder (AE) analysis of Ref.~\cite{Zhang:2023khv} ($|f_0|_{S=2}<1.11\times 10^{-15}\GeV^{-4}$, interval width $w=2.22\times 10^{-15}\GeV^{-4}$) and the traditional kinematic cut-based analysis of Ref.~\cite{Yang:2023gos} ($|f_0|_{S=2}<1.24\times 10^{-15}\GeV^{-4}$, $w=2.48\times 10^{-15}\GeV^{-4}$, also quoted as the conventional baseline in Ref.~\cite{Zhang:2023khv}), forming a four-method benchmark.

On the preselected phase space (weighted by physical SM and $\Op{0}$ cross sections), the diagnostic ROC areas under the curve are $0.9882$ for the MLP and $0.9876$ for the GBDT.
While ROC AUC confirms strong overall discrimination, collider sensitivity to dimension-eight operators is governed by the extreme high-purity signal tail, where small differences in background rejection directly alter the expected limit.

\subsection{Logit-space working-point optimization}
\label{sec:logit_opt}

A binary classifier outputs a posterior probability $s=\sigma(z)=1/(1+\eu^{-z})$, where $z=\ln[s/(1-s)]$ is the unsaturated pre-softmax logit (or raw boosting margin for GBDT).
In the high-purity regime where $s$ approaches unity, a linear grid in $s$ compresses orders of magnitude in $1-s$ into a tiny interval near $s=1$, obscuring the true statistical optimum.
We therefore optimize the working point directly in logit space $z$ by minimizing the expected $S=2$ exclusion width $w(\Op{0})=2|f_0|_{S=2}$ derived from the exact exclusion-Asimov profiled Poisson likelihood~\cite{Cowan:2010js}.
For expected background $B$, signal $S$, and fractional background normalization uncertainty $\delta_{\mathrm{sys}}$, the exclusion-Asimov test statistic $q_{\mathrm{excl}}=Z^2$ tested against the nominal SM expectation $n^{\mathrm{SM}}=B$ with Gaussian nuisance parameter $\theta\sim\mathcal{N}(0,\delta_{\mathrm{sys}}^2)$ is
\begin{equation}
  q_{\mathrm{excl}}(B,S;\delta_{\mathrm{sys}}) = \min_{\theta}\left\{
    2\left[B\ln\frac{B}{B(1+\theta)+S} + B(1+\theta) + S - B\right]
    + \frac{\theta^2}{\delta_{\mathrm{sys}}^2}
  \right\}\,,
  \label{eq:asimov_single}
\end{equation}
which reduces to $q_{\mathrm{excl}}=2[B\ln(B/(B+S))+S]$ at $\delta_{\mathrm{sys}}=0$, while expected discovery reach ($S=5$) is evaluated with the corresponding discovery-Asimov statistic $q_{\mathrm{disc}}=2[(B+S)\ln(1+S/B)-S]$.

\begin{figure}[tbp]
\centering
\includegraphics[width=0.98\textwidth]{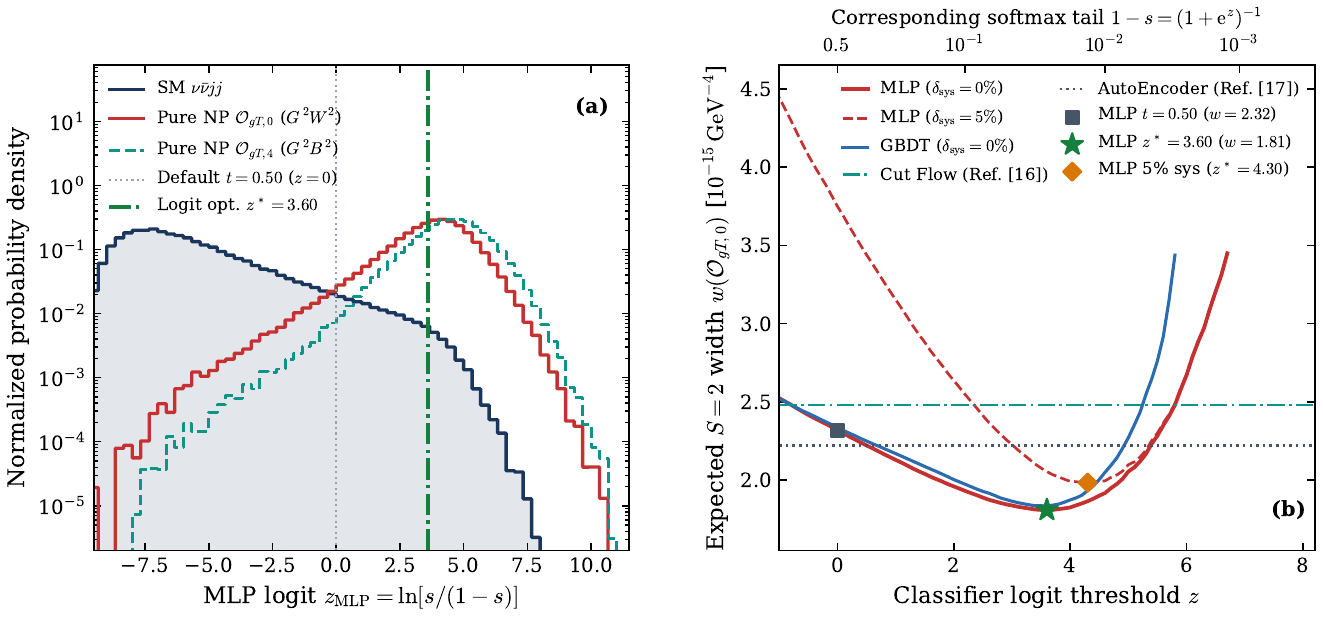}
\caption{Physics-driven machine-learning selection and logit-space optimization on the preselected FO idealized dataset. Panel~(a) shows normalized out-of-fold MLP logit distributions $z_{\mathrm{MLP}}=\ln[s/(1-s)]$ for SM $\nnjj$, $\Op{0}$ ($G^2 W^2$), and $\Op{4}$ ($G^2 B^2$), marking the default $t=0.50$ ($z=0$) boundary and the optimal working point $z^\ast=3.60$. Panel~(b) displays the expected $S=2$ exclusion width $w(\Op{0})$ as a function of the logit threshold $z$ (with the corresponding softmax tail $1-s$ along the top axis) for our two supervised classifiers, MLP ($\delta_{\mathrm{sys}}=0\%$ and $5\%$) and GBDT, benchmarked against the published auto-encoder of Ref.~\cite{Zhang:2023khv} ($w=2.22\times 10^{-15}\GeV^{-4}$) and the traditional kinematic cut-based analysis of Ref.~\cite{Yang:2023gos} ($w=2.48\times 10^{-15}\GeV^{-4}$).}
\label{fig:ml_logit}
\end{figure}

Figure~\ref{fig:ml_logit} illustrates the logit-space distributions and four-method interval-width comparison.
Panel~(a) demonstrates that although the MLP is trained on the balanced eight-operator benchmark, both the $G^2 W^2$ ($\Op{0}$) and $G^2 B^2$ ($\Op{4}$) signals concentrate cleanly in $z_{\mathrm{MLP}}\in[3,8]$, whereas the SM background drops steeply across four orders of magnitude above $z_{\mathrm{MLP}}=0$.
Panel~(b) reveals a broad, well-resolved minimum in $w(\Op{0})$ in logit space.
At the default classification boundary $t=0.50$ ($z=0$), the MLP achieves $w=2.318\times 10^{-15}\GeV^{-4}$ ($|f_0|<1.159\times 10^{-15}\GeV^{-4}$), improving upon the traditional cut-based benchmark of Ref.~\cite{Yang:2023gos} ($w=2.48\times 10^{-15}\GeV^{-4}$) yet sitting slightly above the published auto-encoder of Ref.~\cite{Zhang:2023khv} ($w=2.22\times 10^{-15}\GeV^{-4}$).
Scanning in logit space locates the true minimum at $z^\ast=3.60$ ($1-s^\ast=2.66\times 10^{-2}$), sharpening the single-bin MLP bound by $22.0\%$ to $w=1.808\times 10^{-15}\GeV^{-4}$ ($|f_0|<0.904\times 10^{-15}\GeV^{-4}$, $M_0>2.88\TeV$) with $B=294.4$ expected SM events ($10{,}411$ Monte Carlo background events, relative Monte Carlo uncertainty $1.19\%$), outperforming both the published cut-based ($-27.1\%$) and auto-encoder ($-18.6\%$) projections (which used independent event samples and single-bin significance definitions).
The GBDT tracks the MLP closely with an optimum at the same threshold $z^\ast=3.60$ and $w=1.834\times 10^{-15}\GeV^{-4}$ ($|f_0|<0.917\times 10^{-15}\GeV^{-4}$).
When a $5\%$ background systematic uncertainty is included in Eq.~\eqref{eq:asimov_single}, the MLP optimum automatically shifts upward to $z^\ast=4.30$ ($1-s^\ast=1.34\times 10^{-2}$, $w=1.984\times 10^{-15}\GeV^{-4}$), trading a modest fraction of signal efficiency for higher signal-to-background ratio.
We adopt the MLP selection $z_{\mathrm{MLP}}\ge 3.60$ as the unified signal region (SR) for all downstream scenarios and differential fits so that FO, $+$QED ISR, and $+$EW PDF comparisons share an identical detector acceptance.

At this nominal working point $z_{\mathrm{MLP}}\ge 3.60$, 19 out of 65{,}510 detector-level $\gamma\gamma\to jj$ events survive ($\sigma_{\gamma\gamma}=1.49\times 10^{-3}\fb$), representing $5.07\%$ of the SM $\nnjj$ background ($2.94\times 10^{-2}\fb$).
These residual events arise from 5\% endcap jet energy fluctuations of back-to-back multi-TeV jets whose fake $\vec{p}_T^{\mathrm{miss}}$ is nearly collinear with one jet.
Imposing an explicit azimuthal veto $\min\Delta\phi(j,\vec{p}_T^{\mathrm{miss}})>0.4$ reduces the $\gamma\gamma\to jj$ leakage by a factor of four to $1.24\%$ ($4/65{,}510$ events, $\sigma_{\gamma\gamma}=3.14\times 10^{-4}\fb$) while relaxing $|f_0|_{S=2}$ by only $+4.6\%$ ($0.904\times 10^{-15}\to 0.946\times 10^{-15}\GeV^{-4}$), confirming that photon-induced dijet production is subdominant and controllable.

\subsection{Differential binning for degeneracy breaking}
\label{sec:diff_likelihood}

Although a single counting region already bounds all eight Wilson coefficients inside a closed quadratic ellipsoid via Eq.~\eqref{eq:quad_form}, strong multi-operator correlations elongate its major axes and prevent separating EFT excesses from systematic background variations directly within the fit.
Within the high-purity signal region $z_{\mathrm{MLP}}\ge 3.60$, the eight operators still exhibit distinct kinematic shapes inherited from their Lorentz contractions and electroweak production topologies.

\begin{figure}[tbp]
\centering
\includegraphics[width=\linewidth]{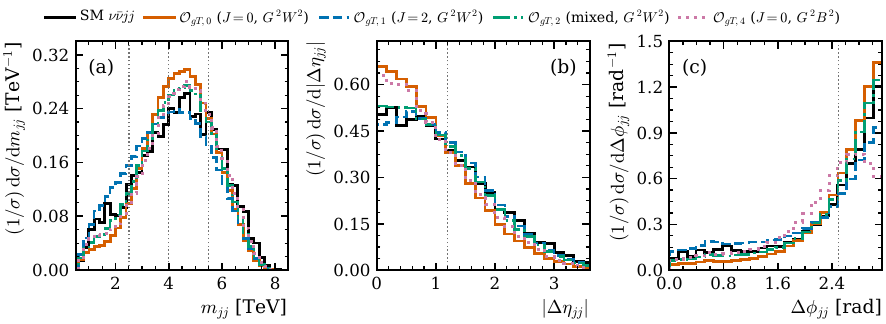}
\caption{Normalized detector-level kinematic distributions inside the MLP signal region ($z_{\mathrm{MLP}}\ge 3.60$, $+$QED ISR) for SM $\nnjj$ and four representative gQGC operators illustrating distinct Lorentz and gauge classes, namely $\Op{0}$ ($J=0$, $G^2 W^2$), $\Op{1}$ ($J=2$, $G^2 W^2$), $\Op{2}$ (mixed, $G^2 W^2$), and $\Op{4}$ ($J=0$, $G^2 B^2$). Vertical dotted lines mark the bin boundaries of the 16-bin differential likelihood in $m_{jj}$ (panel~a), $|\Delta\eta_{jj}|$ (panel~b), and $\Delta\phi_{jj}$ (panel~c).}
\label{fig:diff_shapes}
\end{figure}

Figure~\ref{fig:diff_shapes} shows the normalized signal-region distributions of $m_{jj}$, $|\Delta\eta_{jj}|$, and $\Delta\phi_{jj}$ for SM $\nnjj$ and representative operators from each spin and gauge class.
In panel~(a), the $J=2$ operator $\Op{1}$ populates lower $m_{jj}\in[1.5,3.5]\TeV$ more strongly than the isotropic $J=0$ operator $\Op{0}$ because opposite-helicity $(W^+_+,W^-_-)$ fusion carries a softer partonic luminosity than same-helicity fusion.
In panel~(b), the $J=0$ operators $\Op{0}$ and $\Op{4}$ peak sharply at small rapidity separation $|\Delta\eta_{jj}|<1.2$, whereas the $J=2$ and mixed operators $\Op{1}$ and $\Op{2}$ extend to larger $|\Delta\eta_{jj}|$, closely resembling the SM VBF rapidity distribution.
In panel~(c), the neutral-current $G^2 B^2$ operator $\Op{4}$ displays a markedly broader $\Delta\phi_{jj}$ tail below $2.5\,\mathrm{rad}$ than the strongly back-to-back charged-current VBF operators $\Op{0}$ and $\Op{2}$, because the recoiling $s$-channel $Z^\ast\to\nu\bar\nu$ pair imparts larger transverse momentum to the gluon pair.

To exploit all three discriminants simultaneously while maintaining ample Monte Carlo and expected collider counts in every bin, we partition the signal region into $4\times 2\times 2 = 16$ differential bins defined by
\begin{equation}
\begin{aligned}
  m_{jj} &\in [0,2.5),\,[2.5,4.0),\,[4.0,5.5),\,[5.5,\infty)\TeV\,, \\
  |\Delta\eta_{jj}| &\in [0,1.2),\,[1.2,\infty)\,, \qquad
  \Delta\phi_{jj} \in [0,2.5),\,[2.5,\pi]\,\mathrm{rad}\,.
\end{aligned}
  \label{eq:diff_bins}
\end{equation}
For any Wilson-coefficient vector $\vec{f}$, the expected signal in bin $k\in\{1,\dots,16\}$ is $S_k(\vec{f})=L\,\vec{f}^{\,\mathsf{T}}\mathbf{Q}_k\vec{f}$ extracted directly from the 36-basis reweighted detector sample, and the multi-bin exclusion-Asimov test statistic with a correlated fractional background normalization nuisance $\theta\sim\mathcal{N}(0,\delta_{\mathrm{sys}}^2)$ is
\begin{equation}
\begin{aligned}
  q_{\mathrm{excl}}(\vec{f};\,\delta_{\mathrm{sys}}) = \min_{\theta}\Biggl\{
    \sum_{k=1}^{16} 2\biggl[
      &B_k\ln\frac{B_k}{B_k(1+\theta)+S_k(\vec{f})} \\
      &+ B_k(1+\theta) + S_k(\vec{f}) - B_k
    \biggr]
    + \frac{\theta^2}{\delta_{\mathrm{sys}}^2}
  \Biggr\}\,.
\end{aligned}
  \label{eq:asimov_multibin}
\end{equation}
In Section~\ref{sec:systematics}, we generalize this baseline single-nuisance exclusion likelihood to a full nine-source multi-nuisance model with correlated shape morphing across both signal and background, exact per-bin Barlow--Beeston-lite Monte Carlo statistical uncertainties, and explicit toy Monte Carlo coverage calibration.

\section{Systematic uncertainties}
\label{sec:systematics}

Simple single-parameter background normalization benchmarks capture neither correlated shape deformations across differential bins nor uncertainties that act simultaneously on signal and background.
In this section, we construct a nine-source multi-nuisance profiled Poisson likelihood propagated directly at the event level through reconstructed kinematics, the frozen neural classifier, and the 16-bin differential templates.
We then rank every experimental, theoretical, Monte Carlo, and machine-learning uncertainty source, examine post-fit nuisance constraints in signal-region and combined control-region fits, re-optimize the logit working point under full systematics, and evaluate the impact of beam-induced-background (BIB) jet-resolution degradation.

\subsection{Profiled likelihood and frequentist coverage}
\label{sec:sys_likelihood}

When both signal and background yields depend on correlated experimental and theoretical nuisance parameters $\vec{\theta}=(\theta_1,\dots,\theta_M)$, expected exclusion and discovery sensitivities rely on distinct Asimov datasets~\cite{Cowan:2010js}.
In the discovery test statistic $q_{\mathrm{disc}}(\vec{f})$, the null hypothesis $H_0$ sets $\vec{f}=\vec{0}$ against the signal-plus-background Asimov dataset $n_k=B_k+S_k(\vec{f})$, so uncertainties acting on the signal acceptance or cross section do not enter $q_{\mathrm{disc}}$.
For expected exclusion bounds on $\vec{f}$ at $S=2$ ($q_{\mathrm{excl}}=4.0$, with 1D 95\% CL at $q_{\mathrm{excl}}=3.841$ and 2D 95\% CL at $q_{\mathrm{excl}}=5.991$), we therefore adopt the exclusion-Asimov profiled Poisson likelihood tested against the nominal background expectation $n_k^{\mathrm{SM}}=B_{\mathrm{SM},k}^{\mathrm{nom}}+B_{\gamma\gamma,k}^{\mathrm{nom}}$,
\begin{equation}
\begin{aligned}
  q_{\mathrm{excl}}(\vec{f}) = \min_{\vec{\theta},\,\vec{\gamma}} \Biggl\{
    \sum_{k=1}^{N_{\mathrm{bins}}} 2\biggl[
      &n_k^{\mathrm{SM}}\ln\frac{n_k^{\mathrm{SM}}}{\mu_k(\vec{f},\vec{\theta},\vec{\gamma})}
      + \mu_k(\vec{f},\vec{\theta},\vec{\gamma}) - n_k^{\mathrm{SM}}
    \biggr] \\
    &+ \sum_{a=1}^{M}\theta_a^2
    + \sum_{k=1}^{N_{\mathrm{bins}}}\frac{(\gamma_k - 1)^2}{\delta_{\mathrm{MC},k}^2}
  \Biggr\}\,,
\end{aligned}
  \label{eq:asimov_excl_sys}
\end{equation}
where $\theta_a\sim\mathcal{N}(0,1)$ are unit-variance Gaussian nuisance parameters for the $M=8$ physical systematic sources and $\gamma_k$ are independent per-bin Barlow--Beeston-lite nuisance parameters~\cite{Barlow:1993dm} carrying the exact relative Monte Carlo statistical uncertainty $\delta_{\mathrm{MC},k}=\sqrt{\sum_{e\in k}w_e^2}/\sum_{e\in k}w_e$ of the total background in bin $k$.
The morphed bin expectation is
\begin{equation}
  \mu_k(\vec{f},\vec{\theta},\vec{\gamma})
  = \gamma_k\biggl[
      B_{\mathrm{SM},k}^{\mathrm{nom}}\prod_{a}\kappa_{\mathrm{SM},k,a}(\theta_a)
      + B_{\gamma\gamma,k}^{\mathrm{nom}}\prod_{a}\kappa_{\gamma\gamma,k,a}(\theta_a)
    \biggr]
    + S_k^{\mathrm{nom}}(\vec{f})\prod_{a}\kappa_{S,k,a}(\vec{f};\theta_a)\,,
  \label{eq:mu_morphed}
\end{equation}
with $S_k^{\mathrm{nom}}(\vec{f})=L\,\vec{f}^{\,\mathsf{T}}\mathbf{Q}_k^{\mathrm{nom}}\vec{f}$.
To guarantee strictly positive yields and smooth analytic gradients across the full eight-dimensional coupling space, each multiplicative morphing factor is parametrized by $\kappa(\theta)=\exp[\phi(\theta)]$, where $\phi(\theta)$ matches the exact $\pm 1\sigma$ log-ratios $\delta_\pm=\ln(Y^\pm/Y^0)$ via a $C^1$-continuous quadratic polynomial inside $|\theta|\le 1$ transitioning to linear extrapolation for $|\theta|>1$.
For the eight-operator signal yield in bin $k$, the log-ratios $\delta_{S,k,a}^\pm(\vec{f})=\ln[(\vec{f}^{\,\mathsf{T}}\mathbf{Q}_{k,a}^\pm\vec{f})/(\vec{f}^{\,\mathsf{T}}\mathbf{Q}_k^{\mathrm{nom}}\vec{f})]$ are evaluated directly from the exact 36-basis perturbed response matrices $\mathbf{Q}_{k,a}^\pm$, preserving strict positive semidefiniteness for every $\vec{f}\in\mathbb{R}^8$ and every nuisance configuration.

For any fixed $(\vec{f},\vec{\theta})$, the inner minimization over each Barlow--Beeston-lite parameter $\gamma_k$ decouples bin by bin and admits the exact closed-form analytic solution
\begin{equation}
  \hat{\gamma}_k = \frac{-P_k + \sqrt{P_k^2 - 4 B_k C_k}}{2 B_k}\,,
  \quad
  P_k = S_k - B_k + B_k^2\delta_{\mathrm{MC},k}^2\,,
  \quad
  C_k = B_k\delta_{\mathrm{MC},k}^2(S_k - n_k^{\mathrm{SM}}) - S_k\,,
  \label{eq:bb_exact}
\end{equation}
where $\hat{\gamma}_k$ denotes the profiled (conditional best-fit) value of $\gamma_k$ minimizing Eq.~\eqref{eq:asimov_excl_sys} at fixed $(\vec{f},\vec{\theta})$, and $B_k$ and $S_k$ denote the $\vec{\theta}$-morphed total background and signal in bin $k$.
By the envelope theorem, substituting $\hat{\gamma}_k$ leaves all first derivatives with respect to $\vec{\theta}$ and $\vec{f}$ exact and reduces the inner nuisance minimization to an eight-variable BFGS problem that converges to $|\nabla q|<10^{-8}$ in under a millisecond.
In the statistics-only limit ($\vec{\theta}=\vec{0}$, $\gamma_k=1$, $B_{\gamma\gamma}=0$), Eq.~\eqref{eq:asimov_excl_sys} reduces directly to the baseline exclusion likelihood of Eq.~\eqref{eq:asimov_multibin}, providing a single consistent statistical framework for all exclusion bounds reported in Sections~\ref{sec:ml}--\ref{sec:results} (with discovery Asimov reserved exclusively for the $S=5$ discovery reach column of Table~\ref{tab:single_op_bounds}).
Including the fixed nominal $\gamma\gamma\to jj$ background template shifts the statistics-only exclusion bound on $|f_0|$ by $+1.80\%$ ($0.933\times 10^{-15}\to 0.950\times 10^{-15}\GeV^{-4}$) and by $+0.37\%$ to $+1.03\%$ on $\Op{1,4,5}$.

\begin{table}[tbp]
\centering
\caption{Toy Monte Carlo calibration of the profile likelihood ratio test statistic $t$ on the 16-bin $+$QED ISR dataset (and 1-bin counting baseline), generated with $25{,}000$ Poisson pseudo-experiments per 1D point ($10{,}000$ with a $10\%$ background normalization nuisance) and $6{,}000$ per 2D point. Shown are the fraction of toys hitting the $\hat{\vec{f}}=\vec{0}$ physical boundary, the empirical mean $\mathbb{E}[t]$ (effective degrees of freedom), the empirical $95\%$ quantile $q_{95}^{\mathrm{toy}}$, and the empirical coverage at the standard Wilks thresholds ($3.841$, $4.000$, and $5.991$).}
\label{tab:toymc_coverage}
\footnotesize
\fitwidth{\begin{tabular}{llrrrrr}
\toprule
Test configuration & Hypothesis / slice & Boundary hit & $\mathbb{E}[t]$ & $q_{95}^{\mathrm{toy}}$ & Wilks $q_{\mathrm{thr}}$ & Empirical cov. \\
\midrule
1D $\Op{0}$ (16 bins) & SM null ($f_0=0$) & 50.3\% & 0.49 & 2.65 & 3.841 & 97.68\% \\
1D $\Op{0}$ (16 bins) & Excl.\ 95\% CL ($f_0=0.923$) & 2.8\% & 1.01 & 3.91 & 3.841 & 94.80\% \\
1D $\Op{0}$ (16 bins) & Excl.\ $S=2$ ($f_0=0.933$) & 2.3\% & 0.98 & 3.82 & 4.000 & 95.61\% \\
1D $\Op{4}$ (16 bins) & Excl.\ 95\% CL ($f_4=2.143$) & 2.4\% & 0.99 & 3.78 & 3.841 & 95.22\% \\
1D $\Op{0}$ ($+$10\% bkg.\ sys.) & Excl.\ 95\% CL ($f_0=1.186$) & 2.6\% & 0.97 & 3.75 & 3.841 & 95.30\% \\
\midrule
2D $(f_0,f_2)$ (16 bins) & Major / minor axis & 0.5\% & 1.42 & 4.58 & 5.991 & 97.88\% \\
2D $(f_1,f_2)$ (16 bins) & Major / minor axis & 0.4\% & 1.81 & 5.02 & 5.991 & 97.25\% \\
2D $(f_0,f_4)$ (16 bins) & Major / minor axis & 0.4\% & 1.45 & 4.54 & 5.991 & 98.17\% \\
2D $(f_0,f_2)$ (1 bin) & Counting baseline & 0.8\% & 1.04 & 3.96 & 5.991 & 98.43\% \\
\bottomrule
\end{tabular}
}
\end{table}

Because the tree-level gQGC signal $S_k(\vec{f})=L\,\vec{f}^{\,\mathsf{T}}\mathbf{Q}_k\vec{f}\ge 0$ contains no linear interference term, the SM point $\vec{f}=\vec{0}$ lies on the boundary of physical event yields, where regularity conditions for Wilks' theorem generally fail~\cite{Bernlochner:2022oiw}.
To verify the frequentist coverage of the standard $\chi^2$ thresholds ($3.841$ for 1D 95\% CL, $4.000$ for 1D $S=2$, and $5.991$ for 2D 95\% CL), we generate Poisson pseudo-experiments around representative 1D and 2D exclusion points and evaluate the exact constrained profile likelihood ratio $t(\vec{f}_0)=2[\max_{\vec{f}}\ln\mathcal{L}(\vec{f})-\ln\mathcal{L}(\vec{f}_0)]$.
Table~\ref{tab:toymc_coverage} summarizes the calibration results.
At the SM null ($\vec{f}_0=\vec{0}$), $50.3\%$ of 1D toys pile up at the $\hat{f}_i=0$ boundary, reproducing the expected half-$\chi^2_1$ distribution ($\mathbb{E}[t]=0.49$, $q_{95}^{\mathrm{toy}}=2.65$, empirical coverage $97.7\%$ at $3.841$).
At the 1D exclusion boundaries ($q_{\mathrm{excl}}=3.841$ and $4.000$), however, boundary hits drop to $2.3\%$--$2.8\%$, yielding $q_{95}^{\mathrm{toy}}=3.78\text{--}3.95$ ($3.75$ with a $10\%$ background systematic nuisance) and accurate empirical coverages of $94.8\%$--$95.3\%$ at $3.841$ and $95.1\%$--$95.7\%$ at $4.000$.
In two-dimensional slices, the non-negative quadratic cone structure reduces the effective degrees of freedom strictly below two~\cite{Bernlochner:2022oiw}, giving $\mathbb{E}[t]=1.40\text{--}1.86$ and $q_{95}^{\mathrm{toy}}=4.54\text{--}5.03$ across $(f_0,f_2)$, $(f_1,f_2)$, and $(f_0,f_4)$ in the 16-bin fit (and $\mathbb{E}[t]\approx 1.0$, $q_{95}^{\mathrm{toy}}=3.77\text{--}3.96$ in 1-bin counting).
Consequently, adopting $\Delta q_{\mathrm{excl}}=5.991$ for our 2D contours in Section~\ref{sec:positivity_synergy} is strictly conservative across the tested two-dimensional benchmarks, providing $97.3\%$--$98.2\%$ empirical coverage in 16 bins ($98.4\%$--$98.6\%$ in 1 bin), while the 1D thresholds yield $94.8\%$--$95.3\%$ coverage at $3.841$ (consistent with $95\%$ within finite toy statistics) and $95.1\%$--$95.7\%$ at $4.000$.
These toy calibrations directly test the 16-bin 1D and 2D exclusion slices (including a representative $10\%$ background normalization nuisance), whereas full nine-source and eight-dimensional profiled coverage is not separately calibrated with pseudo-experiments.

\subsection{Uncertainty sources and impact hierarchy}
\label{sec:sys_budget}

To avoid ambiguity about where each systematic enters and to ensure that distinct radiative layers are not double counted, we organize the nine uncertainty sources into three physically disjoint categories constructed directly from our detector-level $+$QED ISR, fixed-order, $\gamma\gamma\to jj$, and \texttt{LePDF} 6FS datasets.
The first category covers theoretical modeling across distinct physical scales and logarithmic orders, separating virtual $W/Z$ Sudakov double logarithms in the hard $W^+W^-\to q\bar q$ subprocess, initial-state collinear electroweak DGLAP resummation of the muon beams, overall NLO VBF normalization, and collinear muon QED ISR.
The second category covers reducible photon-induced backgrounds and detector-level kinematic response (JES, JER, and integrated luminosity).
The third category covers finite Monte Carlo simulation statistics, complemented by explicit diagnostics for signal EFT scale uncertainty and machine-learning training and architecture stability.
Throughout the remainder of this paper, we refer to the full nine-source profiled likelihood with nominal priors as the baseline full-systematic scenario (Baseline Full Sys, abbreviated as Base Sys in compact table headers and figure legends), and to the doubled-prior configuration as the conservative systematic scenario (Conservative Sys).
\begin{enumerate}
\item SM electroweak Sudakov high-$m_{jj}$ shape ($\theta_{\mathrm{Sud}}$)~\cite{Denner:2000jv}.
This uncertainty corrects virtual soft-collinear $W^\pm$ and $Z$ loop diagrams inside the hard scattering subprocess $W^+W^-\to q\bar q$ at multi-TeV dijet invariant masses $m_{jj}\gg M_W$.
Because the incoming $W^\pm$ bosons and final-state quarks carry non-Abelian $\mathrm{SU}(2)_L$ weak charges while our exclusive dijet selection does not include extra hard real $W/Z$ radiation, Bloch--Nordsieck cancellation is violated and $M_W$-regulated Sudakov double logarithms $\propto -(\alpha_W/4\pi)\ln^2(m_{jj}^2/M_W^2)$ induce a monotonic high-mass distortion relative to the lower-mass control region (CR) that cannot be absorbed by a flat normalization shift.
Crucially, this hard-subprocess weak double logarithm does not double count our one-loop or resummed Kuraev--Fadin QED ISR, which contains solely collinear photon single logarithms $\propto (\alpha_{\mathrm{EM}}/\pi)\ln(Q^2/m_\mu^2)$ radiated from the incoming muons and includes no virtual $W^\pm$ or $Z$ loops.
We parameterize an effective multi-TeV Sudakov shape uncertainty on SM $\nnjj$ (covering both $W^+W^-$ VBF and high-mass $s$-channel $q\bar q Z$ electroweak logarithms) by reweighting each bin by $(1+\Delta_k)^{\pm 1}$ with $\Delta_k = \delta_{\mathrm{Sud}}\,\max[0,\,\ln^2(\bar{m}_{jj,k}/M_W)-\ln^2(m_0/M_W)]/[\ln^2(5\TeV/M_W)-\ln^2(m_0/M_W)]$ anchored to zero at $m_0=1.5\TeV$, taking $\delta_{\mathrm{Sud}}=10\%$ at $m_{jj}=5\TeV$ in the baseline scenario and $\delta_{\mathrm{Sud}}=20\%$ in the conservative scenario (matching the $\sim 18\%$ leading double-logarithmic scale $(\alpha_W/4\pi)\ln^2(m_{jj}^2/M_W^2)$ at $5\TeV$).
Full one-loop electroweak Sudakov corrections act negatively on both the SM $W^+W^-\to q\bar q$ background and the $W^+W^-\to gg$ signal (partially cancelling in $S/\sqrt{B}$, alongside opposite-sign single-logarithmic and real weak-radiation terms), so the baseline $10\%$ prior represents the net differential shape uncertainty without shifting the leading-order central value, while the $20\%$ conservative scenario brackets the full uncancelled leading double-logarithmic scale.
A dedicated NLO electroweak calculation of both channels is left for future work.
\item SM VBF cross-section normalization ($\theta_{\mathrm{SM}}$).
An overall $\pm 5\%$ baseline ($\pm 10\%$ conservative) flat normalization uncertainty on SM $\nnjj$ representing residual fixed-order NLO QCD and electroweak normalization uncertainties anchored at the low-mass reference scale.
\item Photon-induced $\gamma\gamma\to jj$ reducible background ($\theta_{\gamma\gamma}$).
Unlike theoretical radiative corrections to $\nnjj$, this contribution originates from an additional physical process in which both incoming muons radiate collinear quasi-real photons that fuse into a quark pair, $\mum\to\mum(\gamma\gamma\to q\bar q)$, while the forward scattered muons escape outside $|\eta|\le 2.5$.
Although $\gamma\gamma\to jj$ carries zero true missing transverse momentum at the parton level, asymmetric calorimeter energy fluctuations of multi-TeV back-to-back jets (especially in the $5\%$ endcap resolution region $0.76\le|\eta|\le 2.5$) generate fake $\pTmiss>100\GeV$ collinear with the mismeasured jet and leak into the signal region.
Passing $10^5$ EVA $\gamma\gamma\to jj$ events ($m_{jj}>1\TeV$) through \texttt{Pythia~8.3}, \texttt{Delphes~3}, and the frozen MLP yields an explicit 16-bin background template $B_{\gamma\gamma,k}^{\mathrm{nom}}$ ($14.9$ expected SR events from $19$ unweighted Monte Carlo events, $5.4\%$ of SM $\nnjj$, concentrated in back-to-back $\Delta\phi_{jj}>2.5$ bins).
We assign a conservative $\pm 50\%$ baseline ($\pm 100\%$ conservative) normalization uncertainty to $B_{\gamma\gamma,k}^{\mathrm{nom}}$ alongside per-bin Barlow--Beeston-lite Monte Carlo variances to bracket EVA versus full $2\to 4$ and resolved-photon flux modeling, NLO QCD corrections, non-Gaussian calorimeter-tail response, and finite template statistics.
\item Initial-state collinear electroweak resummation ($\theta_{\mathrm{EW\text{-}DGLAP}}$).
Because $\mum$ collisions involve no hadronic initial state, this uncertainty does not arise from final-state jet PDFs, nor does it imply that our central samples were generated with EW-PDF factorization.
Rather, although our central samples use exact tree-level $2\to 4$ matrix elements plus QED ISR, fixed-order $2\to 4$ amplitudes include only leading $\mathcal{O}(\alpha_{\mathrm{EW}}^2)$ $t$-channel $W$-boson emission and omit higher-order initial-state collinear electroweak DGLAP logarithms $\alpha_{\mathrm{EW}}^n\ln^n(m_{jj}^2/M_W^2)$ from multiple collinear weak-boson splittings and beam evolution.
We therefore estimate this omitted initial-state resummation uncertainty using the \texttt{LePDF} 6FS factorization-scale envelope $R_{\mathrm{EW}}(m_{jj};Q)/R_{\mathrm{EW}}(m_{jj};m_{jj}/2)$ across $Q\in[m_{jj}/4,m_{jj}]$ applied coherently as an effective resummation-scale envelope to the SM $\nnjj$ template ($-2.79\%$ to $+2.12\%$ in total SR yield, tilting from $+5.3\%/-8.6\%$ below $2.5\TeV$ to $-6.8\%/+7.7\%$ above $5.5\TeV$) and the $G^2 W^2$ signal block $\Op{0}$--$\Op{3}$, leaving pure $s$-channel $G^2 B^2$ unscaled.
Leave-one-out checks confirm that removing $\theta_{\mathrm{EW\text{-}DGLAP}}$ once $\theta_{\mathrm{Sud}}$ is present shifts $|f_0|_{S=2}$ by only $-0.56\%$, ruling out significant double counting in the combined budget.
\item Finite Monte Carlo statistics ($\gamma_1,\dots,\gamma_{16}$).
Exact per-bin Barlow--Beeston-lite statistical variances of the simulated background templates propagated analytically via Eq.~\eqref{eq:bb_exact} across all 16 differential bins.
\item Jet energy scale ($\theta_{\mathrm{JES}}$).
Detector calorimeter calibration uncertainty propagated at the event level by rescaling both leading reconstructed jets $p_j^\mu\to(1\pm\delta_{\mathrm{JES}})p_j^\mu$ with exact transverse recoil $\vec{p}_T^{\mathrm{miss}\prime}=\vec{p}_T^{\mathrm{miss}}-\delta_{\mathrm{JES}}(\vec{p}_{T,1}+\vec{p}_{T,2})$, recomputing all 14 classifier inputs, re-evaluating the frozen MLP logit score, and re-binning all 16 differential bins for SM $\nnjj$, $\gamma\gamma\to jj$, and all 36-basis pure-NP events (Appendix~\ref{app:bib}).
At $\delta_{\mathrm{JES}}=\pm 1\%$ baseline ($\pm 2\%$ conservative), the total SM SR yield shifts by $+1.25\%/-1.09\%$ ($+2.31\%/-1.95\%$) and the $\Op{0}$ signal response shifts by $+0.25\%/-0.42\%$ ($+0.45\%/-0.86\%$).
\item Collinear QED ISR and beam-spectrum modeling ($\theta_{\mathrm{ISR}}$).
A $\pm 20\%$ uncertainty on the full bin-by-bin difference between $+$QED ISR and FO templates across both SM $\nnjj$ and all eight signal operators, pricing higher-order non-leading-log QED photon emission and beamstrahlung residuals.
\item Integrated luminosity and beam energy spread ($\theta_{\mathcal{L}}$).
A correlated $\pm 1\%$ baseline ($\pm 2\%$ conservative) flat normalization nuisance shared identically by SM $\nnjj$, $\gamma\gamma\to jj$, and all eight signal operators.
\item Jet energy resolution ($\theta_{\mathrm{JER}}$).
A $\pm 20\%$ relative uncertainty on the nominal 2\% barrel and 5\% endcap detector jet resolutions, propagated at the event level via 20 independent passes of quadrature Gaussian jet smearing ($\sigma_{\mathrm{add}}=1.33\%$ barrel, $3.32\%$ endcap) with exact $\vec{p}_T^{\mathrm{miss}}$ recoil, descending-$p_T$ jet re-ordering, exact smeared $m_{jj}$, frozen MLP re-scoring, and symmetrization in log-yield (Appendix~\ref{app:bib}).
\end{enumerate}

\begin{table}[tbp]
\centering
\caption{Itemized nine-source systematic uncertainty budget under $+$QED ISR at $z_{\mathrm{MLP}}\ge 3.60$ ($L=10\ab$). Listed are the baseline $\pm 1\sigma$ priors, process scope, single-source ($+1$) fractional relaxation $\Delta|f_i|_{S=2}/|f_i|_{\mathrm{stat}}$ for four representative $G^2 W^2$ and $G^2 B^2$ operators evaluated relative to the statistics-only limit with nominal $\gamma\gamma\to jj$, and post-fit nuisance widths $\hat{\sigma}_{\theta_a}$ at the $\Op{0}$ $S=2$ exclusion boundary in the 16-bin SR-only and 20-bin CR$+$SR fits. Diagnostic rows at the bottom show the fixed nominal $\gamma\gamma\to jj$ offset, a dedicated $\pm 10\%$ signal-only EFT theory scale check, the 5-seed MLP training spread, and the combined Baseline Full Sys totals relative to pure statistics-only exclusion.}
\label{tab:sys_budget}
\footnotesize
\fitwidth{\begin{tabular}{lllrrrrrr}
\toprule
 & & & \multicolumn{4}{c}{Single-source $+1$ impact [\%]} & \multicolumn{2}{c}{Post-fit $\hat{\sigma}_{\theta}$ ($\Op{0}$)} \\
\cmidrule(lr){4-7}\cmidrule(lr){8-9}
Systematic source & Baseline prior & Scope & $\Op{0}$ & $\Op{1}$ & $\Op{4}$ & $\Op{5}$ & SR only & CR$+$SR \\
\midrule
SM EW-Sudakov shape & $\pm 10\%$ at $5\TeV$ ($\ln^2$) & SM shape & $+17.28$ & $+13.67$ & $+16.13$ & $+5.99$ & 0.79 & 0.70 \\
SM VBF theory norm & $\pm 5\%$ & SM norm & $+10.49$ & $+11.34$ & $+10.19$ & $+7.50$ & 0.91 & 0.87 \\
$\gamma\gamma\to jj$ normalization & $\pm 50\%$ & $\gamma\gamma\to jj$ & $+4.25$ & $+2.40$ & $+1.55$ & $+0.63$ & 0.83 & 0.52 \\
EW-DGLAP resumm.\ (\texttt{LePDF}) & $Q\in[m_{jj}/4,m_{jj}]$ & VBF SM + $G^2 W^2$ & $+4.09$ & $+1.36$ & $+2.81$ & $+0.03$ & 0.94 & 0.66 \\
16-bin MC stat (BB-Lite) & Exact $\delta_{\mathrm{MC},k}$ & Per-bin bkg & $+1.67$ & $+1.48$ & $+1.09$ & $+1.31$ & --- & --- \\
Jet energy scale (JES) & $\pm 1\%$ & SM, $\gamma\gamma$, NP & $+1.19$ & $+2.57$ & $+2.03$ & $+3.23$ & 0.95 & 0.88 \\
QED ISR / beam modeling & $\pm 20\%$ of $\Delta_{\mathrm{ISR}}$ & SM + NP & $+0.79$ & $+1.97$ & $+1.25$ & $+2.17$ & 0.95 & 0.91 \\
Luminosity \& BES & $\pm 1\%$ & SM, $\gamma\gamma$, NP & $+0.74$ & $+0.76$ & $+0.69$ & $+0.55$ & 1.00 & 0.99 \\
Jet energy resolution (JER) & $\pm 20\%$ rel. & SM, $\gamma\gamma$, NP & $+0.27$ & $+0.07$ & $+0.02$ & $+0.00$ & 0.96 & 0.89 \\
\midrule
Nominal $\gamma\gamma\to jj$ inclusion & Fixed template & Bkg offset & $+1.80$ & $+1.03$ & $+0.72$ & $+0.37$ & --- & --- \\
Signal EFT theory scale (check) & $\pm 10\%$ & NP only & $+0.99$ & $+0.99$ & $+0.98$ & $+0.98$ & --- & --- \\
ML 5-seed training spread (1$\sigma$) & 5 seeds & Classifier & $\pm 0.36$ & $\pm 0.44$ & $\pm 0.45$ & $\pm 0.57$ & --- & --- \\
\midrule
Total Baseline Full Sys (SR) & All 9 sources & 16-bin SR & $+31.2$ & $+27.2$ & $+25.7$ & $+16.6$ & --- & --- \\
Total Baseline Full Sys (CR$+$SR) & All 9 sources & 20-bin CR$+$SR & $+12.2$ & $+13.1$ & $+11.3$ & $+9.3$ & --- & --- \\
\bottomrule
\end{tabular}
}
\end{table}

\begin{figure}[tbp]
\centering
\includegraphics[width=0.98\textwidth]{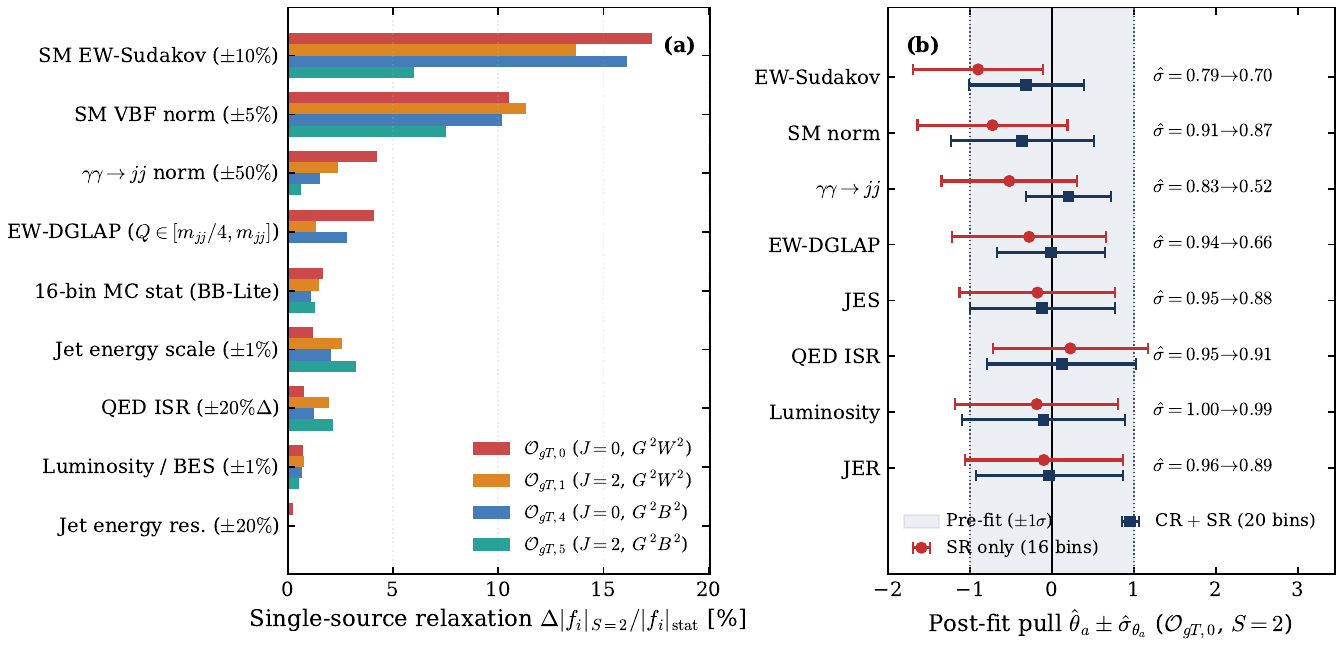}
\caption{Systematic uncertainty hierarchy and post-fit nuisance diagnostics under $+$QED ISR. Panel~(a) ranks the single-source ($+1$) fractional relaxation of $|f_i|_{S=2}$ across all nine baseline systematic sources for $\Op{0}$, $\Op{1}$, $\Op{4}$, and $\Op{5}$. Panel~(b) shows the post-fit nuisance pulls $\hat{\theta}_a$ and post-fit uncertainties $\hat{\sigma}_{\theta_a}$ at the $\Op{0}$ $S=2$ exclusion boundary for the 16-bin SR-only fit (red circles) and the simultaneous 20-bin CR$+$SR fit (navy squares), overlaid on the pre-fit $\pm 1\sigma$ prior band.}
\label{fig:sys_impact}
\end{figure}

Table~\ref{tab:sys_budget} and Fig.~\ref{fig:sys_impact}(a) display the resulting single-source impact hierarchy across representative $J=0$ and $J=2$ operators in both gauge quartets.
A decisive physical picture emerges.
Theoretical modeling of the SM background at multi-TeV dijet masses overwhelmingly dominates the systematic budget.
The SM electroweak Sudakov high-$m_{jj}$ double-log shape uncertainty is the single largest source on hard $J=0$ operators, relaxing $|f_0|_{S=2}$ by $+17.28\%$ and $|f_4|_{S=2}$ by $+16.13\%$ individually (and contributing $+7.67\%$ even in a leave-one-out removal from the full nine-source model), because a monotonically growing high-$m_{jj}$ background tail mimics the $E^8$ energy growth of dimension-eight operators.
By contrast, the softer $J=2$ hypercharge operator $\Op{5}$ feels only $+5.99\%$ from $\theta_{\mathrm{Sud}}$ because its signal weight peaks at lower $m_{jj}$ and distinct $\Delta\phi_{jj}$.
The second-largest driver is the $\pm 5\%$ SM VBF normalization uncertainty ($+10.49\%$ on $\Op{0}$, $+11.34\%$ on $\Op{1}$, leave-one-out $+3.77\%$ on $\Op{0}$), followed by $\gamma\gamma\to jj$ normalization ($+4.25\%$ on $\Op{0}$ versus $+0.63\%$ on $\Op{5}$, leave-one-out $+2.39\%$ on $\Op{0}$) and initial-state collinear EW-DGLAP resummation estimated from the \texttt{LePDF} scale envelope ($+4.09\%$ on $\Op{0}$, $+0.03\%$ on $\Op{5}$).

All detector, Monte Carlo, signal-theory, and machine-learning systematics remain small and well controlled.
Propagating $\pm 1\%$ JES through the full kinematics and classifier shifts $|f_i|_{S=2}$ by $+1.19\%$ ($\Op{0}$) to $+3.23\%$ ($\Op{5}$), QED ISR modeling adds $+0.79\%$ to $+2.17\%$, correlated luminosity adds $+0.55\%$ to $+0.76\%$, and $\pm 20\%$ relative JER adds at most $+0.27\%$.
Exact 16-bin Barlow--Beeston-lite Monte Carlo statistical profiling contributes only $+1.09\%$ to $+1.67\%$ individually ($+0.73\%$ leave-one-out on $\Op{0}$).
This result highlights the importance of high-statistics $m_{jj}$-sliced generation paired with per-bin Barlow--Beeston profiling, eliminating the $\approx 25\%$ artificial penalty that arises when an unsliced single-bin Monte Carlo pool variance is profiled as a flat experimental normalization uncertainty.
Adding an explicit $\pm 10\%$ signal-only EFT theory scale uncertainty relaxes $|f_i|_{S=2}$ by only $+0.99\%$ (and $+1.03\%$ on top of the full nine-source baseline), reflecting the steep $S\propto f_i^2$ scaling and the fact that signal-scale variations only affect the excess $S_k\ll B_k$ at the $S=2$ boundary.
Finally, retraining the two-fold MLP across five independent random seeds yields ROC AUCs within $0.9882\text{--}0.9885$ and an inter-seed standard deviation of only $\pm 0.36\%$ ($\Op{0}$) to $\pm 0.60\%$ ($\Op{7}$) on $|f_i|_{S=2}$, while switching architectures from MLP to GBDT shifts the bounds by only $1.03\%$ to $1.69\%$ across all eight operators.

\subsection{Control-region constraints and mitigation strategies}
\label{sec:sys_crsr_bib}

To test whether collider data can constrain the leading background uncertainties directly within the fit without bias from signal contamination, we define an orthogonal background-dominated SM CR inside the preselected phase space by requiring $0.50\le z_{\mathrm{MLP}}<2.50$, partitioned into four $m_{jj}$ bins ($[0.5,1.5)$, $[1.5,2.5)$, $[2.5,4.0)$, and $>4.0\TeV$).
Because this intermediate logit window sits well below the high-purity signal tail while spanning the same multi-TeV dijet-mass spectrum, it captures an ample SM $\nnjj$ and $\gamma\gamma\to jj$ background sample (over four times the SR SM yield and nearly five times the total SR background at $L=10\ab$) while keeping signal contamination at the $S=2$ exclusion limits strictly below $1.1\%$ for all $G^2 W^2$ operators and below $0.4\%$ for all $G^2 B^2$ operators.
All nine systematic variations are propagated identically through the resulting 20-bin combined CR$+$SR likelihood.

Figure~\ref{fig:sys_impact}(b) and the rightmost columns of Table~\ref{tab:sys_budget} summarize the post-fit nuisance pulls $\hat{\theta}_a$ and post-fit widths $\hat{\sigma}_{\theta_a}$ extracted from the exact profiled Hessian at the $\Op{0}$ $S=2$ boundary.
In the 16-bin SR-only fit, every post-fit width remains in $[0.79, 1.00]$, confirming that the multi-bin differential likelihood exhibits no pathological over-constraining of any nuisance parameter.
Adding the orthogonal 4-bin CR cleanly tightens the data-driven constraints on $\gamma\gamma\to jj$ ($\hat{\sigma}=0.83\to 0.52$), initial-state EW-DGLAP resummation ($0.94\to 0.66$), SM normalization ($0.91\to 0.87$), and JES ($0.95\to 0.88$), while leaving the high-$m_{jj}$ EW-Sudakov extrapolation well controlled ($\hat{\sigma}=0.70$).
Consequently, the combined CR$+$SR fit cuts the total systematic relaxation on $|f_0|_{S=2}$ by more than half, from $+31.2\%$ ($1.224\times 10^{-15}\GeV^{-4}$) down to $+12.2\%$ ($1.047\times 10^{-15}\GeV^{-4}$), and under the conservative scenario (doubled priors on JES, luminosity, SM normalization, EW-Sudakov shape, and $\gamma\gamma\to jj$) from $1.438\times 10^{-15}$ down to $1.074\times 10^{-15}\GeV^{-4}$.
To test the assumption of a shared $\gamma\gamma\to jj$ normalization between the control and signal regions, adding an uncorrelated $\pm 30\%$ ($\pm 50\%$) CR-to-SR extrapolation nuisance shifts the combined CR$+$SR bound only modestly to $|f_0|<1.066\times 10^{-15}\GeV^{-4}$ ($1.094\times 10^{-15}\GeV^{-4}$), and even completely decoupling the CR and SR $\gamma\gamma\to jj$ normalizations retains $|f_0|<1.114\times 10^{-15}\GeV^{-4}$ ($\hat{\sigma}_{\gamma\gamma}^{\mathrm{SR}}=0.81$), confirming that most of the control-region improvement arises from constraining the SM VBF background.

Two additional experimental mitigation strategies are quantified directly on our event-level templates.
First, re-optimizing the MLP logit threshold $z_{\mathrm{MLP}}$ directly under the full nine-source profiled likelihood (Section~\ref{sec:single_op}, Fig.~\ref{fig:sys_overview}(a)) shifts the optimal working point upward from the statistics-only minimum $z^\ast=3.60$ to $z^\ast=4.40$ under Baseline Full Sys, tightening $|f_0|_{S=2}$ by $-9.2\%$ ($1.224\times 10^{-15}\to 1.111\times 10^{-15}\GeV^{-4}$), and to $z^\ast=4.80$ under Conservative Sys, recovering $-15.4\%$ ($1.438\times 10^{-15}\to 1.217\times 10^{-15}\GeV^{-4}$) by trading modest signal efficiency for a higher signal-to-background ratio in the high-mass tail.
Second, to evaluate the impact of beam-induced backgrounds from muon decays in flight~\cite{MuonCollider:2022ded,Accettura:2023ked}, we follow the parametric resolution-degradation approach used to bridge fast and full muon-collider simulations~\cite{Forslund:2022jvf} and construct an event-level BIB-degraded resolution scenario (detailed in Appendix~\ref{app:bib}) in which the total jet energy resolution is degraded from $2\%$ barrel and $5\%$ endcap to $5\%$ barrel and $10\%$ endcap (quadrature smearing $\sigma_{\mathrm{add}}=4.58\%$ and $8.66\%$ averaged over 20 passes) on top of conservative systematic priors.
While SM $\nnjj$ and pure-NP yields inside the signal region shift by only $-0.52\%$ and $-1.17\%$, the degraded endcap resolution causes photon-induced $\gamma\gamma\to jj$ fake-$\pTmiss$ leakage to jump from $14.9$ to $24.1$ events ($8.8\%$ of SM $\nnjj$), relaxing $|f_0|_{S=2}$ to $1.509\times 10^{-15}\GeV^{-4}$.
Imposing the azimuthal fake-$\pTmiss$ veto $\min\Delta\phi(j,\vec{p}_T^{\mathrm{miss}})>0.4$ slashes this BIB-enhanced $\gamma\gamma\to jj$ background nearly fivefold to $5.0$ events ($1.8\%$), producing a clear crossover in which the veto slightly weakens $|f_0|$ by $+1.8\%$ under the nominal detector ($1.224\times 10^{-15}\to 1.246\times 10^{-15}\GeV^{-4}$) yet actively improves $|f_0|$ by $-5.9\%$ ($1.509\times 10^{-15}\to 1.420\times 10^{-15}\GeV^{-4}$) under BIB-degraded resolution.

Taken together, our nine-source systematic analysis leads to a clear conclusion regarding the hierarchy of uncertainties in machine-learning-assisted gQGC searches at a $10\TeV$ muon collider.
The overall systematic budget is overwhelmingly dominated by Standard Model theoretical modeling of the multi-TeV background, specifically hard-subprocess electroweak Sudakov double-log shape distortions ($+17.3\%$ on $\Op{0}$, $+16.1\%$ on $\Op{4}$) and overall VBF cross-section normalization ($+10.5\%$), followed at a second tier by reducible $\gamma\gamma\to jj$ fake-$\pTmiss$ leakage ($+4.3\%$) and initial-state EW-DGLAP resummation ($+4.1\%$).
By contrast, all machine-learning-related uncertainties are strictly subdominant, lying roughly an order of magnitude below the leading theoretical sources.
Retraining the MLP across five independent random seeds shifts $|f_i|_{S=2}$ by only $\pm 0.36\%$ to $\pm 0.60\%$, replacing the neural classifier altogether with gradient-boosted decision trees moves the bounds by only $1.03\%$ to $1.69\%$, and propagating detector JES and JER shifts directly through the frozen classifier induces only $+1.19\%$--$3.23\%$ (JES) and at most $+0.27\%$ (JER).
Rather than introducing fragility to systematic effects, the continuous logit output of the classifier enables both an orthogonal background-dominated control region ($0.50\le z_{\mathrm{MLP}}<2.50$) and systematic-aware working-point re-optimization ($z^\ast: 3.60\to 4.40$), cutting the leading theoretical systematic impact by more than half.

\section{Expected sensitivity and EFT interpretation}
\label{sec:results}

\subsection{Single-operator limits}
\label{sec:single_op}

\begin{table}[tbp]
\centering
\caption{Expected single-operator bounds on all eight gQGC Wilson coefficients $|f_i|$ (in $10^{-15}\GeV^{-4}$) and corresponding effective mass scales $M_i=(16|f_i|)^{-1/4}$ (in $\TeV$) from the unified 16-bin exclusion-Asimov differential likelihood in $\mum\to\nnjj$ at $\sqrt{s}=10\TeV$ and $L=10\ab$ (with the $S=5$ discovery reach $|f_i|_{S=5}^{\mathrm{disc}}$ evaluated using discovery Asimov), evaluated against the irreducible light-flavor SM $\nu\bar\nu q\bar q$ background (reducible diboson, top-pair, and $b\bar b$ channels with jet-tagging efficiency effects are assessed separately in Appendix~\ref{app:diboson}). Results compare FO idealized beams, full $2\to 4$ $+$QED ISR (at $S=2$, $3$, and $5$, as well as single-parameter flat background normalization benchmarks $\delta_{\mathrm{sys}}=5\%$ and $10\%$), and resummed \texttt{LePDF} 6FS $+$EW PDFs ($Q=m_{jj}/2$ on the VBF-dominated SM and $G^2 W^2$ sectors, with exact $+$QED ISR retained on pure $s$-channel $G^2 B^2$).}
\label{tab:single_op_bounds}
\footnotesize
\fitwidth{\begin{tabular}{lrrrrrrrrrr}
\toprule
 & \multicolumn{2}{c}{FO idealized} & \multicolumn{4}{c}{$+$QED ISR ($\delta_{\mathrm{sys}}=0\%$)} & \multicolumn{2}{c}{$+$QED ISR ($S=2$)} & \multicolumn{2}{c}{$+$EW PDF ($S=2$)} \\
\cmidrule(lr){2-3}\cmidrule(lr){4-7}\cmidrule(lr){8-9}\cmidrule(lr){10-11}
Op. & $|f_i|_{S=2}$ & $M_i$ & $|f_i|_{S=2}$ & $M_i$ & $|f_i|_{S=3}$ & $|f_i|_{S=5}^{\mathrm{disc}}$ & $\delta=5\%$ & $\delta=10\%$ & $|f_i|_{S=2}$ & $M_i$ \\
\midrule
$\mathcal{O}_{gT,0}$ & 0.870 & 2.91 & 0.933 & 2.86 & 1.155 & 1.482 & 1.035 & 1.198 & 0.922 & 2.87 \\
$\mathcal{O}_{gT,1}$ & 1.338 & 2.61 & 1.410 & 2.58 & 1.745 & 2.239 & 1.576 & 1.864 & 1.419 & 2.58 \\
$\mathcal{O}_{gT,2}$ & 2.457 & 2.25 & 2.616 & 2.21 & 3.237 & 4.154 & 2.938 & 3.521 & 2.603 & 2.21 \\
$\mathcal{O}_{gT,3}$ & 2.426 & 2.25 & 2.567 & 2.22 & 3.177 & 4.076 & 2.875 & 3.416 & 2.572 & 2.22 \\
\midrule
$\mathcal{O}_{gT,4}$ & 2.038 & 2.35 & 2.166 & 2.32 & 2.685 & 3.441 & 2.395 & 2.756 & 2.083 & 2.34 \\
$\mathcal{O}_{gT,5}$ & 2.612 & 2.21 & 2.728 & 2.19 & 3.388 & 4.336 & 2.938 & 3.205 & 2.656 & 2.20 \\
$\mathcal{O}_{gT,6}$ & 5.753 & 1.82 & 6.063 & 1.79 & 7.517 & 9.632 & 6.662 & 7.552 & 5.864 & 1.81 \\
$\mathcal{O}_{gT,7}$ & 4.839 & 1.90 & 5.078 & 1.87 & 6.307 & 8.071 & 5.482 & 6.002 & 4.928 & 1.89 \\
\bottomrule
\end{tabular}
}
\end{table}

Table~\ref{tab:single_op_bounds} presents the complete single-operator expected bounds from the unified 16-bin exclusion-Asimov differential Poisson likelihood across all three radiative beam descriptions alongside single-parameter normalization benchmarks.
Under our realistic $+$QED ISR baseline with $\delta_{\mathrm{sys}}=0\%$, the exclusion-Asimov $S=2$ limits on the four $\mathrm{SU}(2)_L$ ($G^2 W^2$) operators reach $|f_0|<0.933$, $|f_1|<1.410$, $|f_2|<2.616$, and $|f_3|<2.567\times 10^{-15}\GeV^{-4}$, corresponding to effective contact scales $M_0>2.86\TeV$, $M_1>2.58\TeV$, $M_2>2.21\TeV$, and $M_3>2.22\TeV$.
At discovery significance ($S=5$, discovery Asimov), the corresponding reach spans $|f_0|<1.482$ to $|f_2|<4.154\times 10^{-15}\GeV^{-4}$.
For the four $\mathrm{U}(1)_Y$ ($G^2 B^2$) operators, which enter $\nnjj$ only through the neutral-current topology of Fig.~\ref{fig:feynman}(b), the $S=2$ sensitivities reach $|f_4|<2.166$, $|f_5|<2.728$, $|f_6|<6.063$, and $|f_7|<5.078\times 10^{-15}\GeV^{-4}$ ($M_4>2.32\TeV$ to $M_6>1.79\TeV$).
Notice that $\Op{1}$ achieves $M_1=2.58\TeV$, much closer to $\Op{0}$ ($M_0=2.86\TeV$) than an unpolarized $W^+W^-$ estimate would predict, reflecting the combined enhancement of opposite-helicity $(W^+_+,W^-_-)$ VBF luminosity from chiral muon beams and the larger neutral-current $s$-channel share of $\Op{1}$ discussed in Section~\ref{sec:ops}.

Comparing the three beam descriptions in Table~\ref{tab:single_op_bounds} quantifies the impact of collinear radiation cleanly and without double counting.
Enabling full $2\to 4$ Kuraev--Fadin QED ISR suppresses the hard pure-NP benchmark rate by $12.7\%$ while reducing the SM signal-region background by $6.8\%$ ($B=294.4\to 274.3$ events), loosening the $S=2$ limits on $|f_i|$ by $+4.4\%$ to $+7.2\%$ across all eight operators (for instance, $|f_0|$ moves from $0.870$ to $0.933\times 10^{-15}\GeV^{-4}$, shifting $M_0$ by $-0.05\TeV$).
Applying the resummed \texttt{LePDF} 6FS $W^+W^-$ factor $R_{\mathrm{EW}}(m_{jj})$ directly to the FO VBF baseline reduces the SM signal-region background further to $B=235.2$ events ($-20.1\%$ relative to FO) while suppressing the $G^2 W^2$ VBF signal by a nearly identical $\approx 20\%$.
Because the single-operator bound scales approximately as $|f_i|\propto B^{1/4}/Q_{ii}^{1/2}\propto R_{\mathrm{EW}}^{-1/4}$, the signal and background suppressions cancel to a high degree, placing the $+$EW PDF limits on $\Op{0}$--$\Op{3}$ ($0.922$, $1.419$, $2.603$, and $2.572\times 10^{-15}\GeV^{-4}$) within $1.2\%$ of the full $2\to 4$ $+$QED ISR results (and within $+0.6\%$ to $+1.3\%$ in the flavor-separated VBF-only cross-check of Section~\ref{sec:isr_ewpdf}).
Varying the \texttt{LePDF} factorization scale across $Q\in[m_{jj}/4,m_{jj}]$ changes $B$ between $228.9$ and $239.8$ events and shifts the unprofiled $|f_i|_{S=2}$ bounds by less than $\pm 1.0\%$ (for example, $|f_0|\in[0.915,0.930]\times 10^{-15}\GeV^{-4}$), demonstrating strong radiative stability once collinear emission is properly included.

\begin{table}[tbp]
\centering
\caption{Expected $S=2$ exclusion-Asimov bounds ($q_{\mathrm{excl}}=4.0$, $+$QED ISR) across the full nine-source systematic scenarios of Section~\ref{sec:systematics}, including the irreducible light-flavor SM $\nu\bar\nu q\bar q$ and photon-induced $\gamma\gamma\to jj$ backgrounds (without reducible diboson/heavy-flavor channels or jet-tagging efficiency losses, which are evaluated separately in Appendix~\ref{app:diboson}). Shown are 1D individual bounds on $|f_i|$ (in $10^{-15}\GeV^{-4}$) for statistics-only exclusion (Stat, matching Table~\ref{tab:single_op_bounds}), 16-bin Baseline Full Sys (Base SR), 20-bin simultaneous control-plus-signal fit (CR$+$SR), Conservative Sys (Cons.\ SR), and BIB-degraded jet resolution with azimuthal fake-$\pTmiss$ veto (BIB$+$veto), together with 8D multi-operator profiled Baseline Full Sys bounds, the 16-bin versus 1-bin differential gain factor on the 8D profiled limits, and VBF-isolated EFT-consistent truncated scale bounds $M_i^\ast$ (in $\TeV$) for $\Op{0}$--$\Op{3}$ (omitted for pure $s$-channel $G^2 B^2$ operators, Section~\ref{sec:eft}).}
\label{tab:sys_scenarios}
\footnotesize
\fitwidth{\begin{tabular}{lrrrrrrrrr}
\toprule
 & \multicolumn{5}{c}{1D individual $|f_i|_{S=2}$ [$10^{-15}\GeV^{-4}$]} & \multicolumn{2}{c}{8D prof.\ $|f_i|_{S=2}$} & \multicolumn{2}{c}{EFT $M_i^\ast$ [TeV]} \\
\cmidrule(lr){2-6}\cmidrule(lr){7-8}\cmidrule(lr){9-10}
Operator & Stat & Base SR & CR$+$SR & Cons.\ SR & BIB$+$veto & Base SR & Gain & Stat & Base Sys \\
\midrule
$\Op{0}$ & 0.933 & 1.224 & 1.047 & 1.438 & 1.420 & 2.194 & $1.08\times$ & 2.07 & 2.00 \\
$\Op{1}$ & 1.410 & 1.793 & 1.594 & 2.087 & 2.105 & 3.549 & $1.11\times$ & 1.86 & 1.79 \\
$\Op{2}$ & 2.616 & 3.494 & 2.976 & 4.242 & 4.233 & 8.240 & $1.19\times$ & 1.54 & 1.50 \\
$\Op{3}$ & 2.567 & 3.288 & 2.897 & 3.850 & 3.858 & 5.406 & $1.12\times$ & 1.53 & 1.49 \\
\midrule
$\Op{4}$ & 2.166 & 2.723 & 2.411 & 3.120 & 3.105 & 4.351 & $1.16\times$ & --- & --- \\
$\Op{5}$ & 2.728 & 3.182 & 2.983 & 3.497 & 3.541 & 6.959 & $1.12\times$ & --- & --- \\
$\Op{6}$ & 6.063 & 7.356 & 6.710 & 8.298 & 8.322 & 14.183 & $1.28\times$ & --- & --- \\
$\Op{7}$ & 5.078 & 5.926 & 5.548 & 6.507 & 6.560 & 11.751 & $1.14\times$ & --- & --- \\
\bottomrule
\end{tabular}
}
\end{table}

\begin{figure}[tbp]
\centering
\includegraphics[width=0.98\textwidth]{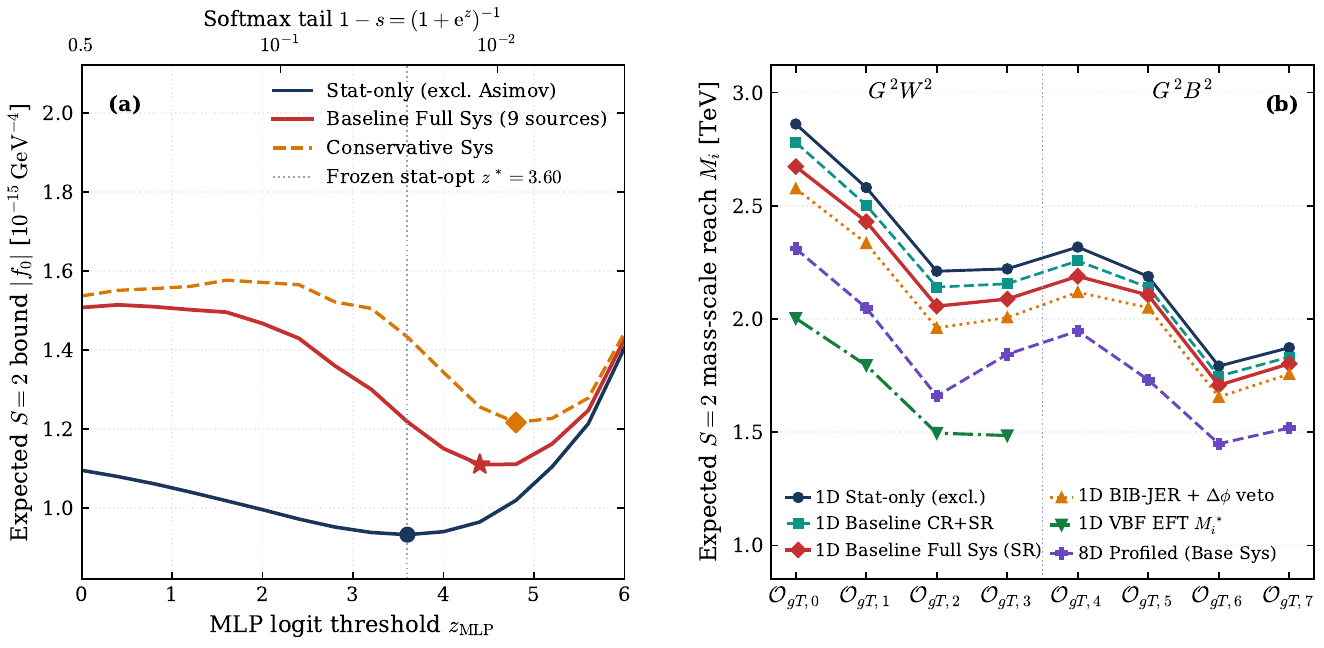}
\caption{Systematic-aware working-point optimization and full eight-operator sensitivity overview under $+$QED ISR. Panel~(a) shows the expected 16-bin $S=2$ exclusion bound $|f_0|$ as a function of the MLP logit threshold $z_{\mathrm{MLP}}$ for statistics-only, Baseline Full Sys, and Conservative Sys, with markers locating the shifted optimal working points ($z^\ast=3.60$, $4.40$, and $4.80$). Panel~(b) summarizes the expected $S=2$ effective mass-scale reach $M_i$ across all eight operators for 1D statistics-only, 1D Baseline CR$+$SR, 1D Baseline Full Sys (SR), 1D BIB-degraded JER with $\min\Delta\phi$ veto, VBF-isolated EFT-consistent $M_i^\ast$ under Baseline Full Sys for the $G^2 W^2$ quartet, and 8D multi-operator profiled Baseline Full Sys.}
\label{fig:sys_overview}
\end{figure}

Table~\ref{tab:sys_scenarios} and Fig.~\ref{fig:sys_overview} present the complete eight-operator exclusion-Asimov bounds obtained from the nine-source multi-nuisance likelihood of Section~\ref{sec:systematics}.
Comparing Table~\ref{tab:sys_scenarios} against the single-parameter $\delta_{\mathrm{sys}}=5\%$ column of Table~\ref{tab:single_op_bounds} demonstrates why explicit shape nuisances are essential.
Under a single flat $5\%$ normalization nuisance, the 16-bin fit constrains $\theta$ strongly from low-$m_{jj}$ bins, yielding $|f_0|<1.035\times 10^{-15}\GeV^{-4}$.
Once the full nine-source physical model (including the high-$m_{jj}$ EW-Sudakov double-log shape, JES, JER, \texttt{LePDF} scale, QED ISR, $\gamma\gamma\to jj$, and 16-bin Barlow--Beeston MC statistics) is activated in the SR-only fit, the $S=2$ exclusion limits relax to $|f_0|<1.224\times 10^{-15}\GeV^{-4}$ ($M_0>2.67\TeV$) through $|f_6|<7.356\times 10^{-15}\GeV^{-4}$ ($M_6>1.71\TeV$), an overall $+16.6\%$ to $+33.6\%$ widening in $|f_i|$ ($-4\%$ to $-7\%$ in $M_i$).
Combining the 16-bin SR with the orthogonal 4-bin SM control region (CR$+$SR) recovers much of this loss, tightening the reach to $|f_0|<1.047\times 10^{-15}\GeV^{-4}$ ($M_0>2.78\TeV$) through $|f_6|<6.710\times 10^{-15}\GeV^{-4}$ ($M_6>1.75\TeV$).
Even under the doubled conservative priors or the BIB-degraded $5\%/10\%$ jet-resolution scenario with $\min\Delta\phi(j,\vec{p}_T^{\mathrm{miss}})>0.4$, the 10\TeV\ muon collider retains multi-TeV sensitivity across all eight operators, from $M_0>2.57\TeV$ ($|f_0|<1.438\times 10^{-15}\GeV^{-4}$, and $M_0>2.58\TeV$ under BIB$+$veto) to $M_6>1.66\TeV$ ($|f_6|<8.322\times 10^{-15}\GeV^{-4}$).

\subsection{Eight-operator profile-likelihood fit}
\label{sec:global_fit}

\begin{table}[tbp]
\centering
\caption{Comparison of 1D individual and 8D multi-operator profiled $S=2$ exclusion-Asimov bounds on $|f_i|$ (in $10^{-15}\GeV^{-4}$) under $+$QED ISR ($\delta_{\mathrm{sys}}=0\%$), contrasting single-bin counting against the 16-bin $(m_{jj},|\Delta\eta_{jj}|,\Delta\phi_{jj})$ differential likelihood. Also shown are the multi-operator profiled effective scales $M_i^{\mathrm{prof}}$ (in $\TeV$), the differential improvement factor on the 8D profiled bound (1-bin divided by 16-bin), and the earlier FO auto-encoder bounds of Ref.~\cite{Zhang:2023khv} and traditional kinematic cut-based bounds of Ref.~\cite{Yang:2023gos} (both covering $\Op{0}$--$\Op{3}$ only).}
\label{tab:global_and_lit}
\footnotesize
\fitwidth{\begin{tabular}{lrrrrrrrr}
\toprule
 & \multicolumn{2}{c}{1-bin counting ($+$ISR)} & \multicolumn{3}{c}{16-bin diff.\ ($+$ISR)} & Diff. & Ref.~\cite{Zhang:2023khv} & Ref.~\cite{Yang:2023gos} \\
\cmidrule(lr){2-3}\cmidrule(lr){4-6}
Op. & 1D indiv. & 8D prof. & 1D indiv. & 8D prof. & $M_i^{\mathrm{prof}}$ [TeV] & gain & AE (FO) & Cut (FO) \\
\midrule
$\mathcal{O}_{gT,0}$ & 0.958 & 1.724 & 0.933 & 1.702 & 2.46 & $1.01\times$ & 1.11 & 1.24 \\
$\mathcal{O}_{gT,1}$ & 1.429 & 2.881 & 1.410 & 2.811 & 2.17 & $1.02\times$ & 1.75 & 1.96 \\
$\mathcal{O}_{gT,2}$ & 2.632 & 7.140 & 2.616 & 6.739 & 1.75 & $1.06\times$ & 3.09 & 3.39 \\
$\mathcal{O}_{gT,3}$ & 2.595 & 4.393 & 2.567 & 4.254 & 1.96 & $1.03\times$ & 3.12 & 3.55 \\
\midrule
$\mathcal{O}_{gT,4}$ & 2.239 & 3.683 & 2.166 & 3.538 & 2.05 & $1.04\times$ & --- & --- \\
$\mathcal{O}_{gT,5}$ & 2.983 & 5.724 & 2.728 & 5.572 & 1.83 & $1.03\times$ & --- & --- \\
$\mathcal{O}_{gT,6}$ & 6.339 & 13.334 & 6.063 & 12.124 & 1.51 & $1.10\times$ & --- & --- \\
$\mathcal{O}_{gT,7}$ & 5.523 & 9.827 & 5.078 & 9.427 & 1.60 & $1.04\times$ & --- & --- \\
\bottomrule
\end{tabular}
}
\end{table}

Inside the $+$QED ISR signal region, the normalized $8\times 8$ response correlation matrix $C_{ij}=Q_{ij}/\sqrt{Q_{ii}Q_{jj}}$ reveals strong multi-operator interference that single-parameter analyses overlook.
Within the $G^2 W^2$ quartet, the largest positive correlations are $C_{02}=+0.687$, $C_{12}=+0.733$, $C_{13}=+0.749$, and $C_{23}=+0.666$.
Within the $G^2 B^2$ quartet, the analogous structure yields $C_{46}=+0.708$, $C_{56}=+0.616$, $C_{57}=+0.799$, and $C_{67}=+0.570$.
Between the two quartets, the opposite signs of $f_k$ and $f_{k+4}$ in the $ggZ\gamma$ vertex induce negative cross-quartet correlations $C_{04}=-0.282$, $C_{15}=-0.314$, $C_{26}=-0.271$, and $C_{37}=-0.308$.

Table~\ref{tab:global_and_lit} quantifies the impact of turning on all eight operators simultaneously at $\delta_{\mathrm{sys}}=0\%$, while the middle-right columns of Table~\ref{tab:sys_scenarios} extend the exact eight-dimensional multi-operator fit to simultaneously profile all seven nuisance Wilson coefficients and all 24 systematic and Monte Carlo nuisance parameters.
In the statistics-only 16-bin fit, 8D multi-operator profiling weakens the $S=2$ exclusion limits by factors ranging from $1.63$ ($\Op{4}$, $2.166\times 10^{-15}\to 3.538\times 10^{-15}\GeV^{-4}$) to $2.58$ ($\Op{2}$, $2.616\times 10^{-15}\to 6.739\times 10^{-15}\GeV^{-4}$), corresponding to profiled scales $M_i^{\mathrm{prof}}\in[1.75,2.46]\TeV$ for $G^2 W^2$ and $[1.51,2.05]\TeV$ for $G^2 B^2$.
Under Baseline Full Sys, the 8D multi-operator profiled exclusion limits span $|f_0|<2.194\times 10^{-15}\GeV^{-4}$ ($M_0^{\mathrm{prof}}>2.31\TeV$) to $|f_2|<8.240\times 10^{-15}\GeV^{-4}$ ($1.66\TeV$) in $G^2 W^2$, and $|f_4|<4.351\times 10^{-15}\GeV^{-4}$ ($1.95\TeV$) to $|f_6|<14.183\times 10^{-15}\GeV^{-4}$ ($1.45\TeV$) in $G^2 B^2$, tightening further to $|f_0|<1.922\times 10^{-15}\GeV^{-4}$ ($2.39\TeV$) in the combined CR$+$SR fit.
The strongest relaxation occurs for $\Op{2}$ and $\Op{6}$ because those mixed-spin operators correlate simultaneously with both the $J=0$ ($\Op{0,4}$) and $J=2$ ($\Op{1,3,5,7}$) operators.

A central finding of our systematic study is that the sensitivity advantage of the 16-bin differential likelihood grows substantially once multi-nuisance systematics are turned on.
Whereas upgrading from single-bin counting to 16 differential bins improves the statistics-only 8D profiled limits by $1.01\times$ ($\Op{0}$) to $1.10\times$ ($\Op{6}$), under Baseline Full Sys the 16-bin differential gain expands to $1.08\times$ ($\Op{0}$) through $1.28\times$ ($\Op{6}$) in Table~\ref{tab:sys_scenarios}, and reaches $1.13\times$ to $1.46\times$ under Conservative Sys and $1.14\times$ to $1.50\times$ under the BIB-degraded resolution scenario.
This amplification occurs because a single counting rate cannot separate an EFT excess from background normalization, EW-PDF, or $\gamma\gamma\to jj$ shifts, whereas the 16-bin $(m_{jj},|\Delta\eta_{jj}|,\Delta\phi_{jj})$ spectrum simultaneously breaks operator correlations and constrains systematic background uncertainties directly within the fit.

Table~\ref{tab:global_and_lit} also benchmarks our results against previous muon-collider projections at $\sqrt{s}=10\TeV$ and $L=10\ab$.
For the four $G^2 W^2$ operators studied under FO beams via traditional kinematic cuts in Ref.~\cite{Yang:2023gos} ($|f_0|<1.24$, $|f_1|<1.96$, $|f_2|<3.39$, and $|f_3|<3.55\times 10^{-15}\GeV^{-4}$, also quoted in Ref.~\cite{Zhang:2023khv}) and via an unsupervised auto-encoder in Ref.~\cite{Zhang:2023khv} ($|f_0|<1.11$, $|f_1|<1.75$, $|f_2|<3.09$, and $|f_3|<3.12\times 10^{-15}\GeV^{-4}$), our FO 16-bin MLP exclusion limits in Table~\ref{tab:single_op_bounds} ($0.870$, $1.338$, $2.457$, and $2.426\times 10^{-15}\GeV^{-4}$) are $28\%$--$32\%$ tighter than the cut-based selection and $21\%$--$24\%$ tighter than the auto-encoder across all four operators, reflecting the combined gain from logit-optimized supervised selection and 16-bin differential likelihood profiling alongside independent Monte Carlo generation and statistical test-statistic definitions.
Even after incorporating realistic QED ISR, our statistics-only exclusion limits remain $23\%$--$28\%$ tighter than the FO cut-based benchmark and $15\%$--$19\%$ stronger than the FO auto-encoder (and our full nine-source CR$+$SR limits in Table~\ref{tab:sys_scenarios} still surpass both Refs.~\cite{Yang:2023gos,Zhang:2023khv} across all four operators).
Compared to the complementary $\mum\to jj\gamma$ channel analyzed in Ref.~\cite{Guo:2025pht}, where $s$-channel $\gamma^\ast/Z^\ast$ exchange enhances hypercharge operators $\Op{4}$--$\Op{7}$ relative to $\Op{0}$--$\Op{3}$ by roughly a factor of five in cross section, the $\nnjj$ VBF channel provides the opposite gauge-sector hierarchy ($G^2 W^2$ stronger than $G^2 B^2$ by a factor of $2\text{--}2.5$ in $|f_i|$), making a future combination of $\nnjj$ and $jj\gamma$ ideally suited to break the remaining $G^2 W^2$--$G^2 B^2$ correlation completely.

\subsection{Interplay with positivity bounds}
\label{sec:positivity_synergy}

\begin{figure}[tbp]
\centering
\includegraphics[width=0.98\textwidth]{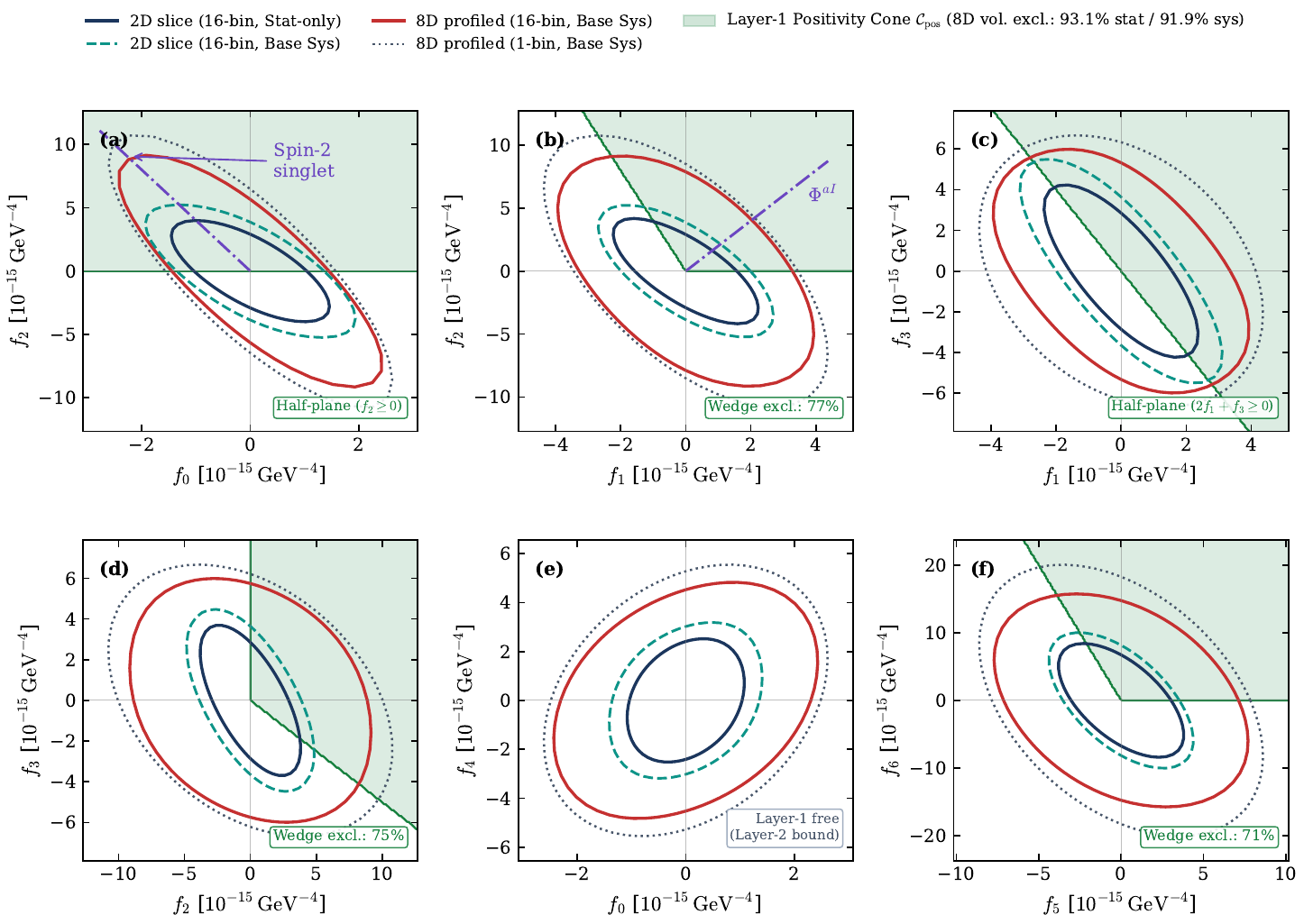}
\caption{Two-dimensional 95\% CL ($\Delta q_{\mathrm{excl}}=5.991$, strictly conservative per Table~\ref{tab:toymc_coverage}) confidence ellipses under $+$QED ISR for six representative operator pairs, namely $(f_0,f_2)$, $(f_1,f_2)$, $(f_1,f_3)$, $(f_2,f_3)$, $(f_0,f_4)$, and $(f_5,f_6)$. Each panel compares the 16-bin 2D slice for statistics-only (solid navy) and nine-source Baseline Full Sys (dashed teal) against the 8D multi-operator profiled Baseline Full Sys projection using 16-bin differential data (solid crimson) and 1-bin counting (dotted grey). Shaded emerald regions indicate the Layer-1 model-independent $gV\to gV$ positivity cone $\mathcal{C}_{\mathrm{pos}}$ of Eq.~\eqref{eq:pos_layer1} evaluated in each 2D slice, distinguishing trivial single-half-plane cuts in panels~(a) and~(c) from nontrivial two-inequality wedges in panels~(b), (d), and~(f). Representative unitary UV rays residing strictly in the plotted slices are shown for a heavy singlet spin-2 mediator in panel~(a) and a colored-weak scalar $\Phi^{aI}$ in panel~(b).}
\label{fig:2d_ellipses}
\end{figure}

To quantify the global impact of $S$-matrix positivity without the geometric triviality of a single half-plane bisecting a centrally symmetric ellipse, we directly integrate the volume fraction of the full eight-dimensional experimentally allowed parameter space $\Omega_8=\{\vec{f}\in\mathbb{R}^8 : q_{\mathrm{excl}}(\vec{f})\le q_{\mathrm{thr}}\}$ surviving all four Layer-1 inequalities of Eq.~\eqref{eq:pos_layer1} using whitened spherical Monte Carlo integration ($2\times 10^5$ directions for statistics-only and stratified sampling over $1{,}000$ directions for the full nine-source Baseline Full Sys likelihood).
Because the two Layer-1 inequalities within each quartet ($f_2\ge 0$ and $4f_1+f_2+2f_3\ge 0$, and identically for $G^2 B^2$) both involve $f_2$ (or $f_6$) and are therefore non-orthogonal, evaluating them on an uncorrelated diagonal ellipsoid built from the 1D exclusion bounds of Table~\ref{tab:single_op_bounds} yields baseline surviving volume fractions of $30.3\%$ in the 4D $G^2 W^2$ subspace, $31.1\%$ in the 4D $G^2 B^2$ subspace, and $30.3\%\times 31.1\%=9.4\%$ in the full 8D space ($90.6\%$ excluded).
Inside each four-dimensional subspace, strong positive intra-quartet correlations ($C_{ij}>0$) tilt the collider boundary away from the positivity wedge and tighten the surviving 4D volumes substantially below these uncorrelated baselines, down to $19.43\%\pm 0.09\%$ ($80.57\%$ excluded) for $G^2 W^2$ and $26.09\%\pm 0.10\%$ ($73.91\%$ excluded) for $G^2 B^2$.
Without cross-quartet interference, the combined 8D surviving fraction would drop from $9.4\%$ to $19.43\%\times 26.09\%=5.07\%$.
Across the complete eight-dimensional parameter space, imposing all four Layer-1 inequalities leaves $6.90\%\pm 0.06\%$ of the 16-bin statistics-only volume ($93.10\%$ excluded, remaining invariant at $6.87\%\pm 0.06\%$ at the 8D 95\% CL threshold $q_{\mathrm{thr}}=15.51$ and tightening to $6.19\%\pm 0.05\%$ in 1-bin counting), and $8.07\%\pm 0.16\%$ under the full nine-source Baseline Full Sys likelihood ($91.93\%$ excluded).
The upward shift from $5.07\%$ to $6.90\%$ (and $8.07\%$ under systematics) reflects a concrete physical effect, namely that destructive cross-quartet $ggZ\gamma$ interference ($C_{k,k+4}<0$) elongates the 8D collider boundary in the same-sign ($f_k f_{k+4}>0$) positivity-allowed octants, partially offsetting the intra-quartet volume compression while still keeping the total surviving 8D volume well below the uncorrelated $9.4\%$ baseline.

Figure~\ref{fig:2d_ellipses} illustrates these geometric features across six representative two-dimensional planes at $\Delta q_{\mathrm{excl}}=5.991$ (a strictly conservative 95\% CL contour with $97.3\%$--$98.2\%$ empirical coverage per Table~\ref{tab:toymc_coverage}).
Every intra-quartet pair in panels~(a)--(d) and~(f) exhibits a pronounced negative tilt ($f_i f_j<0$ along the major axis) caused by the large positive correlations $C_{ij}\in[0.62,0.75]$, whereas the cross-quartet pair $(f_0,f_4)$ in panel~(e) tilts positively ($f_0 f_4>0$) because of the destructive $ggZ\gamma$ interference $C_{04}=-0.282$.
Adding the full nine-source systematic model expands the 16-bin 2D slice areas (dashed teal versus solid navy) by $39.1\%$ in $(f_5,f_6)$ up to $73.9\%$ in $(f_0,f_2)$ without rotating their correlation axes.
Comparing the dotted grey (1-bin counting) and solid crimson (16-bin differential) 8D profiled Baseline Full Sys contours demonstrates substantial differential degeneracy breaking under realistic systematics, shrinking the 8D profiled 95\% CL ellipse areas by $18.0\%$ in $(f_1,f_2)$, $19.1\%$ in $(f_0,f_4)$, $20.0\%$ in $(f_0,f_2)$ and $(f_2,f_3)$, $27.0\%$ in $(f_1,f_3)$, and $28.0\%$ in $(f_5,f_6)$ (roughly double the $5.3\%$--$11.0\%$ shrinkage observed without systematics).

In the 2D slices of Fig.~\ref{fig:2d_ellipses}, single half-plane conditions such as $f_2\ge 0$ in panel~(a) and $2f_1+f_3\ge 0$ in panel~(c) trivially bisect any centrally symmetric ellipse by $50\%$ while still removing the unphysical sign branch (for instance, the singlet spin-2 ray $f_0=-f_2/4$ with $f_2>0$ lies cleanly in the upper-left quadrant of panel~a).
Nontrivial correlation-dependent reductions arise wherever two non-parallel Layer-1 inequalities intersect, carving out narrow wedges that exclude $76.7\%$ of the Baseline Full Sys $(f_1,f_2)$ ellipse in panel~(b), $75.2\%$ of $(f_2,f_3)$ in panel~(d), and $70.7\%$ of $(f_5,f_6)$ in panel~(f) by slicing directly across the weakest negatively tilted collider directions.
In contrast, panel~(e) illustrates that $(f_0,f_4)$ is unconstrained by Layer-1 elastic scattering (both signs remain consistent with singlet scalar exchange, Eq.~\eqref{eq:pos_layer2}), underscoring the importance of distinguishing model-independent Layer-1 bounds from pure-gauge-dependent Layer-2 bounds.
Should a future 10\TeV\ muon collider measure a significant excess in $\nnjj$ whose best-fit angular profile points inside the unshaded positivity-violating region (for example, $f_2<0$), such an observation would immediately signal either breakdown of the heavy-EFT expansion due to light new states below the collider energy or a violation of standard Lorentz-invariant, causal UV completion assumptions.

\subsection{EFT validity across production topologies}
\label{sec:eft}

Interpreting an inclusive dimension-eight contact-interaction bound $|f_i|$ as a lower limit on a heavy UV mass scale $M_{\mathrm{UV}}$ requires ensuring that the characteristic momentum transfer entering the four-boson EFT vertex lies strictly below $M_{\mathrm{UV}}$.
Crucially, the two production topologies of Fig.~\ref{fig:feynman} behave fundamentally differently in this respect.
For the four $\mathrm{SU}(2)_L$ ($G^2 W^2$) operators $\Op{0}$--$\Op{3}$, the inclusive signal is primarily driven by $t$-channel $W^+W^-\to gg$ VBF (Fig.~\ref{fig:feynman}a), where the spacelike virtualities of the incoming $W^\pm$ bosons satisfy $|q_{W^\pm}^2|\ll m_{jj}^2$, so the hard energy scale at the $ggW^+W^-$ vertex is directly set by the dijet invariant mass $\sqrt{\hat{s}_{WW}}=m_{jj}$.
Because $W^3_\mu=c_W Z_\mu+s_W A_\mu$ also couples to $ggZZ$ and $ggZ\gamma$ with the large weight $c_W^2$, however, the $G^2 W^2$ quartet carries a substantial neutral-current $s$-channel component extracted via lepton-flavor universality ($f_{\mathrm{NC}}=\tfrac{3}{2}(\sigma_{\nu_e}+\sigma_{\nu_\tau})/\sigma_{\mathrm{tot}}$, Section~\ref{sec:isr_ewpdf}), amounting to $39.4\%$ ($\Op{0}$), $49.4\%$ ($\Op{1}$), $37.1\%$ ($\Op{2}$), and $47.6\%$ ($\Op{3}$) inside the MLP signal region (higher than the $26.7\%$--$37.9\%$ inclusive detector-level shares because neutral-current $s$-channel events produce more central jets and larger $\pTmiss$, giving higher classifier acceptance than forward VBF events) and rising inside the unsubtracted $m_{jj}<M_i^\ast$ windows to $50.2\%$ ($\Op{0}$), $75.6\%$ ($\Op{1}$), $62.1\%$ ($\Op{2}$), and $74.8\%$ ($\Op{3}$), where the incoming $\gamma^\ast/Z^\ast$ leg still carries $\sqrt{q^2}\approx 10\TeV$.
In contrast, the four $\mathrm{U}(1)_Y$ ($G^2 B^2$) operators $\Op{4}$--$\Op{7}$ enter $\nnjj$ exclusively through this neutral-current $s$-channel topology $\mum\to\gamma^\ast/Z^\ast\to Z^\ast gg\to\nu_\ell\bar\nu_\ell gg$ of Fig.~\ref{fig:feynman}(b), injecting $\sqrt{q^2}=\sqrt{\hat{s}_{\mu\mu}}\approx 10\TeV$ directly into the $ggZZ/ggZ\gamma$ vertex regardless of $m_{jj}$.
Cutting $m_{jj}<M_{\mathrm{cut}}$ therefore establishes an EFT-consistent ($g_\ast=1$) scale bound only when applied to the isolated $t$-channel VBF signal component $S_{\mathrm{VBF},k}=S_{\mathrm{tot},k}-\tfrac{3}{2}S_{\nu_e+\nu_\tau,k}$ of the $G^2 W^2$ quartet (subtracting the $10\TeV$ $s$-channel share bin by bin while keeping the full SM background), whereas it does not lower the $10\TeV$ $s$-channel vertex scale of $G^2 B^2$.
Direct parton-level checks comparing full $\mum\to\nu_\mu\bar\nu_\mu gg$ against pure $t$-channel $W^+W^-$ fusion plus pure $s$-channel $\nu_e\bar\nu_e gg$ confirm that $t$/$s$-channel interference in the $\nu_\mu$ channel is tiny inclusively ($-0.7\%$ to $+1.5\%$ of the $t$-channel cross section across $\Op{0}$--$\Op{3}$), and inside the $0.5<m_{jj}<2.0\TeV$ truncation window amounts to $+0.7\%$ ($\Op{0}$), $+8.5\%$ ($\Op{1}$), $+1.6\%$ ($\Op{2}$), and $+7.8\%$ ($\Op{3}$) of the $t$-channel rate, corresponding to at most an $\approx 1\%$ ($\lesssim 0.02\TeV$) shift in $M_i^\ast\propto\sigma_{\mathrm{VBF}}^{1/8}$.

\begin{figure}[tbp]
\centering
\includegraphics[width=0.98\textwidth]{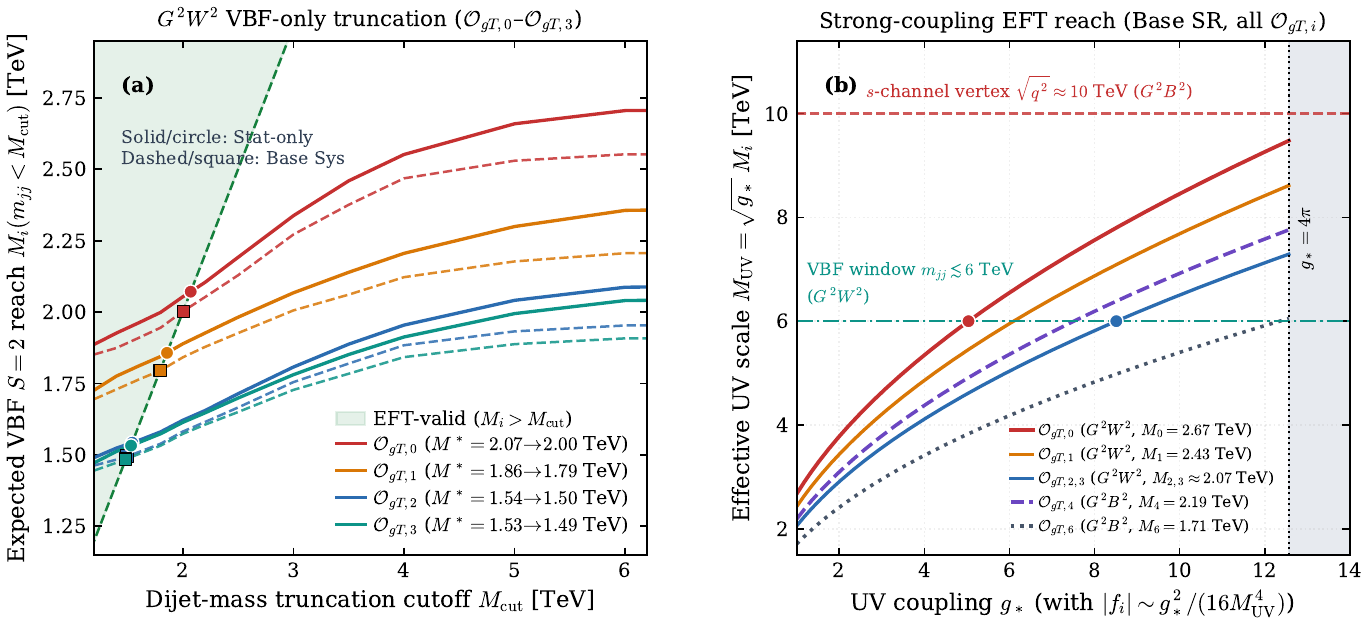}
\caption{EFT validity assessment under $+$QED ISR (unified exclusion Asimov). Panel~(a) shows the VBF-isolated dijet-mass truncation scan $M_i(m_{jj}<M_{\mathrm{cut}})$ for the four $G^2 W^2$ operators $\Op{0}$--$\Op{3}$ under statistics-only exclusion (solid curves and circles) and Baseline Full Sys (dashed curves and squares), with markers locating the exact self-consistent fixed points $M_i(m_{jj}<M_i^\ast)=M_i^\ast$ inside the shaded EFT-valid wedge $M_i>M_{\mathrm{cut}}$. Panel~(b) shows the effective UV cutoff scale $M_{\mathrm{UV}}=\sqrt{g_\ast}\,M_i$ (Base SR) as a function of the UV coupling $g_\ast$ up to the perturbative limit $g_\ast=4\pi$ for both $G^2 W^2$ (solid) and $G^2 B^2$ (dashed/dotted), contrasting the $m_{jj}\lesssim 6\TeV$ VBF window against the $\sqrt{q^2}\approx 10\TeV$ $s$-channel vertex scale.}
\label{fig:eft_validity}
\end{figure}

\begin{table}[tbp]
\centering
\caption{Comparison of inclusive 16-bin contact-interaction exclusion bounds ($|f_i|_{S=2}$, $M_i$) against VBF-isolated self-consistent truncated bounds ($|f_i^\ast|$, $M_i^\ast$) satisfying $m_{jj}<M_i^\ast$ for the four $G^2 W^2$ operators at $\sqrt{s}=10\TeV$ and $L=10\ab$ (unified exclusion Asimov under $+$QED ISR), together with the Base SR ratio $M_i^\ast/M_i$ and the coupling $g_\ast=(6\TeV/M_i)^2$ required under $|f_i|\sim g_\ast^2/(16M_{\mathrm{UV}}^4)$ to cover the inclusive $m_{jj}\lesssim 6\TeV$ VBF window in Base SR. Pure $s$-channel $G^2 B^2$ operators are excluded from $m_{jj}$ truncation as discussed in the text. Wilson coefficients are in $10^{-15}\GeV^{-4}$ and mass scales in $\TeV$.}
\label{tab:eft_validity}
\footnotesize
\fitwidth{\begin{tabular}{lrrrrrrrr}
\toprule
 & \multicolumn{2}{c}{Inclusive ($+$ISR Stat)} & \multicolumn{2}{c}{VBF EFT-valid ($+$ISR Stat)} & \multicolumn{2}{c}{VBF EFT-valid (Base Sys)} & $M_i^\ast/M_i$ & $g_\ast$ for \\
\cmidrule(lr){2-3}\cmidrule(lr){4-5}\cmidrule(lr){6-7}
Op. & $|f_i|_{S=2}$ & $M_i$ [TeV] & $|f_i^\ast|$ & $M_i^\ast$ [TeV] & $|f_i^\ast|$ & $M_i^\ast$ [TeV] & (Base Sys) & $6\TeV$ \\
\midrule
$\mathcal{O}_{gT,0}$ & 0.933 & 2.86 & 3.39 & 2.07 & 3.88 & 2.00 & 74.9\% & 5.0 \\
$\mathcal{O}_{gT,1}$ & 1.410 & 2.58 & 5.25 & 1.86 & 6.02 & 1.79 & 73.9\% & 6.1 \\
$\mathcal{O}_{gT,2}$ & 2.616 & 2.21 & 11.04 & 1.54 & 12.48 & 1.50 & 72.7\% & 8.5 \\
$\mathcal{O}_{gT,3}$ & 2.567 & 2.22 & 11.33 & 1.53 & 12.84 & 1.49 & 71.1\% & 8.3 \\
\bottomrule
\end{tabular}
}
\end{table}

Applying the dijet-mass truncation $m_{jj}<M_{\mathrm{cut}}$ to the isolated VBF signal inside the signal region ($z_{\mathrm{MLP}}\ge 3.60$) yields the truncation curves of Fig.~\ref{fig:eft_validity}(a) and the exact self-consistent fixed points $M_i^\ast$ defined by $M_i(m_{jj}<M_i^\ast)=M_i^\ast$ in Tables~\ref{tab:sys_scenarios} and~\ref{tab:eft_validity}.
All four $G^2 W^2$ operators enter cleanly into the shaded EFT-valid wedge $M_i>M_{\mathrm{cut}}$, yielding VBF-isolated EFT-consistent ($g_\ast=1$) scales of $M_0^\ast=2.07\TeV$, $M_1^\ast=1.86\TeV$, $M_2^\ast=1.54\TeV$, and $M_3^\ast=1.53\TeV$ under $+$QED ISR statistics-only exclusion ($69\%$--$72\%$ of the inclusive total reach, or $73\%$--$78\%$ of the untruncated VBF-only reach $M_i^{\mathrm{VBF}}\in[2.06,2.71]\TeV$).
Two physical features stand out.
First, once the $10\TeV$ $s$-channel component is properly removed, $M_1^\ast=1.79\TeV$ drops cleanly below $M_0^\ast=2.00\TeV$ under Baseline Full Sys, while $\Op{1}$ still retains the highest fraction ($81.2\%$) of its untruncated VBF-only Base SR reach ($2.21\TeV$, compared with $78.4\%$ for $\Op{0}$ from $2.56\TeV$) because its softer opposite-helicity $(W^+_+,W^-_-)$ $m_{jj}$ distribution concentrates more VBF statistical weight at lower mass.
Second, the VBF-isolated EFT scales $M_i^\ast$ are remarkably insensitive to high-mass systematics, dropping by only $0.04\text{--}0.07\TeV$ from statistics-only exclusion to Baseline Full Sys ($M_0^\ast=2.07\to 2.00\TeV$, $M_1^\ast=1.86\to 1.79\TeV$, $M_2^\ast=1.54\to 1.50\TeV$, $M_3^\ast=1.53\to 1.49\TeV$) and by at most $0.01\TeV$ further under Conservative Sys ($M_0^\ast=1.99\TeV$), because truncating at $m_{jj}<M_i^\ast\lesssim 2.0\TeV$ automatically removes the multi-TeV tail where the SM EW-Sudakov $\ln^2(m_{jj}/M_W)$ uncertainty grows largest.

Figure~\ref{fig:eft_validity}(b) quantifies the complementary strong-coupling EFT interpretation across all eight operators under the scaling $|f_i|\sim g_\ast^2/(16 M_{\mathrm{UV}}^4)$ (giving $M_{\mathrm{UV}}\sim\sqrt{g_\ast}\,M_i$) using the Base SR limits of Table~\ref{tab:sys_scenarios}.
For the VBF-dominated $G^2 W^2$ operators, moving the entire inclusive signal window $m_{jj}\lesssim 6\TeV$ inside the EFT-valid regime $M_{\mathrm{UV}}>6\TeV$ requires $g_\ast=(6\TeV/M_i)^2\approx 5.0$ ($\Op{0}$), $6.1$ ($\Op{1}$), $8.5$ ($\Op{2}$), and $8.3$ ($\Op{3}$), all remaining below the nominal perturbative limit $g_\ast=4\pi\approx 12.6$ (and $g_\ast\approx 4.7\text{--}7.9$ in the CR$+$SR fit).
By contrast, for the pure $s$-channel $G^2 B^2$ operators $\Op{4}$--$\Op{7}$, achieving $M_{\mathrm{UV}}>10\TeV$ to cover the fixed $s$-channel vertex scale $\sqrt{q^2}\approx 10\TeV$ under the same $g_\ast^2$ scaling would require $g_\ast\approx 20.9$ ($\Op{4}$), $22.6$ ($\Op{5}$), $34.3$ ($\Op{6}$), and $30.8$ ($\Op{7}$), all exceeding $4\pi$ (with $\Op{6}$ already reaching $g_\ast\approx 12.4$ at $6\TeV$).
Accordingly, the $\sqrt{s}=10\TeV$ limits on $\Op{4}$--$\Op{7}$ in Tables~\ref{tab:single_op_bounds}--\ref{tab:global_and_lit} (as well as the $G^2 B^2$ directions inside the simultaneous 8D multi-operator fit and the residual $s$-channel fraction of $G^2 W^2$) should be interpreted as contact-interaction benchmarks for dimension-eight operators rather than truncated weak-coupling UV-scale limits, while probing $G^2 B^2$ in a perturbatively valid EFT regime requires either lower collider-energy stages (such as $\sqrt{s}=3\TeV$) or UV completions exhibiting steeper strong-coupling power counting (such as $|f_i|\sim g_\ast^4/(16 M_{\mathrm{UV}}^4)$).

\section{Summary and outlook}
\label{sec:summary}

We have carried out a comprehensive theoretical and phenomenological study of all eight CP-even dimension-eight gluonic quartic gauge coupling operators $\Op{0}$--$\Op{7}$ in $\mum\to\nnjj$ at a $\sqrt{s}=10\TeV$ muon collider with an integrated luminosity of $L=10\ab$.
The analysis integrates 36-basis quadratic matrix-element morphing, two-layer $S$-matrix positivity bounds, double-counting-free collinear QED ISR and electroweak PDF modeling, physics-driven logit-space machine learning, an event-level nine-source systematic uncertainty framework, and an eight-operator EFT validity assessment (with VBF dijet-mass truncation on $\Op{0}$--$\Op{3}$ and strong-coupling scaling across all eight operators).
The main bounds are evaluated against the irreducible light-flavor $\nnjj$ and photon-induced $\gamma\gamma\to jj$ backgrounds without reducible multi-boson or heavy-flavor channels or jet-tagging efficiency losses.
A separate assessment in Appendix~\ref{app:diboson} shows that boosted $\nu\bar\nu WW/\nu\bar\nu ZZ$, $\nu\bar\nu t\bar t$, and $\nu\bar\nu b\bar b$ backgrounds remain at the few-percent level under assumed $W/Z$-, top-, and $b$-tagging vetoes, shifting the eight-operator bounds by $+2.9\%$--$+4.9\%$ in the SR ($+5.8\%$--$+6.5\%$ in CR$+$SR) and shifting $M_i^\ast$ by at most $0.04\TeV$ at the medium working point.

Under realistic collinear QED ISR and a unified 16-bin differential $(m_{jj},|\Delta\eta_{jj}|,\Delta\phi_{jj})$ exclusion-Asimov likelihood, the statistics-only $S=2$ single-operator bounds reach $|f_0|<0.933$, $|f_1|<1.410$, $|f_2|<2.616$, and $|f_3|<2.567\times 10^{-15}\GeV^{-4}$ ($M_i\in[2.21,2.86]\TeV$) in the $G^2 W^2$ sector, together with $|f_4|<2.166$, $|f_5|<2.728$, $|f_6|<6.063$, and $|f_7|<5.078\times 10^{-15}\GeV^{-4}$ ($M_i\in[1.79,2.32]\TeV$) in the neutral-current $G^2 B^2$ sector.
Within the fixed-order four-method benchmark, our logit-optimized MLP differential exclusion bound $|f_0|<0.870\times 10^{-15}\GeV^{-4}$ improves upon the traditional kinematic cut-based projection of Ref.~\cite{Yang:2023gos} ($1.24\times 10^{-15}\GeV^{-4}$) by $29.8\%$ and upon the unsupervised auto-encoder projection of Ref.~\cite{Zhang:2023khv} ($1.11\times 10^{-15}\GeV^{-4}$) by $21.6\%$.
Including collinear QED ISR softens the hard pure-NP benchmark cross section by $12.7\%$ and relaxes single-operator exclusion limits by $4.4\%$--$7.2\%$ relative to fixed-order idealized beams.
Resummed \texttt{LePDF} 6FS electroweak PDFs suppress both the SM VBF background and the $G^2 W^2$ VBF signal by roughly $20\%$ across $m_{jj}\in[3,7]\TeV$, producing a strong cancellation in $S/\sqrt{B}$ so that the $+$EW PDF single-operator limits remain within $1.2\%$ of the $+$QED ISR results.

Propagating nine physical and Monte Carlo systematic sources directly at the event level inside the exclusion-Asimov profiled Poisson likelihood establishes a clear uncertainty hierarchy, while toy Monte Carlo calibration near the $\vec{f}=\vec{0}$ physical boundary confirms accurate $\approx 95\%$ coverage for the 1D thresholds ($3.841$ and $4.000$) and strictly conservative coverage ($97.3\%$--$98.2\%$) for the 2D $\Delta q_{\mathrm{excl}}=5.991$ contours.
Theoretical modeling of the multi-TeV SM background dominates the uncertainty budget, led by virtual $W/Z$ electroweak Sudakov double-logarithmic shape distortions ($+17.3\%$ on $\Op{0}$ and $+16.1\%$ on $\Op{4}$, independent of QED ISR) and SM VBF normalization ($+10.5\%$), followed by reducible $\gamma\gamma\to jj$ fake-$\pTmiss$ leakage ($+4.3\%$) and initial-state EW-DGLAP resummation ($+4.1\%$).
By contrast, detector JES and JER, luminosity, signal EFT scale, and 16-bin Barlow--Beeston-lite Monte Carlo statistical uncertainties play minor roles, and machine-learning-induced uncertainties remain strictly subdominant (five-seed MLP spread $\le 0.6\%$, MLP-versus-GBDT difference $1.0\%$--$1.7\%$).
In the 16-bin signal-region fit, the Baseline Full Sys model relaxes single-operator bounds to $|f_i|\in[1.224,7.356]\times 10^{-15}\GeV^{-4}$ ($M_i\in[1.71,2.67]\TeV$), whereas adding an orthogonal four-bin SM control region ($0.50\le z_{\mathrm{MLP}}<2.50$, signal contamination $\le 1.08\%$) cuts the systematic penalty by more than half to $[1.047,6.710]\times 10^{-15}\GeV^{-4}$ ($M_i\in[1.75,2.78]\TeV$) without pathological over-constraining ($\hat{\sigma}_{\theta}\in[0.52,0.99]$).
Re-optimizing the logit working point under full systematics from $z^\ast=3.60$ to $4.40$ recovers $-9.2\%$ in signal-region sensitivity, and under the BIB-degraded $5\%/10\%$ jet-resolution scenario where $\gamma\gamma\to jj$ fake-$\pTmiss$ leakage rises to $8.8\%$ of the SM background, imposing $\min\Delta\phi(j,\vec{p}_T^{\mathrm{miss}})>0.4$ suppresses the leakage nearly fivefold and yields a net $-5.9\%$ sensitivity improvement ($|f_0|<1.420\times 10^{-15}\GeV^{-4}$).

Simultaneously profiling all eight Wilson coefficients relaxes individual limits by factors of $1.63$ to $2.58$ because of strong intra-quartet correlations ($C_{ij}\in[0.57,0.80]$) and destructive cross-quartet $ggZ\gamma$ interference ($C_{k,k+4}\in[-0.31,-0.27]$).
The degeneracy-breaking advantage of the 16-bin differential likelihood over single-bin counting amplifies under full nine-source systematics, tightening eight-dimensional multi-operator profiled bounds by $1.08\times$--$1.28\times$ ($1.14\times$--$1.50\times$ under the BIB-degraded resolution scenario) and shrinking the profiled two-dimensional 95\% CL ellipse areas by $18.0\%$--$28.0\%$.
Dispersion-relation analysis of forward elastic $gV\to gV$ scattering establishes the four model-independent Layer-1 positivity bounds $f_2\ge 0$, $4f_1+f_2+2f_3\ge 0$, $f_6\ge 0$, and $4f_5+f_6+2f_7\ge 0$, while Layer-2 superposition Cauchy--Schwarz inequalities link $f_0$ and $f_4$ to pure-gluon and pure-electroweak quartic operators.
Imposing all four Layer-1 inequalities eliminates $93.1\%$ of the full eight-dimensional experimentally allowed parameter space in the statistics-only fit ($91.9\%$ under Baseline Full Sys), tightening significantly relative to the $90.6\%$ uncorrelated baseline ($9.4\%$ surviving) through strong intra-quartet correlations ($80.6\%$ excluded in 4D $G^2 W^2$ versus $69.7\%$ uncorrelated) partially offset by destructive cross-quartet $ggZ\gamma$ interference.
Finally, separating $t$-channel VBF kinematics from $s$-channel exchange via lepton-flavor universality shows that explicit dijet-mass truncation $m_{jj}<M_{\mathrm{cut}}$ on the isolated VBF component establishes VBF-isolated EFT-consistent ($g_\ast=1$) scale bounds of $M_i^\ast\in[1.53,2.07]\TeV$ ($1.49\text{--}2.00\TeV$ under Baseline Full Sys) for the $G^2 W^2$ quartet, while couplings $g_\ast\approx 5.0\text{--}8.5$ below the nominal $4\pi$ limit cover the inclusive $m_{jj}\lesssim 6\TeV$ VBF window.
By contrast, pure $s$-channel $G^2 B^2$ operators probe fixed $\sqrt{q^2}\approx 10\TeV$ vertices that $m_{jj}$ truncation cannot lower and would require non-perturbative $g_\ast\approx 21\text{--}34>4\pi$ under $g_\ast^2$ scaling, so their $10\TeV$ bounds serve as contact-interaction benchmarks.

Looking ahead, the most promising avenue for extending this study is a multi-channel global SMEFT fit combining $\mum\to\nnjj$ with complementary bosonic dijet and diphoton probes at both muon and hadron colliders.
At a $10\TeV$ muon collider, combining $\mum\to\nnjj$ with radiative dijet production $\mum\to jj\gamma$~\cite{Guo:2025pht}, where $s$-channel $\gamma^\ast/Z^\ast$ exchange enhances the hypercharge $G^2 B^2$ operators $\Op{4}$--$\Op{7}$ over $G^2 W^2$ by roughly a factor of five in cross section, and with neutral-current VBF dijet production $\mum\to\mum jj$ mediated by $ZZ$, $Z\gamma$, and $\gamma\gamma$ fusion, will provide orthogonal sensitivity to the $ggW^+W^-$, $ggZZ$, $ggZ\gamma$, and $gg\gamma\gamma$ coupling combinations.
Incorporating hadron-collider measurements of $gg\to\gamma\gamma$~\cite{Ellis:2018cos} and $gg\to Z\gamma$~\cite{Ellis:2021sjw} further anchors the neutral-gauge directions $s_W^2 f_k+c_W^2 f_{k+4}$ and $c_W s_W(f_k-f_{k+4})$.
Such a global combination is expected to lift the remaining $G^2 W^2$--$G^2 B^2$ degeneracies, resolve the destructive $ggZ\gamma$ interference directions, and cleanly separate the $J=0$ and $J=2$ Lorentz structures, bringing multi-operator limits close to single-operator precision.
Physically, disentangling the relative sizes and signs of the $\mathrm{SU}(2)_L$ and $\mathrm{U}(1)_Y$ Wilson coefficients inside the positivity cone $\mathcal{C}_{\mathrm{pos}}$ directly probes the spin and electroweak quantum numbers of heavy UV states, enabling discrimination among singlet scalar or spin-2 resonances, colored electroweak-multiplet mediators, and non-Abelian Born--Infeld dynamics.
In a broader context, these multi-channel gQGC constraints provide essential input for global dimension-eight SMEFT fits and, when combined with independent LHC bounds on pure-electroweak quartic operators~\cite{ATLAS:2026qti} and pure-gluonic quartic operators through the Layer-2 superposition inequalities of Eq.~\eqref{eq:pos_layer2}, open the door to quantitative tests of $S$-matrix analyticity, unitarity, and UV consistency in the multi-TeV regime.

\appendix
\section{Positivity derivations and UV completions}
\label{app:positivity}

This appendix summarizes the analytic forward scattering amplitudes underlying the two-layer positivity bounds of Section~\ref{sec:positivity} and collects the Wilson-coefficient rays of canonical unitary UV completions inside the positivity cone $\mathcal{C}_{\mathrm{pos}}$.

\subsection{Elastic \texorpdfstring{$gV\to gV$}{gV to gV} forward helicity matrix}
\label{app:pos_layer1}

Consider forward elastic scattering $g^a(p_1,h_1)+V(p_2,h_2)\to g^a(p_1,h_3)+V(p_2,h_4)$ in the high-energy limit $s\gg M_W^2$ at $t=0$, where $V=\sum_I c_I W^I+c_B B$ ($\sum_I|c_I|^2+|c_B|^2=1$) is a transverse electroweak gauge boson and $f_k^{\mathrm{eff}}=(\sum_I|c_I|^2)f_k+|c_B|^2 f_{k+4}$ ($k=0,1,2,3$).
Evaluating the tree-level amplitude directly from Eqs.~\eqref{eq:ops_ww}--\eqref{eq:ops_bb} in the two-particle circular-helicity basis $\{(+,+),(-,-),(+,-),(-,+)\}$ yields the $4\times 4$ forward helicity matrix
\begin{equation}
  \frac{\mathcal{M}_{gV\to gV}(t=0)}{s^2} = \frac{1}{16}
  \begin{pmatrix}
    a_+ & a_\times & 0 & 0 \\
    a_\times & a_+ & 0 & 0 \\
    0 & 0 & a_+ & 0 \\
    0 & 0 & 0 & a_+
  \end{pmatrix}\,,
  \label{eq:hel_matrix_4x4}
\end{equation}
where $a_+ \equiv 2f_1^{\mathrm{eff}}+f_2^{\mathrm{eff}}+f_3^{\mathrm{eff}}$ and $a_\times \equiv 4f_1^{\mathrm{eff}}+2f_3^{\mathrm{eff}}$.
Because $G_1^{\mu\nu}G_{2,\mu\nu}=0$ at $p_2=-p_1$, both $\Op{0}$ and $\Op{4}$ drop out identically from Eq.~\eqref{eq:hel_matrix_4x4}.
Contracting Eq.~\eqref{eq:hel_matrix_4x4} with an arbitrary factorizable transverse polarization state $|\epsilon_g\rangle\otimes|\epsilon_V\rangle$ reproduces Eq.~\eqref{eq:forward_gV} of the main text.
In the linear polarization basis $(\hat{x},\hat{y})$, the forward elastic amplitudes reduce to
\begin{equation}
\begin{aligned}
  A_{gV}^{xx} &\equiv \frac{\mathcal{M}(g_x V_x\to g_x V_x)}{s^2} = \frac{4f_1^{\mathrm{eff}}+f_2^{\mathrm{eff}}+2f_3^{\mathrm{eff}}}{16}\,, \\
  A_{gV}^{xy} &\equiv \frac{\mathcal{M}(g_x V_y\to g_x V_y)}{s^2} = \frac{f_2^{\mathrm{eff}}}{16}\,,
\end{aligned}
  \label{eq:app_AgV}
\end{equation}
whose non-negativity across all mixtures $(c_I,c_B)$ directly gives the four necessary and sufficient Layer-1 inequalities of Eq.~\eqref{eq:pos_layer1}.

Equation~\eqref{eq:hel_matrix_4x4} also explains why elastic positivity must be imposed on factorizable states rather than arbitrary entangled helicity superpositions.
Diagonalizing the upper $2\times 2$ block yields the eigenvalues $(6f_1^{\mathrm{eff}}+f_2^{\mathrm{eff}}+3f_3^{\mathrm{eff}})/16$ for the symmetric $J_z=0$ combination $(|+,+\rangle+|-,-\rangle)/\sqrt{2}$ and $(f_2^{\mathrm{eff}}-2f_1^{\mathrm{eff}}-f_3^{\mathrm{eff}})/16$ for the antisymmetric entangled state $(|+,+\rangle-|-,-\rangle)/\sqrt{2}$.
For a unitary tree-level $(\mathbf{8},\mathbf{3})_0$ heavy scalar $\Phi^{aI}$ coupled via $\Phi^{aI}G^a_{\mu\nu}W^{I,\mu\nu}$, integrating out $\Phi^{aI}$ generates $f_1>0$ with $f_0=f_2=f_3=0$, which satisfies Eq.~\eqref{eq:pos_layer1} while making the antisymmetric entangled eigenvalue strictly negative.
As established in Refs.~\cite{Bi:2019phv,Zhang:2020jyn}, partial transposition under $s\leftrightarrow u$ crossing does not preserve positive semidefiniteness for entangled initial states, so only factorizable polarizations yield valid model-independent bounds.

\subsection{Layer-2 superposition inequalities}
\label{app:pos_layer2}

To constrain $\Op{0}$ and $\Op{4}$, we form two-particle quantum superpositions of a gluon and an electroweak boson carrying fixed adjoint indices $a$ and $I$,
\begin{equation}
  |\psi_r\rangle = \cos\theta\,|g^a,\epsilon_{g,r}\rangle + \eta_r\sin\theta\,|W^I,\epsilon_{W,r}\rangle\,, \qquad r=1,2\,, \qquad \eta_r\in\{\pm 1\}\,.
  \label{eq:app_super_state}
\end{equation}
Expanding the forward elastic scattering amplitude $F(\theta,\eta)\equiv\mathcal{M}(\psi_1\psi_2\to\psi_1\psi_2)/s^2$ at $t=0$ with $\eta\equiv\eta_1\eta_2=\pm 1$ gives
\begin{equation}
  F(\theta,\eta) = \cos^4\theta\,A_{gg}^{\epsilon_{g,1}\epsilon_{g,2}} + \sin^4\theta\,A_{WW}^{\epsilon_{W,1}\epsilon_{W,2}} + 2\sin^2\theta\cos^2\theta\,\bigl(\bar{A}_{gW} + \eta\,\bar{B}\bigr) \ge 0\,,
  \label{eq:app_super_amp}
\end{equation}
where $A_{gg}^{\epsilon_1\epsilon_2}=\mathcal{M}(g_{\epsilon_1}g_{\epsilon_2}\to g_{\epsilon_1}g_{\epsilon_2})/s^2\ge 0$ and $A_{WW}^{\epsilon_1\epsilon_2}=\mathcal{M}(W_{\epsilon_1}W_{\epsilon_2}\to W_{\epsilon_1}W_{\epsilon_2})/s^2\ge 0$ are the diagonal pure-gauge amplitudes, $\bar{A}_{gW}=\tfrac{1}{2}(A_{gW}^{\epsilon_{g,1}\epsilon_{W,2}}+A_{gW}^{\epsilon_{g,2}\epsilon_{W,1}})$, and $\bar{B}=B_{gg\to WW}^{\epsilon_{g,1}\epsilon_{g,2};\epsilon_{W,1}\epsilon_{W,2}}+B_{gW\to Wg}^{\epsilon_{g,1}\epsilon_{W,2};\epsilon_{W,1}\epsilon_{g,2}}$ combines the forward inelastic transitions $B_{gg\to WW}=\mathcal{M}(gg\to WW)/s^2$ and $B_{gW\to Wg}=\mathcal{M}(gW\to Wg)/s^2$ (using time-reversal invariance $B_{WW\to gg}=B_{gg\to WW}$ and $B_{Wg\to gW}=B_{gW\to Wg}$).
Minimizing Eq.~\eqref{eq:app_super_amp} over $\theta\in[0,\pi/2]$ for both signs $\eta=\pm 1$ yields the Cauchy--Schwarz inequality
\begin{equation}
  |\bar{B}| \le \bar{A}_{gW} + \sqrt{A_{gg}^{\epsilon_{g,1}\epsilon_{g,2}}\,A_{WW}^{\epsilon_{W,1}\epsilon_{W,2}}}\,.
  \label{eq:app_cs_master}
\end{equation}

Evaluating the forward inelastic amplitudes from Eq.~\eqref{eq:ops_ww} across the four linear polarization assignments $(\epsilon_{g,1},\epsilon_{g,2};\epsilon_{W,1},\epsilon_{W,2})$ yields
\begin{equation}
\begin{aligned}
  16\,B_{gg\to WW}^{xx;yy} &= 16\,B_{gW\to Wg}^{xy;yx} = 4f_0 + \frac{1}{2}f_2\,, \\
  16\,B_{gg\to WW}^{xx;xx} &= 16\,B_{gW\to Wg}^{xx;xx} = 4f_0 + 2f_1 + \frac{3}{2}f_2 + f_3\,, \\
  16\,B_{gg\to WW}^{xy;xy} &= 16\,B_{gW\to Wg}^{xy;xy} = \frac{1}{2}f_2 + f_3\,, \\
  16\,B_{gg\to WW}^{xy;yx} &= 16\,B_{gW\to Wg}^{xx;yy} = 2f_1 + \frac{1}{2}f_2\,.
\end{aligned}
\label{eq:app_inelastic}
\end{equation}
Substituting Eqs.~\eqref{eq:app_AgV} and~\eqref{eq:app_inelastic} into Eq.~\eqref{eq:app_cs_master} reproduces the four Layer-2 inequalities of Eq.~\eqref{eq:pos_layer2}, together with the identical hypercharge set for $(f_4,f_5,f_6,f_7)$ upon replacing $W^I\to B$.

\subsection{Unitary UV completion rays}
\label{app:pos_uv}

\begin{table}[t]
\centering
\caption{Wilson-coefficient rays $(f_0,f_1,f_2,f_3)$ generated by canonical unitary UV completions in the $G^2 W^2$ sector (with identical rays in $G^2 B^2$ upon $W^I\to B$), together with the corresponding Layer-1 elastic positivity combinations $f_2$ and $4f_1+f_2+2f_3$ and their geometric position in the positivity cone $\mathcal{C}_{\mathrm{pos}}$.}
\label{tab:uv_rays}
\footnotesize
\fitwidth{%
\begin{tabular}{llccc}
\toprule
UV completion & Effective structure & Ray $(f_0,f_1,f_2,f_3)$ & $(f_2,\;4f_1+f_2+2f_3)$ & Position in $\mathcal{C}_{\mathrm{pos}}$ \\
\midrule
Singlet scalar $\phi$ ($0^+$) & $(G^2)(W^2)$ & $(\pm 1,\,0,\,0,\,0)$ & $(0,\,0)$ & Layer-1 flat (Layer-2 boundary) \\
Singlet pseudoscalar $a$ ($0^-$) & $(G\widetilde{G})(W\widetilde{W})$ & $\pm(0,\,-1,\,0,\,2)$ & $(0,\,0)$ & Layer-1 flat (Layer-2 boundary) \\
Singlet spin-2 $h_{\mu\nu}$ ($2^+$) & $T_G^{\mu\nu}T_{W,\mu\nu}$ & $(-1/4,\,0,\,1,\,0)$ & $(1,\,1)$ & Strictly interior \\
$(\mathbf{8},\mathbf{3})_0$ scalar $\Phi^{aI}$ ($0^+$) & $(GW)(GW)$ & $(0,\,1,\,0,\,0)$ & $(0,\,4)$ & Extremal ray ($f_2=0$) \\
$(\mathbf{8},\mathbf{3})_0$ pseudoscalar $\widetilde{\Phi}^{aI}$ ($0^-$) & $(G\widetilde{W})(G\widetilde{W})$ & $(-1,\,-1,\,4,\,0)$ & $(4,\,0)$ & Extremal ray ($4f_1+f_2+2f_3=0$) \\
Non-Abelian Born--Infeld & $4\Tr(F^4)-(\Tr F^2)^2$ ($F=G+W$) & $(-1,\,-2,\,8,\,4)$ & $(8,\,8)$ & Strictly interior \\
Heavy Dirac fermion box & $14\Tr(F^4)-5(\Tr F^2)^2$ one-loop box & $(-5,\,-10,\,28,\,14)$ & $(28,\,16)$ & Strictly interior \\
\bottomrule
\end{tabular}}
\end{table}

Table~\ref{tab:uv_rays} summarizes the Wilson-coefficient rays generated by representative tree-level and one-loop unitary UV completions using the four-dimensional tensor identities of Eq.~\eqref{eq:dual_identities}.
Every unitary completion satisfies both Layer-1 inequalities $f_2\ge 0$ and $4f_1+f_2+2f_3\ge 0$, with the colored-weak scalar $\Phi^{aI}$ and pseudoscalar $\widetilde{\Phi}^{aI}$ spanning the two extremal boundary rays of the $G^2 W^2$ elastic positivity cone while singlet spin-2 exchange, non-Abelian Born--Infeld dynamics with symmetrized Lorentz trace $4\Tr(F^4)-(\Tr F^2)^2$ ($F=G+W$, equivalently $(F^2)^2+(F\widetilde{F})^2$), and heavy colored-weak Dirac fermion loops populate the strict interior.
By contrast, the single-factor Born--Infeld combination $(G^2)(W^2)+(G\widetilde{G})(W\widetilde{W})$ considered in Ref.~\cite{Ellis:2018cos} maps to $(1,-2,0,4)$ via Eq.~\eqref{eq:dual_identities}, sitting on the $f_2=0$ boundary of $\mathcal{C}_{\mathrm{pos}}$.

\section{Validation of matrix-element reweighting}
\label{app:reweight}

\begin{table}[tbp]
\centering
\caption{Parton-level cross-validation of the 36-basis quadratic matrix-element reweighting against six independent \texttt{MadGraph5\_aMC@NLO} runs for $\mum\to\nu\bar{\nu}gg$ at $\sqrt{s}=10\TeV$. The reweighted cross sections are obtained from a single 50{,}000-event validation sample generated at the balanced benchmark point $\vec{f}_{\mathrm{bench}}$, while each independent run uses an uncorrelated 50{,}000-event sample.}
\label{tab:reweight_val}
\footnotesize
\fitwidth{\begin{tabular}{lrrrr}
\toprule
Benchmark point [$10^{-15}\,\mathrm{GeV}^{-4}$] & 36-basis reweight [fb] & Independent MG5 [fb] & Rel.\ diff. & Pull \\
\midrule
$f_0 = 10$ & 0.7976 $\pm$ 0.0038 & 0.7949 $\pm$ 0.0009 & $+0.34\%$ & $+0.69\sigma$ \\
$f_2 = 28$ & 0.8324 $\pm$ 0.0026 & 0.8341 $\pm$ 0.0008 & $-0.21\%$ & $-0.62\sigma$ \\
$f_4 = 30$ & 0.9628 $\pm$ 0.0052 & 0.9622 $\pm$ 0.0010 & $+0.06\%$ & $+0.11\sigma$ \\
$(f_0, f_1) = (10, 15)$ & 1.9730 $\pm$ 0.0058 & 1.9710 $\pm$ 0.0022 & $+0.10\%$ & $+0.32\sigma$ \\
$(f_0, f_4) = (10, -30)$ & 2.1875 $\pm$ 0.0090 & 2.1730 $\pm$ 0.0025 & $+0.67\%$ & $+1.57\sigma$ \\
$(f_1, f_3) = (15, -28)$ & 0.4102 $\pm$ 0.0030 & 0.4114 $\pm$ 0.0004 & $-0.30\%$ & $-0.41\sigma$ \\
\bottomrule
\end{tabular}
}
\end{table}

Table~\ref{tab:reweight_val} summarizes the independent parton-level cross-validation of the compiled 36-basis matrix-element reweighter built from the standalone \texttt{MadGraph5\_aMC@NLO} amplitudes for $\mum\to\nu_\mu\bar{\nu}_\mu gg$ and $\mum\to\nu_e\bar{\nu}_e gg$ (with $\nu_\tau\bar{\nu}_\tau gg$ identical to $\nu_e\bar{\nu}_e gg$).
For each event in the validation sample generated at the balanced benchmark point $\vec{f}_{\mathrm{bench}}$, the standalone evaluator computes the exact ratio of the helicity-summed squared matrix element at the 36 basis points $\vec{f}^{(b)}$ ($b\in\{i,(ij)\}$) to its value at $\vec{f}_{\mathrm{bench}}$.
Reconstructing the squared amplitude at $\vec{f}_{\mathrm{bench}}$ itself from the linear combination of those 36 weights reproduces the original matrix element to a maximum relative error of $5.3\times 10^{-15}$ across all 50{,}000 events, verifying exact floating-point bilinearity.
The resulting parton-level response matrix $\mathbf{Q}$ is strictly positive definite, with all eight eigenvalues strictly positive and spanning $2.66\times 10^{22}$ to $9.29\times 10^{24}\pb\GeV^{8}$.

To verify that importance reweighting introduces no phase-space coverage bias in either single-operator or strongly interfering two-operator directions, we compare the reweighted cross sections against six independent \texttt{MadGraph5\_aMC@NLO} runs covering pure $G^2 W^2$ ($\Op{0}$ and $\Op{2}$), pure $G^2 B^2$ ($\Op{4}$), constructive intra-quartet interference ($\Op{0}+\Op{1}$), destructive cross-quartet interference ($\Op{0}-\Op{4}$), and destructive intra-quartet cancellation ($\Op{1}-\Op{3}$, where interference reduces the total rate by more than a factor of three relative to the incoherent sum).
Every benchmark point agrees with its independent generation within $-0.30\%$ to $+0.67\%$, corresponding to statistical pulls between $-0.62\sigma$ and $+1.57\sigma$.
In the full detector-level production, the benchmark sample statistics are increased by a factor of eight to $4\times 10^5$ events per beam scenario, further reducing the reweighting statistical uncertainty by a factor of $2\sqrt{2}$ across all 16 differential signal-region bins.

\section{Detector resolution and BIB modeling}
\label{app:bib}

Full-detector Geant4 studies of multi-TeV muon colliders~\cite{MuonCollider:2022ded,Accettura:2023ked} show that secondary photons, electrons, and neutrons from upstream muon decays ($\mu^\pm\to e^\pm\nu\bar\nu$) generate a high-multiplicity beam-induced background (BIB) halo in the tracking and calorimeter volumes.
Even after precision timing cuts and background subtraction, residual BIB energy fluctuations broaden the reconstructed jet energy resolution (JER) relative to idealized particle-flow fast-simulation cards.
Following the parametric fast-simulation calibration strategy adopted in precision muon-collider phenomenology~\cite{Forslund:2022jvf}, we apply event-level detector perturbations directly to the reconstructed Valencia ($R=0.5$) dijet and missing transverse momentum vectors, propagating all shifts self-consistently through the kinematic features, the frozen MLP classifier, and the 16-bin differential templates.

For a jet energy scale (JES) shift $\delta_{\mathrm{JES}}\in\{\pm 1\%,\pm 2\%\}$, the leading two jet four-momenta $p_j^\mu=(E_j,\vec{p}_j)$ ($j=1,2$) are rescaled uniformly while enforcing transverse-momentum conservation in the reconstructed missing transverse momentum $\vec{p}_T^{\mathrm{miss}}$,
\begin{equation}
  p_j^{\prime\mu} = (1+\delta_{\mathrm{JES}})\,p_j^\mu\,,
  \qquad
  \vec{p}_T^{\mathrm{miss}\prime} = \vec{p}_T^{\mathrm{miss}} - \delta_{\mathrm{JES}}\bigl(\vec{p}_{T,1} + \vec{p}_{T,2}\bigr)\,.
  \label{eq:app_jes}
\end{equation}
All derived observables, including $m_{jj}'$, $p_{T,jj}'$, $M_{\mathrm{rec}}'$, and $\min\Delta\phi(j,\vec{p}_T^{\mathrm{miss}\prime})$, are recomputed from the perturbed four-vectors before applying the fiducial thresholds ($p_{T1,2}'\ge 20\GeV$, $m_{jj}'>500\GeV$, $p_T^{\mathrm{miss}\prime}>100\GeV$), evaluating the frozen two-fold MLP logit score $z_{\mathrm{MLP}}(\mathbf{x}')$, and re-binning into the 16 signal-region and 4 control-region bins.

For jet energy resolution broadening, the nominal Muon Collider Card already incorporates Gaussian energy smearing with $\sigma_0(\eta)=2\%$ in the barrel ($|\eta|<0.76$) and $5\%$ in the endcaps ($0.76\le|\eta|\le 2.5$).
To achieve a degraded target resolution $\sigma_{\mathrm{target}}(\eta)>\sigma_0(\eta)$, we apply additional independent quadrature Gaussian smearing to each reconstructed jet,
\begin{equation}
  \kappa_j \sim \mathcal{N}\!\bigl(1,\,\sigma_{\mathrm{add}}^2(\eta_j)\bigr)\,,
  \qquad
  \sigma_{\mathrm{add}}(\eta) = \sqrt{\sigma_{\mathrm{target}}^2(\eta) - \sigma_0^2(\eta)}\,,
  \label{eq:app_jer_sigma}
\end{equation}
clipped to $\kappa_j\ge 0.2$ for numerical safety, and update the jet four-momenta and missing transverse momentum by
\begin{equation}
  p_j^{\prime\mu} = \kappa_j\,p_j^\mu\,,
  \qquad
  \vec{p}_T^{\mathrm{miss}\prime} = \vec{p}_T^{\mathrm{miss}} - (\kappa_1 - 1)\vec{p}_{T,1} - (\kappa_2 - 1)\vec{p}_{T,2}\,.
  \label{eq:app_jer_recoil}
\end{equation}
Because independent smearing of the two jets can invert their transverse-momentum hierarchy, the perturbed jets are re-ordered by descending $p_T'$ and the exact smeared dijet invariant mass $m_{jj}'=\sqrt{(E_1'+E_2')^2-|\vec{p}_1'+\vec{p}_2'|^2}$ and angular separations are recomputed before frozen-MLP scoring and differential re-binning.
Two regimes are evaluated across all SM $\nnjj$, 36-basis pure-NP, and $\gamma\gamma\to jj$ events, averaging every bin yield and response matrix $\mathbf{Q}_k$ over $N_{\mathrm{pass}}=20$ independent stochastic smearing passes to suppress Monte Carlo smearing noise below $0.1\%$.
\begin{enumerate}
\item Nominal JER systematic ($\pm 20\%$ relative uncertainty on $\sigma_0$), corresponding to $\sigma_{\mathrm{target}}=2.4\%$ barrel and $6.0\%$ endcap ($\sigma_{\mathrm{add}}=1.33\%$ and $3.32\%$), symmetrized in log-yield around the nominal template.
\item BIB-degraded JER scenario, targeting $\sigma_{\mathrm{target}}=5\%$ barrel and $10\%$ endcap ($\sigma_{\mathrm{add}}=4.58\%$ and $8.66\%$), evaluated as a shifted central detector template on top of conservative systematic priors both with and without the azimuthal fake-$\pTmiss$ veto $\min\Delta\phi(j,\vec{p}_T^{\mathrm{miss}})>0.4$.
\end{enumerate}

The primary physical effect exposed by Eqs.~\eqref{eq:app_jer_sigma}--\eqref{eq:app_jer_recoil} is asymmetric fake-$\pTmiss$ generation in back-to-back multi-TeV $\gamma\gamma\to jj$ events (where true $\vec{p}_T^{\mathrm{miss}}=\vec{0}$).
Under BIB-degraded endcap resolution ($\sigma_{\mathrm{target}}=10\%$), the unvetoed $\gamma\gamma\to jj$ yield inside the MLP signal region increases from $14.9$ to $24.1$ events ($8.8\%$ of SM $\nnjj$), whereas the $\min\Delta\phi(j,\vec{p}_T^{\mathrm{miss}})>0.4$ veto suppresses it to $5.0$ events ($1.8\%$) because fake $\vec{p}_T^{\mathrm{miss}}$ from single-jet mismeasurement aligns closely with the mismeasured jet axis.
This parametric treatment captures jet resolution broadening, jet-to-$\pTmiss$ recoil propagation, and fake-$\pTmiss$ background migration, while omitting hit-level soft BIB fake jets (which alter $N_j$) and non-Gaussian energy pedestals (partially bracketed by our conservative $\pm 2\%$ JES variation) that require full Geant4 detector simulation~\cite{MuonCollider:2022ded,Accettura:2023ked}.

\section{Boosted diboson, top-pair, and heavy-flavor backgrounds}
\label{app:diboson}

At $\sqrt{s}=10\TeV$, hadronically decaying $W^\pm$ and $Z$ bosons produced with multi-TeV transverse momenta carry decay opening angles $\Delta R_{qq'}\approx 2 m_V/p_T^V \lesssim 0.16$, so each boson merges into a single $R=0.5$ Valencia jet and can mimic the $\nnjj$ final state without jet-mass or substructure tagging.
To quantify these additional reducible backgrounds directly through our detector and classifier chain without altering the main benchmark comparison against Refs.~\cite{Yang:2023gos,Zhang:2023khv}, we generate $+$QED ISR samples with \texttt{MadGraph5\_aMC@NLO}, \texttt{Pythia~8.3}, and the identical \texttt{Delphes~3} Muon Collider Card for $\mum\to\nu\bar\nu W^+_{\mathrm{had}}W^-_{\mathrm{had}}$ ($\mathrm{BR}^2=0.4544$), $\nu\bar\nu Z_{\mathrm{had}}Z_{\mathrm{had}}$ ($\mathrm{BR}^2=0.4887$), $\nu\bar\nu t_{\mathrm{had}}\bar t_{\mathrm{had}}$ ($\mathrm{BR}^2=0.4544$), and $\nu\bar\nu b\bar b$ above $1\TeV$ invariant mass ($p_T^V>150\GeV$, $|\eta_V|<3.0$ for diboson and top-pair samples).
To maintain high Monte Carlo statistics in the multi-TeV tail, $\nu\bar\nu WW$ is generated using full-matrix-element importance sampling (\texttt{sde\_strategy=2}) with $30{,}000$ unweighted events above $m_{WW}>1\TeV$ stitched without overlap at $2.5\TeV$ to $50{,}000$ unweighted events above $m_{WW}>2.5\TeV$ ($p_T^W>150\GeV$, $|\eta_W|<3.0$), while $\nu\bar\nu ZZ$ combines $10{,}000$ events above $1\TeV$ with $14{,}664$ events in a disjoint high-mass slice ($m_{ZZ}>2.5\TeV$, $p_T^Z>300\GeV$, $|\eta_Z|<2.8$).
The $\nu\bar\nu t\bar t$ ($10{,}000$ events) and $\nu\bar\nu b\bar b$ ($20{,}000$ events) samples populate the signal region directly.
All four samples are passed unchanged through the frozen two-fold MLP classifier and binned into both the 16 differential SR bins ($z_{\mathrm{MLP}}\ge 3.60$) and the 4 orthogonal CR bins ($0.50\le z_{\mathrm{MLP}}<2.50$).

\begin{table}[tbp]
\centering
\caption{Quantitative assessment of additional reducible backgrounds ($\nu\bar\nu W_{\mathrm{had}}W_{\mathrm{had}}$, $\nu\bar\nu Z_{\mathrm{had}}Z_{\mathrm{had}}$, $\nu\bar\nu t_{\mathrm{had}}\bar t_{\mathrm{had}}$, and $\nu\bar\nu b\bar b$) under $+$QED ISR at $\sqrt{s}=10\TeV$ and $L=10\ab$. Panel~A lists the parton-level fiducial cuts, effective hadronic cross sections $\sigma_{\mathrm{eff}}$, unweighted MC counts inside the MLP SR ($N_{\mathrm{SR}}^{\mathrm{MC}}$), preselection-to-SR passing fractions $\varepsilon_{\mathrm{SR/pre}}$ (for SM $\nu\bar\nu q\bar q$, $\varepsilon_{\mathrm{SR/pre}}=0.58\%$ for $m_{jj}>0.5\TeV$ and $1.75\%$ for $m_{jj}>1\TeV$), expected untagged yields in the SR and CR, median leading jet masses $(m_{J1},m_{J2})$ in the SR (in $\GeV$), and SR yields surviving a simple \texttt{Delphes} two-jet mass veto rejecting events with both jets in $[60,110]\GeV$ (parenthetical values with $\dagger$ reject events with either jet in $[60,110]\GeV$; the $\Op{0}$ gluon-jet signal retains $95.8\%$ under the two-jet veto with median $m_{J1}/m_{J2}=209/131\GeV$). Panel~B shows the resulting 16-bin SR and 20-bin CR$+$SR Baseline Full Sys bounds on $|f_0|$ and $|f_4|$ (in $10^{-15}\GeV^{-4}$) modeled with an independent $\pm 30\%$ reducible-background normalization nuisance across assumed per-object veto survival probabilities $(\epsilon_V,\epsilon_t,\epsilon_b)$ and per-jet gluon/quark retention $\epsilon_{g,q}$. Panel~C lists all eight operators and the four VBF-isolated EFT-consistent scales $M_i^\ast$ at the Medium working point alongside the nominal baseline values.}
\label{tab:diboson_veto}
\footnotesize
\fitwidth{\begin{tabular}{lrrrrrrrr}
\toprule
\multicolumn{9}{l}{Panel A: Untagged detector-level yields inside the MLP SR ($z_{\mathrm{MLP}}\ge 3.60$) and CR ($0.50\le z_{\mathrm{MLP}}<2.50$) ($+$QED ISR, $L=10\ab$)} \\
\midrule
Background process & Parton cuts & $\sigma_{\mathrm{eff}}$ [fb] & $N_{\mathrm{SR}}^{\mathrm{MC}}$ & $\varepsilon_{\mathrm{SR/pre}}$ & SR yield & CR yield & Med.\ $m_{J1}/m_{J2}$ & $m_J$-veto \\
\midrule
SM $\nu\bar\nu q\bar q$ (baseline) & $m_{jj}>0.5\TeV$ & 10.79 & 10{,}411 & $0.58\%$ & $274.3$ & $1{,}158.9$ & $118/87$ & $249.4$ \\
$\nu\bar\nu W_{\mathrm{had}}W_{\mathrm{had}}$ & $m_{WW}>1\TeV$, $|\eta_W|<3$ & 19.52 & 83 & $0.069\%$ & $99.5\pm 14.4$ & $3{,}053.8\pm 72.8$ & $81/80$ & $30.5$ ($1.0^\dagger$) \\
$\nu\bar\nu Z_{\mathrm{had}}Z_{\mathrm{had}}$ & $m_{ZZ}>1\TeV$, $|\eta_Z|<3$ & 12.54 & 51 & $0.067\%$ & $63.9\pm 8.9$ & $1{,}103.6\pm 52.9$ & $92/85$ & $7.5$ ($0.0^\dagger$) \\
$\nu\bar\nu t_{\mathrm{had}}\bar t_{\mathrm{had}}$ & $m_{tt}>1\TeV$, $|\eta_t|<3$ & 0.944 & 50 & $0.81\%$ & $47.2\pm 6.7$ & $180.4\pm 13.1$ & $185/175$ & $47.2$ \\
$\nu\bar\nu b\bar b$ & $m_{bb}>1\TeV$, $|\eta_b|<5$ & 1.866 & 72 & $0.67\%$ & $67.2\pm 7.9$ & $287.4\pm 16.4$ & $121/78$ & $64.4$ \\
\midrule
\multicolumn{9}{l}{Panel B: Impact on 16-bin SR and 20-bin CR$+$SR Baseline Full Sys bounds across assumed veto survival $(\epsilon_V,\epsilon_t,\epsilon_b)$ and jet retention $\epsilon_{g,q}$} \\
\midrule
Working point & $(\epsilon_V,\,\epsilon_t,\,\epsilon_b)$ & $\epsilon_{g,q}$ & $B_{\mathrm{extra}}^{\mathrm{SR}}$ & $B_{\mathrm{extra}}^{\mathrm{CR}}$ & SR $|f_0|$ ($\Delta\%$) & SR $|f_4|$ ($\Delta\%$) & CR$+$SR $|f_0|$ ($\Delta\%$) & CR$+$SR $|f_4|$ ($\Delta\%$) \\
\midrule
Baseline ($\nu\bar\nu q\bar q+\gamma\gamma$) & --- & $1.00$ & $0.0$ & $0.0$ & $1.224$ ($0.0\%$) & $2.723$ ($0.0\%$) & $1.047$ ($0.0\%$) & $2.411$ ($0.0\%$) \\
Untagged (all 4) & $(1.00,\,1.00,\,1.00)$ & $1.00$ & $277.7$ & $4{,}625.1$ & $1.472$ ($+20.3\%$) & $4.136$ ($+51.9\%$) & $1.247$ ($+19.1\%$) & $2.956$ ($+22.6\%$) \\
Loose tagging & $(0.25,\,0.20,\,0.20)$ & $0.95$ & $14.8$ & $278.5$ & $1.255$ ($+2.5\%$) & $2.839$ ($+4.3\%$) & $1.126$ ($+7.6\%$) & $2.580$ ($+7.0\%$) \\
Medium tagging & $(0.15,\,0.15,\,0.15)$ & $0.90$ & $6.2$ & $104.1$ & $1.264$ ($+3.3\%$) & $2.838$ ($+4.2\%$) & $1.115$ ($+6.5\%$) & $2.565$ ($+6.4\%$) \\
Tight tagging & $(0.10,\,0.10,\,0.15)$ & $0.85$ & $3.6$ & $49.8$ & $1.282$ ($+4.7\%$) & $2.876$ ($+5.6\%$) & $1.133$ ($+8.2\%$) & $2.608$ ($+8.2\%$) \\
Ultra-tight tagging & $(0.05,\,0.05,\,0.15)$ & $0.80$ & $2.0$ & $17.3$ & $1.303$ ($+6.4\%$) & $2.924$ ($+7.4\%$) & $1.161$ ($+10.9\%$) & $2.668$ ($+10.7\%$) \\
Medium (no $g/q$ loss) & $(0.15,\,0.15,\,0.15)$ & $1.00$ & $6.2$ & $104.1$ & $1.228$ ($+0.3\%$) & $2.744$ ($+0.7\%$) & $1.061$ ($+1.4\%$) & $2.445$ ($+1.4\%$) \\
\midrule
\multicolumn{9}{l}{Panel C: Full eight-operator SR, CR$+$SR, and VBF-isolated $M_i^\ast$ comparison at the Medium working point ($\epsilon_V=\epsilon_t=\epsilon_b=0.15$, $\epsilon_{g,q}=0.90$)} \\
\midrule
Observable & $\Op{0}$ & $\Op{1}$ & $\Op{2}$ & $\Op{3}$ & $\Op{4}$ & $\Op{5}$ & $\Op{6}$ & $\Op{7}$ \\
\midrule
SR $|f_i|_{S=2}$ [$10^{-15}\GeV^{-4}$] & $1.264$ & $1.857$ & $3.596$ & $3.407$ & $2.838$ & $3.330$ & $7.686$ & $6.216$ \\
SR shift $\Delta|f_i|$ & $+3.3\%$ & $+3.5\%$ & $+2.9\%$ & $+3.6\%$ & $+4.2\%$ & $+4.7\%$ & $+4.5\%$ & $+4.9\%$ \\
CR$+$SR $|f_i|_{S=2}$ [$10^{-15}\GeV^{-4}$] & $1.115$ & $1.688$ & $3.164$ & $3.072$ & $2.565$ & $3.157$ & $7.117$ & $5.880$ \\
CR$+$SR shift $\Delta|f_i|$ & $+6.5\%$ & $+5.9\%$ & $+6.3\%$ & $+6.1\%$ & $+6.4\%$ & $+5.8\%$ & $+6.1\%$ & $+6.0\%$ \\
VBF $M_i^\ast$ [TeV] (nom.) & $1.97$ ($2.00$) & $1.77$ ($1.79$) & $1.47$ ($1.50$) & $1.46$ ($1.49$) & --- & --- & --- & --- \\
\bottomrule
\end{tabular}
}
\end{table}

Panel~A of Table~\ref{tab:diboson_veto} summarizes the untagged yields, passing fractions, and jet-mass properties across all four reducible channels alongside the SM $\nu\bar\nu q\bar q$ baseline.
Although the preselected hadronic diboson cross sections ($19.52\fb$ for $\nu\bar\nu W_{\mathrm{had}}W_{\mathrm{had}}$ and $12.54\fb$ for $\nu\bar\nu Z_{\mathrm{had}}Z_{\mathrm{had}}$ above $1\TeV$) exceed high-mass SM $\nu\bar\nu q\bar q$ by roughly an order of magnitude before classification, $t$-channel VBF gauge-boson scattering peaks at large $|\Delta\eta_{jj}|$ and softer dijet mass (yielding median preselected MLP logits of $-5.30$ and $-5.40$).
Relative to the detector-level preselection ($m_{jj}>0.5\TeV$, $\pTmiss>100\GeV$), the frozen MLP passes only $\varepsilon_{\mathrm{SR/pre}}=0.069\%$ of $\nu\bar\nu WW$ and $0.067\%$ of $\nu\bar\nu ZZ$ ($0.051\%$ of their parton-level fiducial cross sections), compared with $0.58\%$ for inclusive preselected SM $\nu\bar\nu q\bar q$ ($0.25\%$ of its $m_{jj}>0.5\TeV$ fiducial cross section, and $1.75\%$ among preselected SM $\nu\bar\nu q\bar q$ events with $m_{jj}>1\TeV$).
Despite this roughly $25$-fold stronger kinematic rejection above $1\TeV$, the large initial diboson rates still leave substantial untagged SR yields of $99.5\pm 14.4$ events for $\nu\bar\nu WW$ ($83$ MC events, comprising $3$ from the $1.0\text{--}2.5\TeV$ slice and $80$ from the $>2.5\TeV$ slice), $63.9\pm 8.9$ events for $\nu\bar\nu ZZ$ ($51$ MC events, all from the $>2.5\TeV$ slice), $47.2\pm 6.7$ events for $\nu\bar\nu t\bar t$ ($50$ MC events), and $67.2\pm 7.9$ events for $\nu\bar\nu b\bar b$ ($72$ MC events), totaling $277.7$ untagged SR events ($\approx 1.0\times$ SM $\nu\bar\nu q\bar q$) and $4{,}625.1$ untagged CR events ($\approx 4.0\times$ SM $\nu\bar\nu q\bar q$).
Thus kinematic selection alone is not sufficient to suppress these reducible processes, and dedicated jet-mass, substructure, and $b$-jet vetoes are required.
Reconstructed jet masses already provide strong discrimination between merged electroweak bosons and multi-TeV gluon jets.
Boosted $W$ and $Z$ jets peak sharply near $m_J\approx 80\text{--}92\GeV$ ($81/80\GeV$ for $\nu\bar\nu WW$ and $92/85\GeV$ for $\nu\bar\nu ZZ$, with top jets near $185/175\GeV$ and median $N_j=4$), whereas multi-TeV gQGC gluon jets carry substantially larger QCD Sudakov jet masses ($m_{J1}/m_{J2}=209/131\GeV$ for $\Op{0}$).
Even a simple \texttt{Delphes} two-jet mass veto rejecting events with both leading jets inside $[60,110]\GeV$ removes $69\%$ of $\nu\bar\nu WW$ ($99.5\to 30.5$ events, and down to $1.0$ event under an either-jet veto) and $88\%$ of $\nu\bar\nu ZZ$ ($63.9\to 7.5$ events, $0.0$ under an either-jet veto) while retaining $95.8\%$ of the $\Op{0}$ signal.

Because fast parametric detector simulation does not capture calorimeter-cell substructure variables (such as $N$-subjettiness $\tau_{21}$ or constituent-level neural taggers), Panels~B and~C of Table~\ref{tab:diboson_veto} evaluate a parameterized sensitivity scan across assumed per-boson ($W/Z$), per-top, and per-$b$-jet veto survival probabilities $(\epsilon_V,\epsilon_t,\epsilon_b)$ paired with per-jet gluon/quark retention efficiencies $\epsilon_{g,q}$.
The scanned range ($\epsilon_V=0.25\text{--}0.05$, corresponding to $75\%$--$95\%$ single-boson tagging efficiency at $80\%$--$95\%$ QCD-jet retention $\epsilon_{g,q}$) is motivated by Run~2 LHC boosted $W/Z$- and top-tagging performance~\cite{ATLAS:2018wis,CMS:2020poo} and muon-collider flavor-tagging benchmarks~\cite{Accettura:2023ked}, and should be viewed as an illustrative parameterization rather than a full-detector substructure simulation.
Two-boson, top-pair, $b\bar b$, and $gg/q\bar q$ yields scale quadratically as $\epsilon_V^2$, $\epsilon_t^2$, $\epsilon_b^2$, and $\epsilon_{g,q}^2$, and the combined residual reducible background enters the 16-bin SR and 20-bin CR$+$SR Baseline Full Sys likelihoods as an independent background component with its own $\pm 30\%$ normalization uncertainty (so it cannot artificially tighten the SM $\nu\bar\nu q\bar q$ normalization constraint in the CR).

Without tagging, adding all four channels widens the SR bounds by $+20.3\%$ on $|f_0|$ ($M_0\colon 2.67\to 2.57\TeV$) and $+51.9\%$ on $|f_4|$ (up to $+60.8\%$ on $\Op{7}$), and shifts the CR$+$SR bounds by $+18.9\%$--$+22.6\%$.
Across the Loose to Tight working points ($\epsilon_V=0.25\text{--}0.10$, $\epsilon_{g,q}=0.95\text{--}0.85$), however, the combined residual background drops to $3.6\text{--}14.8$ events in the SR ($1.3\%$--$5.4\%$ of SM $\nu\bar\nu q\bar q$) and $49.8\text{--}278.5$ events in the CR ($4.3\%$--$24.0\%$), limiting the SR shift on $|f_0|$ to $+2.5\%$--$+4.7\%$ ($-0.6\%$ to $-1.1\%$ in $M_0$) and on $|f_4|$ to $+4.3\%$--$+5.6\%$, while the CR$+$SR bounds shift by $+6.5\%$--$+8.2\%$ on $|f_0|$ and $+6.4\%$--$+8.2\%$ on $|f_4|$.
Panel~C details all eight operators and all four VBF-isolated EFT-consistent scales $M_i^\ast$ at the Medium working point ($\epsilon_V=\epsilon_t=\epsilon_b=0.15$, $\epsilon_{g,q}=0.90$).
Across $\Op{0}$--$\Op{7}$, the SR bounds shift uniformly by $+2.9\%$--$+4.9\%$ ($|f_i|\in[1.26,7.69]\times 10^{-15}\GeV^{-4}$) and the CR$+$SR bounds shift by $+5.8\%$--$+6.5\%$ ($|f_i|\in[1.12,7.12]\times 10^{-15}\GeV^{-4}$, still cleanly improving on the SR-only reach), while the VBF-isolated $M_i^\ast$ scales move by only $-0.02$ to $-0.04\TeV$ ($1.97$, $1.77$, $1.47$, and $1.46\TeV$ versus $2.00$, $1.79$, $1.50$, and $1.49\TeV$ nominally).
Setting $\epsilon_{g,q}=1.00$ at the Medium working point confirms that residual background leakage alone shifts SR bounds by only $+0.3\%$--$+0.8\%$, CR$+$SR bounds by $+0.8\%$--$+1.4\%$, and $M_i^\ast$ by at most $0.003\TeV$, so the net few-percent shift is governed primarily by the assumed gluon-jet retention loss.

Finally, we check the forward-muon-loss diboson channel $\mum\to\mu^\pm\nu W^\mp_{\mathrm{had}}Z_{\mathrm{had}}$ ($|\eta_\mu|>2.5$, $p_T^{W,Z}>150\GeV$, $|\eta_{W,Z}|<3.0$), which is dominated by collinear photon-weak fusion $\gamma W\to WZ$ with a large hadronic cross section $\sigma_{\mathrm{eff}}=678\fb$ ($604\fb$ for $m_{WZ}>1\TeV$).
Passing $20{,}000$ $+$QED ISR events through \texttt{Pythia~8.3}, \texttt{Delphes~3}, and the frozen MLP yields zero surviving events in the SR ($z_{\mathrm{MLP}}\ge 3.60$, maximum observed logit $3.51$) because the large rapidity separation of collinear $\gamma W\to WZ$ scattering separates it from central gQGC signals.
Near the SR boundary ($z_{\mathrm{MLP}}\ge 2.5$, $109$ MC events), the reconstructed jet masses peak at $m_{J1}/m_{J2}=84/78\GeV$ with $87.2\%$ rejected by the simple $[60,110]\GeV$ two-jet mass veto, confirming that $W/Z$-boson tagging applies identically to this channel.
Because collinear $\gamma W\to WZ$ still produces a large untagged rate in the intermediate CR ($6.9\times 10^5$ untagged events in $0.50\le z_{\mathrm{MLP}}<2.50$, where $97\%$ of escaping muons lie at $|\eta_\mu|>4$), realistic control-region fits at a muon collider will benefit from combining tight $W/Z$-boson vetoes with dedicated forward-muon tagging covering $2.5<|\eta_\mu|<6$~\cite{Accettura:2023ked}.

\acknowledgments
This work was supported in part by the National Natural Science Foundation of China under Grants Nos.\ 12675136, 12575106, 12405121, and the Basic Research Projects of Universities in Liaoning Province (Grant No.\ LJ212510165024).

\section*{Use of Generative AI}
We used GPT-6.3 Astra and Gemini Neon to generate the research code according to our specifications.
Gemini Neon assisted us in drafting and polishing the manuscript.
We have verified all results and take full responsibility for the content of this paper.

\bibliographystyle{JHEP}
\bibliography{references}

\end{document}